\documentclass[aps,prd,reprint,superscriptaddress,floatfix,nofootinbib,longbibliography]{revtex4-2}
\usepackage{amsmath,amssymb,bm,mathtools,graphicx,booktabs,xcolor,hyperref,tikz,braket}

\usetikzlibrary{arrows.meta,positioning,calc}
\hypersetup{
    colorlinks=true,
    allcolors=blue!55!black,
    pdftitle={From holonomy to electric flux: Analytical construction and tensor networks for periodic SU(2) lattice gauge theory}
}
\definecolor{fb}{HTML}{285C91}\definecolor{fo}{HTML}{B45D20}\definecolor{fg}{HTML}{247D6B}
\newcommand{\SU}{\mathrm{SU}(2)}
\newcommand{\Tr}{\operatorname{Tr}}
\newcommand{\dd}{\mathrm d}
\newcommand{\half}{\tfrac12}
\newcommand{\mass}{\widetilde m}
\newcommand{\He}{H_{\mathrm e}}
\newcommand{\Hm}{H_{\mathrm m}}
\newcommand{\Hk}{H_{\mathrm{kin}}}
\newcommand{\WW}{\mathcal W}

\allowdisplaybreaks[1]

\usepackage{pgfplots}
\usepgfplotslibrary{groupplots}
\pgfplotsset{compat=1.18}

\usepackage{graphicx}
\graphicspath{{figures/}}
\usepackage{xcolor}
\usepackage{appendix}
\usepackage{verbatim}
\usepackage{tikz}
\usetikzlibrary{calc,arrows.meta,positioning,decorations.pathreplacing,patterns}

\usetikzlibrary{decorations.markings}
\usetikzlibrary{calc,arrows.meta,patterns.meta}

\begin{document}
\title{From holonomy to electric flux: Analytical construction and tensor networks for periodic SU(2) lattice gauge theory}
\author{Yasar Yilmaz Atas}
\email{yasar.atas1988@gmail.com}
\affiliation{Independent Researcher, Calgary, Canada.
}

\date{\today}
\begin{abstract}
In one spatial dimension, solving Gauss's law on
a periodic lattice leaves a global gauge degree of
freedom associated with the spatial holonomy.
We establish an explicit analytical correspondence
between the holonomy and electric representations
of SU(2) lattice gauge theory with staggered
fermions on a spatial ring.
Starting from the gauge-fixed Hamiltonian, we
decompose its electric part into mutually commuting
differential operators and recover the local
angular-momentum coupling rules.
We construct their simultaneous eigenfunctions
as periodic contractions of Clebsch--Gordan
matrices with the spatial holonomy.
The resulting local tensor-network formulation
retains direct access to global gauge observables.
At an electric cutoff $J$, only $4J+1$ character
coefficients are required to reconstruct the full
holonomy distribution, irrespective of the
lattice size.
Comparisons with exact diagonalization reveal
that local variational optimization can eliminate
entire electric-flux sectors despite yielding
accurate ground-state energies.
To recover the missing sectors, we enrich the
variational space with states generated by
repeated applications of the spatial Wilson loop.
Across 18 benchmarks, this procedure reduces the
absolute Wilson-loop error by a median factor
of $3.2$ and up to a factor of $92$ relative to
ordinary density matrix renormalization group
restarts.
Finally, on a periodic lattice of $24$ cells,
we resolve a pronounced crossover in the
Wilson-loop expectation value as a function of the coupling parameter $x$ and reconstruct
the corresponding holonomy distributions.
\end{abstract}
\maketitle

\setcounter{tocdepth}{2}
\tableofcontents

\section{Introduction}

Lattice gauge theory provides a nonperturbative
framework for the study of strongly interacting
matter. In the Hamiltonian formulation~\cite{KS},
gauge and matter fields are defined on a spatial
lattice while time remains continuous.
In one spatial dimension, the absence of transverse
propagating gauge degrees of freedom considerably
simplifies the implementation of Gauss's law.
With open boundary conditions, specifying the
electric field at one end of the lattice determines,
through Gauss's law, the electric fields on all
remaining links in terms of the matter charges.
In particular, when the boundary electric fields
vanish, the gauge degrees of freedom can be
eliminated entirely in favor of long-range
interactions between matter charges, and physical
states are restricted to the global color-singlet
sector.
This formulation has been exploited in both
classical and quantum simulations of non-Abelian
lattice gauge theories
~\cite{Kuhn2015,Banuls,Sala2018,atas2021}.

The situation changes qualitatively when periodic
boundary conditions are imposed.
On a spatial ring, electric flux can circulate
around the lattice even in the absence of matter.
Furthermore, the ordered product of the link
matrices around the ring, known as the spatial
holonomy, transforms by conjugation under periodic
gauge transformations.
Its eigenvalues are therefore gauge invariant
and cannot, in general, be eliminated by gauge
fixing.
For SU(2), these eigenvalues are parametrized
by a single angle, which survives as a dynamical
variable in the gauge-fixed Hamiltonian.
The presence of this global gauge degree of freedom
also allows physical states in which the matter
fields carry a nonvanishing total color, compensated
by the gauge field. 

The role of global gauge degrees of freedom in
gauge-fixed formulations of QCD on compact spatial
domains has been investigated in
Refs.~\cite{Lenz1994,Engelhardt1995,Bringoltz2009}.
In particular, resolving Gauss's law in momentum
space allows us to separate
the gauge zero modes from the remaining electric
field components~\cite{Bringoltz2009}.
While such formulations make the dynamics of
the spatial holonomy explicit, the local electric
structure of the original lattice theory is
considerably less transparent.
In particular, how are the individual electric
representations associated with each lattice link
encoded in a Hamiltonian involving only fermionic
degrees of freedom and a single holonomy angle?

A complementary description of lattice gauge
theories is provided by the electric representation,
in which the gauge degrees of freedom on each link
are labeled by irreducible representations of the
gauge group.
Gauge-invariant states are then constructed by
coupling the electric representations on neighboring
links to the matter representation at each site,
in accordance with Gauss's law.
For SU(2) lattice gauge theory in one spatial
dimension, this approach has been employed in
matrix product state (MPS) calculations of the
low-energy spectrum with open boundary
conditions~\cite{Banuls}.
A formulation in terms of local gauge-invariant
degrees of freedom is also provided by the
loop--string--hadron (LSH) approach~\cite{LSH},
which has been extended to SU(3)~\cite{KadamSU3}.
Related formulations have been employed in
tensor-network simulations
~\cite{Mathew,Dempsey,Gupta2026}.
For periodic SU(2) lattices with dynamical
fermions, the electric and LSH representations
have been investigated in studies of the structure
and dimension of the physical Hilbert space ~\cite{Davoudi} and in exact diagonalization
calculations~\cite{Das2025}.

The two descriptions thus offer complementary
advantages.
In the electric representation, the electric
Hamiltonian is diagonal, Gauss's law imposes
local constraints on the admissible configurations
of matter and electric flux, and a gauge-invariant
truncation can be introduced directly at the level
of the individual links.
The gauge-fixed formulation, on the other hand,
provides direct access to the spatial holonomy
and its probability distribution.
Establishing an explicit transformation between
the two representations would therefore allow
one to exploit the locality of the electric
description while retaining access to the global
gauge degree of freedom.
The relation between gauge-invariant variables
and fully gauge-fixed formulations has recently
been explored in the context of pure gauge
theories~\cite{Grabowska2025,Burbano}.

In the presence of matter, the relation between
the holonomy and electric representations is
closely connected to the Hamiltonian reduction
of Yang--Mills theory on a cylinder coupled to
color sources~\cite{Gupta1994,Blom1998}.
Such reductions give rise to integrable systems
of the spin Sutherland type, whose classical
and quantum properties have been extensively
investigated~\cite{Feher2008,Feher2015}.
A closely related mathematical structure arises
in periodic quantum spin Calogero--Moser chains
and, more generally, in quantum spin systems on
graph connections
~\cite{Reshetikhin2023,ReshetikhinStokman2025}.
In these systems, the simultaneous eigenfunctions
of commuting differential operators admit a
representation in terms of generalized trace
functions constructed from local intertwiners
and group representation matrices.
Furthermore, in periodic quantum spin
Calogero--Moser chains, differences of neighboring
quadratic Hamiltonians give rise to first-order
Knizhnik--Zamolodchikov--Bernard (KZB)
operators~\cite{Reshetikhin2023}.
On a periodic lattice, these constructions relate the spatial holonomy to the electric representations on individual links.

In this work, we investigate this correspondence
for SU(2) lattice gauge theory coupled to staggered
fermions on a spatial ring.
Starting directly from the gauge-fixed Hamiltonian
obtained after solving Gauss's law, we show that
the nonlocal interactions between matter charges
can be factorized such that the electric Hamiltonian
takes the form of a sum of mutually commuting
radial differential operators, one for each
link of the lattice.
We solve the spectral problem for one of these
operators analytically and show that the
difference between two neighboring radial
Casimirs yields an explicit realization of the
first-order KZB structure.
For a singly occupied site, the resulting
differential operator satisfies a quadratic
identity that constrains the joint spectrum of
the neighboring Casimirs.
From this identity, we recover the familiar
angular-momentum coupling rules directly from
the gauge-fixed differential operators,
without assuming the coupling between electric
and matter representations at the outset.
In particular, the electric representation
remains unchanged across an empty or doubly
occupied site and changes by $\pm1/2$ across
a singly occupied site.

We then construct the simultaneous eigenfunctions
of the radial Casimirs as periodic contractions
of Clebsch--Gordan matrices with the spatial
holonomy, providing an explicit realization of
the generalized trace functions in the staggered
fermion basis.
Each electric eigenstate thus admits an exact
matrix product representation with bond dimensions
determined by the electric representations on
the links.
This construction establishes an explicit
transformation between holonomy-dependent
fermionic wavefunctions and states labeled by
local matter occupations and electric fluxes.
We further derive a closed-form expression for
the dimension of the truncated physical Hilbert
space at half filling and determine its asymptotic
growth with the lattice size.
Summing over all fermion-number sectors, we
recover the dimensions reported in
Ref.~\cite{Davoudi}.

We use this transformation to develop a
tensor-network formulation of the interacting
theory.
In the electric basis, we construct a matrix
product operator (MPO) representation of the
Hamiltonian with an auxiliary dimension bounded
by ten, independently of the electric cutoff.
The constraints imposed by Gauss's law are
incorporated directly into the structure of
the variational MPS tensors.
The explicit dependence of the electric
eigenfunctions on the spatial holonomy also
allows us to reconstruct its probability
distribution without discretizing the holonomy
angle.
In particular, we show that, at a fixed electric
cutoff $J$, the full distribution is determined
by $4J+1$ SU(2) character expectation values,
independently of the lattice size.
The fundamental spatial Wilson loop is the
simplest nontrivial member of this set.

We also use the spatial Wilson loop in the variational calculation of the ground state.
In the electric representation, its action
connects configurations whose electric
representations differ on every link of the
lattice.
We find that local variational optimization
can eliminate entire boundary electric-flux
sectors, restricting the accessible Hilbert
space while preserving gauge invariance.
At weak coupling,
accurate ground-state energies can be obtained
even when global gauge observables remain
poorly resolved.
To address these difficulties, we enlarge the
variational subspace through repeated applications
of the spatial Wilson loop, thereby introducing
electric-flux fluctuations around the entire ring.
We compare this procedure with Hamiltonian
residual enrichment, building on existing
subspace-expansion methods~\cite{Hubig,YangWhite,Gleis}.
While gauge loops have previously been employed
to construct truncated gauge-field Hilbert
spaces~\cite{Ciavarella2025,Modi2026}, here we
use the Wilson loop to explore different electric
flux configurations within a fixed electric cutoff.
Comparisons with exact diagonalization demonstrate
that this procedure can substantially improve
the accuracy of both the Wilson-loop expectation
value and the full holonomy distribution.
Subsequent local optimization
can lower the variational energy while reducing
the accuracy of the Wilson-loop expectation
value.

Finally, we apply our approach to a periodic
lattice of $24$ cells, beyond the system sizes accessible to exact diagonalization.
By exploiting  the fact that the Wilson-loop operator is independent of \(x\), we construct a common
variational subspace for a range of couplings
spanning five orders of magnitude.
We resolve a pronounced crossover in the
Wilson-loop expectation value and reconstruct
the accompanying redistribution of probability
towards larger holonomy angles.

The remainder of this paper is organized as follows.
Section~\ref{sec:model} introduces the gauge-fixed
Hamiltonian on a spatial ring.
In Sec.~\ref{sec:basis}, we solve the electric
spectral problem and construct the transformation
between the holonomy and electric representations.
Section~\ref{sec:mpo} derives the Hamiltonian
matrix elements in the electric basis, while
Sec.~\ref{sec:algorithm} presents the tensor-network
formulation and variational enrichment procedures.
Section~\ref{sec:observables} discusses global
gauge observables and the reconstruction of the
holonomy distribution.
Section~\ref{sec:results} presents our numerical
benchmarks against exact diagonalization and
the application of our method to larger lattices.

\begin{figure*}[tbp]
\centering
\begin{tikzpicture}[scale=1.0]

\tikzset{
  linkbase/.style={line cap=round, shorten >=1.2pt, shorten <=1.2pt},
  linkId/.style   ={linkbase, line width=1pt, draw=black!40},
  linkTwist/.style={linkbase, line width=1.4pt, draw=black},
  linkGenA/.style ={linkbase, line width=1.4pt, draw=black!60},
  linkGenB/.style ={linkbase, line width=1.4pt, draw=black!80!black, dash pattern=on 6pt off 3pt},
  linkGenC/.style ={linkbase, line width=1.4pt, draw=black!70!black, dash pattern=on 1.4pt off 1.4pt},
  linkGenD/.style ={linkbase, line width=1.4pt, draw=black!70!black, dash pattern=on 8pt off 2pt on 1pt off 2pt},
  highlight/.style={line width=4.5pt, color=black!80!blue,line cap=round, shorten >=2pt, shorten <=2pt},
  paneltitle/.style={font=\small\sffamily},
  ann/.style={font=\normalsize, inner sep=0.6pt, fill=white, text opacity=1, fill opacity=0.},
  pairellipse/.style={draw=black!70, line width=0.8pt, fill=white!10, fill opacity=1}
}
\colorlet{fermionGreen}{green!60!blue}
\colorlet{fermionRed}{red!90!white}
\def\R{1.9}
\def\N{6}
\def\dotlw{1pt}

\pgfmathsetmacro{\chord}{2*\R*sin(180/\N)}
\pgfmathsetmacro{\siterraw}{min(0.18, 0.18*\chord)}
\pgfmathsetlengthmacro{\siter}{\siterraw cm}
\pgfmathsetlengthmacro{\sitegap}{1.35*\siter}
\pgfmathsetlengthmacro{\pairrx}{1.55*\siter}
\pgfmathsetlengthmacro{\pairry}{3.20*\siter}

\newcommand{\ringcoords}[2]{%
  \foreach \i in {1,...,\N}{
    \path (#1,#2) ++ ({360/\N*(\i-1)}:\R) coordinate (S-#1-#2-\i);
  }%
}
\newcommand{\drawsites}[2]{%
  \foreach \i in {1,...,\N}{
    \path (S-#1-#2-\i) coordinate (P);
    \draw[pairellipse] (P) ellipse [x radius=\pairrx, y radius=\pairry];

    \fill[black, opacity=0.18]
      ([yshift=\sitegap]P) ++(0,-0.12cm)
      ellipse [x radius=0.90*\siter, y radius=0.45*\siter];
    \fill[black, opacity=0.18]
      ([yshift=-\sitegap]P) ++(0,-0.12cm)
      ellipse [x radius=0.90*\siter, y radius=0.45*\siter];

    \shade[ball color=fermionRed]   ([yshift=\sitegap]P)  circle (\siter);
    \shade[ball color=fermionGreen] ([yshift=-\sitegap]P) circle (\siter);

    \ifodd\i
      \draw[
        pattern={Lines[angle=45,distance=2.5pt,line width=0.8pt]},
        pattern color=white!90, draw=black, line width=\dotlw
      ] ([yshift=\sitegap]P)   circle (\siter);
      \draw[
        pattern={Lines[angle=45,distance=2.5pt,line width=0.8pt]},
        pattern color=white, draw=black, line width=\dotlw
      ] ([yshift=-\sitegap]P)  circle (\siter);
    \else
      \draw[black, line width=\dotlw] ([yshift=\sitegap]P)   circle (\siter);
      \draw[black, line width=\dotlw] ([yshift=-\sitegap]P)  circle (\siter);
    \fi
  }%
}

\newcommand{\bondlabelParallel}[5]{%
  \pgfmathtruncatemacro{\j}{ifthenelse(#3<\N,#3+1,1)}
  \path (S-#1-#2-#3) -- (S-#1-#2-\j)
    node[midway, sloped, ann, #5]{#4};
}

\tikzset{siteidx/.style={font=\small\sffamily, fill=white, inner sep=1pt, fill opacity=0.85, text opacity=1}}

\tikzset{
  transarrow/.style={
    -{Latex[length=3.5mm,width=2.5mm]},
    line cap=round,
    draw=black!80,
    line width=1.8pt,
    double=white,
    double distance=0.9pt,
    preaction={draw=black!30, line width=3.2pt, opacity=0.55},
    blur shadow={
      shadow xshift=0.7pt, shadow yshift=-0.7pt,
      shadow blur steps=6, shadow opacity=0.35
    }
  }
}

\newcommand{\drawsitesWithIdx}[2]{%
  \foreach \i in {1,...,\N}{
    \path (S-#1-#2-\i) coordinate (P);
    \draw[pairellipse] (P) ellipse [x radius=\pairrx, y radius=\pairry];

    \fill[black, opacity=0.18]
      ([yshift=\sitegap]P) ++(0,-0.12cm)
      ellipse [x radius=0.90*\siter, y radius=0.45*\siter];
    \fill[black, opacity=0.18]
      ([yshift=-\sitegap]P) ++(0,-0.12cm)
      ellipse [x radius=0.90*\siter, y radius=0.45*\siter];

    \shade[ball color=fermionRed]   ([yshift=\sitegap]P)  circle (\siter);
    \shade[ball color=fermionGreen] ([yshift=-\sitegap]P) circle (\siter);

    \ifodd\i
      \draw[
        pattern={Lines[angle=45,distance=2pt,line width=0.6pt]},
        pattern color=black, draw=black, line width=\dotlw
      ] ([yshift=\sitegap]P)   circle (\siter);
      \draw[
        pattern={Lines[angle=45,distance=2pt,line width=0.6pt]},
        pattern color=black, draw=black, line width=\dotlw
      ] ([yshift=-\sitegap]P)  circle (\siter);
    \else
      \draw[black, line width=\dotlw] ([yshift=\sitegap]P)   circle (\siter);
      \draw[black, line width=\dotlw] ([yshift=-\sitegap]P)  circle (\siter);
    \fi

    \node[siteidx] at ($(#1,#2)!1.10!(P)$) {$n=\i$};
  }%
}

\newcommand{\drawlinksGeneral}[2]{%
  \foreach \i [evaluate=\i as \j using {ifthenelse(\i<\N,\i+1,1)}] in {1,...,\N}{
    \pgfmathtruncatemacro{\sty}{mod(\i,4)}%
    \ifcase\sty
      \def\mylink{linkGenA}%
    \or
      \def\mylink{linkGenB}%
    \or
      \def\mylink{linkGenC}%
    \or
      \def\mylink{linkGenD}%
    \fi
    \draw[\mylink] (S-#1-#2-\i) -- (S-#1-#2-\j);
  }%
}

\newcommand{\drawlinksUniform}[2]{%
  \foreach \i [evaluate=\i as \j using {ifthenelse(\i<\N,\i+1,1)}] in {1,...,\N}{
    \draw[linkTwist] (S-#1-#2-\i) -- (S-#1-#2-\j);
  }%
}

\newcommand{\drawlinksIdentity}[2]{%
  \foreach \i [evaluate=\i as \j using {ifthenelse(\i<\N,\i+1,1)}] in {1,...,\N}{
    \draw[linkId] (S-#1-#2-\i) -- (S-#1-#2-\j);
  }%
}

\newcommand{\bondlabel}[4]{%
  \pgfmathtruncatemacro{\j}{ifthenelse(#3<\N,#3+1,1)}
  \path let \p1=(S-#1-#2-#3), \p2=(S-#1-#2-\j) in
    node[ann, above=1pt, midway] at ($(\p1)!.5!(\p2)$) {#4};
}

\newcommand{\bondlabelOut}[5]{%
  \pgfmathparse{360/\N*(#3-1) + 180/\N}%
  \let\ang\pgfmathresult
  \path (#1,#2) ++(\ang:{\R + #5}) node[ann] {#4};
}

\newcommand{\siteLabelXY}[7][]{%
  \path (S-#2-#3-#4) ++(#5,#6) node[ann,#1]{#7};
}

\newcommand{\siteLabelRT}[7][]{%
  \pgfmathsetmacro{\ang}{360/\N*(#3-1)}%
  \path (S-#2-#3-#4) coordinate (P);
  \path node[ann,#1] at
    ($ (P)
      + #5*({cos(\ang)},{sin(\ang)})
      + #6*({-sin(\ang)},{cos(\ang)}) $) {#7};
}

\pgfmathtruncatemacro{\iA}{1}
\pgfmathtruncatemacro{\iB}{1+int(\N/3)}
\pgfmathtruncatemacro{\iC}{\N}

\ringcoords{-6}{0}
\drawlinksGeneral{-6}{0}
\drawsites{-6}{0}
\node[paneltitle,below=3mm] at (-6,-2.6) {(a) Generic link configuration};
\node[ann] at (-6,0) {$\hat P_N={\displaystyle \prod_{n=1}^{N}}\hat U_n$};

\bondlabelOut{-6}{0}{1}{$\hat U_{1}$}{0.1}
\bondlabelOut{-6}{0}{2}{$\hat U_{2}$}{0.1}
\bondlabelOut{-6}{0}{3}{$\hat U_{3}$}{0.1}

\pgfmathtruncatemacro{\imid}{1+int(\N/2)}
\bondlabelParallel{-6}{0}{4}{$\cdots$}{below=5.5pt}

\bondlabelOut{-6}{0}{\N}{$\hat U_{N}$}{0.1}

\siteLabelXY[anchor=west]{-6}{0}{1}{0.1cm}{0.73cm}{$i{=}1$}
\siteLabelXY[anchor=west]{-6}{0}{2}{-0.35cm}{0.75cm}{$i{=}2$}

\siteLabelXY[anchor=west]{-6}{0}{3}{-0.35cm}{0.75cm}{$i{=}3$}

\siteLabelXY[anchor=west]{-6}{0}{5}{-0.35cm}{-0.75cm}{$i{=}N-1$}

\siteLabelXY[anchor=west]{-6}{0}{6}{-0.35cm}{-0.75cm}{$i{=}N$}
\ringcoords{0}{0}
\drawlinksUniform{0}{0}
  
\node[ann] at (0,0.25) {{\large $\phi \in [0, \pi]$}};
\node[ann] at (0,-0.25) {{\large $\theta=2\phi/N$}};
\drawsites{0}{0}
\node[paneltitle,below=3mm] at (0,-2.6) {(b)  Uniform twist gauge (UT)};
\bondlabelOut{0}{0}{1}{{\large $e^{i\theta T^3}$}}{0.35}
\bondlabelOut{0}{0}{2}{{\large $e^{i\theta T^3}$}}{0.05}
\bondlabelParallel{0}{0}{3}{$\cdots$}{above=5.5pt} 
\bondlabelParallel{0}{0}{4}{$\cdots$}{below=5.5pt} 
\bondlabelParallel{0}{0}{5}{$\cdots$}{below=5.5pt} 
\bondlabelOut{0}{0}{6}{{\large $e^{i\theta T^3}$}}{0.2}

\ringcoords{6}{0}
\drawlinksIdentity{6}{0}
\draw[highlight] (S-6-0-\N) -- (S-6-0-1);
\drawsites{6}{0}
\node[paneltitle,below=3mm] at (6,-2.6) {(c) Boundary twist gauge (BT)};
\node[ann] at (6,0) {\large{$\Tr{\hat{P}_{N}}=2\cos \phi$}};
\bondlabelOut{6}{0}{1}{{\large $\mathbb{I}$}}{0.}
\bondlabelOut{6}{0}{2}{{\large $\mathbb{I}$}}{0.}
\bondlabelOut{6}{0}{3}{{\large $\mathbb{I}$}}{0.}
\bondlabelParallel{6}{0}{4}{$\cdots$}{below=5.5pt} 
\bondlabelParallel{6}{0}{5}{$\cdots$}{below=5.5pt} 

\bondlabelOut{6}{0}{\N}{{\large $e^{2i\phi T^3}$}}{0.3}

\draw[-{Latex[length=3.5mm,width=2.5mm]},thick] (-3.6,0) -- (-2.2,0)
  node[midway,above=0.5mm,fill=white,inner sep=1pt,font=\large] {$\Theta$};
\draw[-{Latex[length=3.5mm,width=2.5mm]},thick] (2.4,0) -- (3.8,0)
  node[midway,above=1mm,fill=white,inner sep=1pt,font=\large] {$\Theta_{\rm BT}$};

\end{tikzpicture}
\caption{Gauge fixing in periodic SU(2) lattice gauge theory.
(a) Generic link configuration on a spatial ring with
holonomy $P_N=\prod_{i=1}^N U_i$.
Each staggered cell contains two fermionic color modes,
represented in red and green. Striped and solid markers
distinguish odd (antimatter) and even (matter) cells,
respectively.
(b) Uniform-twist (UT) gauge, with
$U_i=e^{2i\phi T^3/N}$ on every link.
(c) Boundary-twist (BT) gauge, with $U_i=I$ for
$i<N$ and $U_N=e^{2i\phi T^3}$.
The operators $\Theta$ and $\Theta_{\rm BT}$
implement the gauge transformations indicated
by the arrows.}
\label{fig:gauges}
\end{figure*}
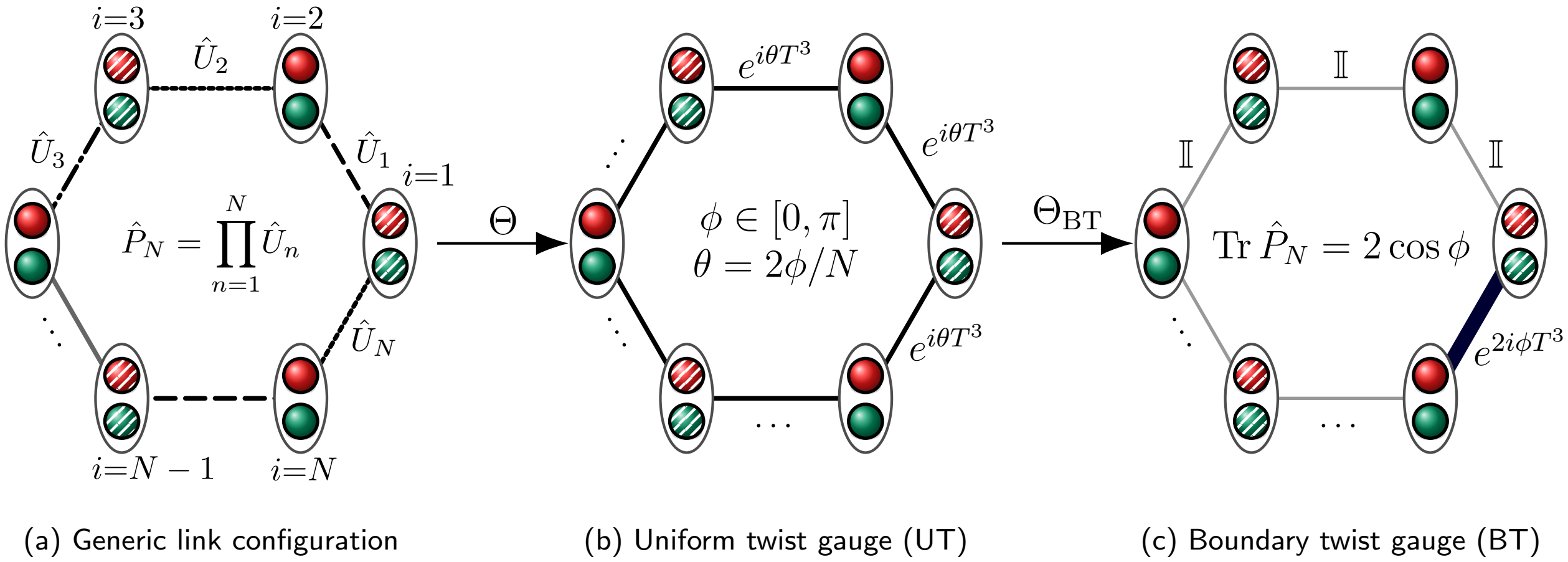

\section{Gauge-fixed theory on a ring}\label{sec:model}
\subsection{Kogut--Susskind Hamiltonian and Gauss's law}
We consider the Hamiltonian formulation of $(1+1)$-dimensional SU(2) lattice gauge theory \cite{KS} on a spatial circle of circumference $\mathcal L=Na$, with an even number $N$ of staggered cells and lattice spacing $a$. Each cell hosts a fundamental fermion doublet $f_i=(f_{ir},f_{ig})^T$; the two color modes are represented in Fig.~\ref{fig:gauges}. Throughout this work, we omit hats on operators unless required for clarity. In the real-hopping convention and with periodic boundary conditions, $f_{N+1}=f_1$, the microscopic Hamiltonian is
\begin{align}
 \mathcal H_{\rm KS}&=\frac{1}{2a}\sum_{i=1}^{N}
 (f_i^\dagger U_i f_{i+1}+\mathrm{h.c.})\nonumber\\
 &\quad+m\sum_{i=1}^{N}(-1)^i n_i
 +\frac{ag^2}{2}\sum_{i=1}^{N}\bm L_i^2,
 \label{eq:KS_ring}
\end{align}
where $m$ is the fermion mass, $g$ is the gauge coupling, $n_i=f_i^\dagger f_i$, and $U_i\in\SU$ is the link from cell $i$ to cell $i+1$. The generators in the fundamental representation are $T^b=\sigma^b/2$ ($b=1,2,3$), where $\sigma^b$ are the Pauli matrices, with the normalization
$\Tr(T^bT^c)=\delta_{bc}/2$. The local matter color charges are
$Q_i^b=f_i^\dagger T^b f_i$.

Each link carries left and right electric
generators $L_i^b$ and $R_i^b$, respectively,
with $\bm L_i^2=\bm R_i^2$.
We adopt the conventions
\begin{equation}
 [L_i^b,U_k]=\delta_{ik}T^bU_i,\qquad
 [R_i^b,U_k]=\delta_{ik}U_iT^b,
 \label{eq:electric_conventions}
\end{equation}
for which
\begin{align}
 [L_i^b,L_k^c]&=-i\delta_{ik}\epsilon^{bcd}L_i^d,
 \nonumber\\
 [R_i^b,R_k^c]&=i\delta_{ik}\epsilon^{bcd}R_i^d,
\end{align}
and $[L_i^b,R_k^c]=0$.
In the absence of external sources, physical
states satisfy
\begin{equation}
 (L_i^b-R_{i-1}^b-Q_i^b)\ket{\Psi_{\rm phys}}=0
 \label{eq:Gauss_ring}
\end{equation}
for every cell and color direction, with
indices taken modulo $N$. The local Fock basis is $\{0,r,g,2\}$, with the doubly occupied state defined by the ordered creation operators $f_{ir}^\dagger f_{ig}^\dagger$. Empty and doubly occupied cells carry spin zero under color SU(2), whereas singly occupied cells carry spin $1/2$. Odd cells are the antimatter cells of the staggered convention: the bare vacuum at large positive mass has doubly occupied odd cells and empty even cells. We work at zero baryon number, equivalently at half filling $N_{f}\equiv\sum_i n_i=N$.

\subsection{Spatial holonomy and uniform-twist gauge}

Under a local gauge transformation, the link and fermionic
variables transform as $U_i\mapsto g_iU_i g_{i+1}^\dagger$
and $f_i\mapsto g_i f_i$, respectively, with $g_i\in\SU$.
On an open lattice, successive color rotations can set
every link to the identity. On a ring, periodicity of
these rotations obstructs this construction.
Consider the spatial holonomy,
\begin{equation}
    P_N=U_1U_2\cdots U_N,
    \label{eq:ring_holonomy}
\end{equation}
which transforms under a periodic gauge transformation as
$P_N\mapsto g_1P_Ng_1^\dagger$.
Its eigenvalues are gauge invariant, so all links can be
set to the identity if and only if $P_N=I$.

Since $P_N$ is an SU(2) matrix, it can be diagonalized as
\begin{equation}
    P_N=S^\dagger P(\phi)S,
    \qquad P(\phi)=e^{2i\phi T^3},
\end{equation}
where $S\in\SU$ and the eigenvalues of $P_N$ are
$e^{\pm i\phi}$. The freedom to interchange these two
eigenvalues allows us to restrict the angle $\phi$ to the
interval $[0,\pi]$. A natural gauge-invariant
observable associated with this degree of freedom is the
spatial Wilson loop,
\begin{equation}
    \WW=\Tr P_N=2\cos\phi.
\end{equation}

The survival of gauge zero modes and their coupling
to matter have been studied in axial-gauge formulations
of two-dimensional QCD on a circle
~\cite{Lenz1994,Engelhardt1995}.
For SU($N_c$) lattice gauge theory,
Bringoltz~\cite{Bringoltz2009} derived the gauge-fixed
Hamiltonian by solving Gauss's law in Fourier space.
Here, we solve Gauss's law directly in real space.
As we shall see in Sec.~\ref{sec:basis}, the resulting
expressions for the interactions between color charges
allow us to recover the electric Casimir associated
with each link.

We first adopt the uniform-twist (UT) gauge,
illustrated in Fig.~\ref{fig:gauges}(b). In this gauge,
the holonomy is distributed uniformly over all the links,
\begin{equation}
    U_i^{\rm UT}=e^{2i\phi T^3/N},
    \qquad i=1,\ldots,N.
\end{equation}
This choice of gauge makes the two-cell
translation symmetry of the staggered Hamiltonian
manifest and allows the interaction kernels to be
expressed in terms of the relative positions of the
color charges. The explicit gauge transformation is
derived in Appendix~\ref{app:ut_ring}.
For $0<\phi<\pi$, the UT gauge retains a residual
U(1) gauge symmetry corresponding to global color
rotations about the third color axis. 

Introducing the dimensionless parameters
$x=(ag)^{-2}$ and $\mass=am$, we write the
Hamiltonian $H=a\mathcal H_{\rm KS}$ as
\begin{equation}
 H=\Hk+\mass\Hm+\frac{1}{2x}\He,
 \qquad \Hm=\sum_{i=1}^N(-1)^i n_i,
 \label{eq:H}
\end{equation}
where $\He$ denotes the electric Hamiltonian
$\sum_i\bm L_i^2$ expressed in the chosen gauge.
In the UT gauge, the kinetic term takes the form
\begin{equation}
 H_{\rm kin}^{\rm UT}=\frac12\sum_{i=1}^N
 (f_i^\dagger e^{2i\phi T^3/N}f_{i+1}
 +\mathrm{h.c.}).
 \label{eq:kin_ut_ring}
\end{equation}
It remains to express the electric Hamiltonian
in terms of the holonomy angle and the matter
charges. To this end, we now solve Gauss's law
in the UT gauge.

\subsection{Gauss-law reduction and the physical radial space}

In the UT gauge, the holonomy selects the third color
direction. We refer to this direction as longitudinal
(or Cartan) and to the first two as transverse.
Let $\Phi(f,\phi)$ denote the physical wavefunction
in the UT gauge, where $f$ labels the fermionic
configurations in the local Fock basis and $\phi$
is the holonomy angle.
We denote by $\mathcal E_i^a\Phi$ the result of
acting with the original left electric field before
evaluating the wavefunction at the gauge representative. As derived in Appendix~\ref{app:ut_ring},
the longitudinal and transverse components of
Gauss's law read
\begin{subequations}\label{eq:gauss_ut}
\begin{align}
 \mathcal E_i^3\Phi-\mathcal E_{i-1}^3\Phi
 &=Q_i^3\Phi,
 \label{eq:gauss_ut_long}\\
 \mathcal E_i^\pm\Phi
 -e^{\pm i\theta}\mathcal E_{i-1}^\pm\Phi
 &=Q_i^\pm\Phi,
 \label{eq:gauss_ut_trans}
\end{align}
\end{subequations}
where $\theta=2\phi/N$,
$\mathcal E_i^\pm=\mathcal E_i^1\pm i\mathcal E_i^2$,
and $Q_i^\pm=Q_i^1\pm iQ_i^2$.
Summing Eq.~\eqref{eq:gauss_ut_long} around the
ring gives
\begin{equation}
 Q_{\rm tot}^3\Phi=0,\qquad
 Q_{\rm tot}^3=\sum_i Q_i^3,
 \label{eq:cartan_neutral_ring}
\end{equation}
which is precisely the constraint associated with
the residual U(1) gauge symmetry.
Unlike on an open lattice with vanishing boundary
electric fields~\cite{Kuhn2015,Banuls,atas2021},
the matter need not form a global color singlet.
Furthermore, Eq.~\eqref{eq:gauss_ut_long} determines
only differences between longitudinal electric
fields, leaving their spatially uniform component
undetermined.
The transverse equations~\eqref{eq:gauss_ut_trans},
on the other hand, can be inverted uniquely on
the ring for $0<\phi<\pi$, since
$1-e^{\pm2i\phi}\ne0$.

Solving these equations and evaluating the
corresponding contributions to the electric energy,
as detailed in Appendix~\ref{app:inversion_ring},
yields the interactions between matter charges
\begin{align}
    H_{C,{\rm UT}}^\parallel
    &=\sum_{a,b}K^\parallel_{ab}Q_a^3Q_b^3,\\
    H_{C,{\rm UT}}^\perp
    &=\sum_{a,b}K^\perp_{ab}(\phi)Q_a^+Q_b^-,
\end{align}
where, defining $d=|a-b|$ and $r=(b-a)\bmod N$,
the interaction kernels are
\begin{align}
    K^\parallel_{ab}
    &=\frac{N^2-1}{12N}-\frac d2+\frac{d^2}{2N},
    \label{eq:Kpar_ring}\\
    K^\perp_{ab}(\phi)
    &=\frac{e^{2i\phi r/N}}{4\sin^2\phi}
    \left[N-r+r e^{-2i\phi}\right].
    \label{eq:Kroot_ring}
\end{align}
The longitudinal kernel satisfies
$\sum_b K^\parallel_{ab}=0$, while the transverse
kernel is Hermitian,
$K^\perp_{ba}(\phi)=[K^\perp_{ab}(\phi)]^*$.
Up to an overall normalization, these kernels
coincide with the equal-weight SU(2) specialization
of Eqs.~(3.41) and (3.45) of
Ref.~\cite{Feher2015}, with an additional constant
in the longitudinal kernel whose contribution
vanishes by virtue of
Eq.~\eqref{eq:cartan_neutral_ring}.

It remains to determine the contribution of the
uniform longitudinal electric field.
A simultaneous left rotation of all links by
$e^{i\epsilon T^3}$ preserves the UT gauge and
shifts the holonomy angle by $N\epsilon/2$.
Consequently, the uniform component of the
longitudinal electric field acts on the physical
wavefunction as
\begin{equation}
    \frac{1}{N}\sum_{i=1}^N\mathcal E_i^3\Phi
    =-\frac{i}{2}\partial_\phi\Phi.
    \label{eq:uniform_field_ring}
\end{equation}
Taking into account the radial Haar measure
$\dd\mu(\phi)=(2/\pi)\sin^2\phi\,\dd\phi$
in the physical inner product, the corresponding
contribution to the electric Hamiltonian is
\begin{equation}
    H_{\rm rad}
    =-\frac{N}{4\sin^2\phi}
    \partial_\phi\left(\sin^2\phi\,\partial_\phi\right).
    \label{eq:radial_haar_ring}
\end{equation}
It is convenient to absorb the square root of
the Haar weight into the wavefunction by defining
\begin{equation}
    \psi(f,\phi)=\sqrt{\frac{2}{\pi}}\sin\phi\,
    \Phi(f,\phi),
    \label{eq:flat_wavefunction_ring}
\end{equation}
so that the normalization condition becomes
$\sum_f\int_0^\pi\dd\phi\,|\psi(f,\phi)|^2=1$.
In this representation, the radial kinetic term
reduces to $-N(\partial_\phi^2+1)/4$, where the
constant ensures that the flux-free state has
zero electric energy. The derivation of the radial
operator and the boundary conditions imposed by
finiteness of the electric energy,
\begin{equation}
    \psi(f,0)=\psi(f,\pi)=0,
    \label{eq:radial_bc_ring}
\end{equation}
is given in Appendix~\ref{app:radial_ring}.

Combining the radial and Coulomb contributions,
we obtain the complete electric Hamiltonian in
the UT gauge,
\begin{align}
    H_e^{\rm UT}
    &=-\frac N4(\partial_\phi^2+1)
    +\sum_{a,b}K^\parallel_{ab}Q_a^3Q_b^3
    \nonumber\\
    &\quad+\sum_{a,b}K^\perp_{ab}(\phi)Q_a^+Q_b^-.
    \label{eq:he_ut_ring}
\end{align}

\subsection{Boundary-twist gauge and the reduced Hamiltonian}

While the uniform-twist gauge makes translation
symmetry manifest and facilitates the solution
of Gauss's law, the reconstruction of the local
electric structure is more transparent in a gauge
in which the holonomy is carried by a single link.
We therefore introduce the boundary-twist (BT)
gauge, illustrated in Fig.~\ref{fig:gauges}(c),
in which
\begin{equation}
    U_i^{\rm BT}=I,\quad i=1,\ldots,N-1,
    \qquad U_N^{\rm BT}=P(\phi).
\end{equation}
The closing link then serves as the reference
for the construction of the electric Casimirs
associated with the remaining links, as we shall
see in Sec.~\ref{sec:basis}.
The transformation from the UT to the BT gauge
is implemented on the radial wavefunctions by
the unitary operator
\begin{equation}
 \Theta_{\rm BT}(\phi)=e^{i\phi \mathcal D},\qquad
 \mathcal D=\frac{2}{N}\sum_{a=1}^N aQ_a^3.
 \label{eq:BT_ring}
\end{equation}
This transformation preserves both the total
fermion number $N_f$ and the total Cartan charge
$Q_{\rm tot}^3$. Its action on the fermionic
operators and the radial derivative is given by
\begin{align}
 \Theta_{\rm BT} f_n\Theta_{\rm BT}^\dagger
 &=e^{-2i\phi n T^3/N} f_n,\\
 \Theta_{\rm BT}\partial_\phi\Theta_{\rm BT}^\dagger
 &=\partial_\phi-i\mathcal D.
\end{align}

In what follows, we work in the BT gauge and omit
the superscript ${\rm BT}$.
Substituting the transformed fermionic operators
into Eq.~\eqref{eq:kin_ut_ring}, we find that
the hopping phases cancel on all bulk links,
while the closing link retains the full holonomy,
\begin{equation}
 \Hk=\frac12\sum_{i=1}^{N-1}
 (f_i^\dagger f_{i+1}+\mathrm{h.c.})
 +\frac12
 (f_N^\dagger P(\phi)f_1+\mathrm{h.c.}).
 \label{eq:kin}
\end{equation}
The mass term remains unchanged.
As shown in Appendix~\ref{app:bt_ring}, the
electric Hamiltonian becomes
\begin{equation}
 \He=-\frac N4\left[(\partial_\phi-i\mathcal D)^2+1\right]
 +H_C^\parallel+H_C^\perp(\phi).
 \label{eq:bt}
\end{equation}
Since the constant part of the longitudinal kernel
does not contribute in the Cartan-neutral sector,
the two Coulomb contributions can be written as
\begin{align}
 H_C^\parallel
 &=\sum_{a,b}\left[-\frac{|a-b|}{2}
 +\frac{(a-b)^2}{2N}\right]Q_a^3Q_b^3,
 \label{eq:cartan}\\
 H_C^\perp
 &=\frac{1}{4\sin^2\phi}
 \sum_{a,b}F_{ab}(\phi)Q_a^+Q_b^-,
 \label{eq:root}
\end{align}
where
\begin{equation}
 F_{ab}(\phi)=N-|a-b|
 +|a-b|e^{-2i\phi\operatorname{sgn}(b-a)}.
 \label{eq:F_bt}
\end{equation}
As a consequence of singling out the closing link,
the transverse kernel is no longer circulant.
The two-cell translation symmetry of the Hamiltonian
is nevertheless preserved by the unitary equivalence
between the UT and BT gauges.

\section{Analytical solution of the electric spectral problem}
\label{sec:basis}

Having eliminated the local gauge degrees of freedom,
we are left with an electric Hamiltonian involving a
single angular variable and nonlocal interactions
between matter charges. How then are the $N$ electric
representations of the original lattice encoded in
this Hamiltonian? In this section, we show that the
individual electric Casimirs can be recovered directly
from Eq.~\eqref{eq:bt} and construct their simultaneous
eigenfunctions analytically.

\subsection{Factorization into radial Casimirs}

We begin by noting that the local occupation operators
commute with the color charges, $[n_i,Q_j^a]=0$.
Consequently, the electric Hamiltonian preserves the
occupation number at every cell. We can therefore solve
the electric spectral problem separately for each
occupation configuration $\bm n=(n_1,\ldots,n_N)$
compatible with the total fermion number constraint
$N_f=N$.

To recover the electric contribution associated with
each link, we introduce the cumulative color charge
\begin{equation}
    \bm S_i=\sum_{a=1}^i\bm Q_a.
    \label{eq:cumulative_charge}
\end{equation}
This operator represents the total matter color charge
carried by the first $i$ cells of the lattice.
Since physical states belong to the Cartan-neutral
sector, we have
\begin{equation}
    S_N^3=Q_{\rm tot}^3=0.
\end{equation}
Moreover, the spatial average of the cumulative
Cartan charge can be expressed in terms of the
operator $\mathcal D$ introduced in Eq.~\eqref{eq:BT_ring},
\begin{equation}
    \frac{1}{N}\sum_{i=1}^N S_i^3
    =-\frac{\mathcal D}{2}.
    \label{eq:average_cartan}
\end{equation}

Using these cumulative charges, the longitudinal
interaction of Eq.~\eqref{eq:cartan} can be rewritten as
\begin{equation}
    H_C^\parallel
    =\sum_{i=1}^N\left(S_i^3+\frac{\mathcal D}{2}\right)^2.
    \label{eq:factorization_long}
\end{equation}
Thus, the nonlocal longitudinal interaction takes the
form of a sum of squared cumulative charges measured
relative to their spatial average.

For the transverse interaction, we introduce the
unitary operators
\begin{equation}
    G_i(\phi)=e^{-2i\phi S_i^3},
    \label{eq:Gi}
\end{equation}
which implement a Cartan rotation on the matter
fields of the first $i$ cells.
For a given pair of cells $a$ and $b$, precisely
$|a-b|$ of these rotations act on one of the two
cells alone, thereby introducing a relative phase
between their transverse charges. The remaining
$N-|a-b|$ rotations leave the product
$Q_a^+Q_b^-$ unchanged. Summing over all links thus reproduces the kernel
$F_{ab}(\phi)$ of Eq.~\eqref{eq:F_bt}, yielding
\begin{equation}
    H_C^\perp
    =\frac{1}{4\sin^2\phi}
    \sum_{i=1}^N G_i\bm Q_{\rm tot}^2G_i^\dagger,
    \label{eq:factorization_trans}
\end{equation}
where we have used the Cartan-neutrality constraint.
The explicit derivation of both factorization
identities is given in Appendix~\ref{app:kernels}.

These two identities allow us to reorganize the
electric Hamiltonian of Eq.~\eqref{eq:bt}.
In particular, using Eq.~\eqref{eq:average_cartan},
the radial kinetic term and the longitudinal
interaction combine according to
\begin{align}
    &-\frac{N}{4}(\partial_\phi-i\mathcal D)^2
    +\sum_{i=1}^N\left(S_i^3+\frac{\mathcal D}{2}\right)^2
    \nonumber\\
    &\qquad=-\frac14\sum_{i=1}^N
    (\partial_\phi+2iS_i^3)^2.
\end{align}
Including the transverse contribution, we can therefore
express the electric Hamiltonian as
\begin{equation}
    \He=\sum_{i=1}^{N}\mathcal C_i,
    \label{eq:sumC}
\end{equation}
where
\begin{equation}
    4\mathcal C_i=
    -(\partial_\phi+2iS_i^3)^2
    +\frac{G_i\bm Q_{\rm tot}^2G_i^\dagger}{\sin^2\phi}
    -1.
    \label{eq:Ci}
\end{equation}

The expression simplifies considerably for the closing link. Since
$S_N^3$ vanishes on the Cartan-neutral sector, the
corresponding operator reduces to
\begin{equation}
    4\mathcal C_N=
    -\partial_\phi^2
    +\frac{\bm Q_{\rm tot}^2}{\sin^2\phi}-1.
    \label{eq:CN}
\end{equation}
Furthermore, using
\begin{equation}
    G_i\partial_\phi G_i^\dagger
    =\partial_\phi+2iS_i^3,
\end{equation}
we find that every operator $\mathcal C_i$ is unitarily
related to $\mathcal C_N$,
\begin{equation}
    \mathcal C_i=G_i\mathcal C_NG_i^\dagger.
    \label{eq:Ci_unitary}
\end{equation}
The spectral problem for each individual contribution
can thus be reduced to that of a single reference
operator, $\mathcal C_N$.

Geometrically, the rotation $G_i$ relates the
representations in which the spatial holonomy
is concentrated on different links of the lattice.
The freedom to choose any of the $N$ links to
carry the holonomy also underlies the gauge-fixing
construction of Reshetikhin~\cite{Reshetikhin2023}
for periodic quantum spin Calogero--Moser chains.
Here, we recover the corresponding radial Casimirs
directly by factorizing the interactions of the
reduced electric Hamiltonian.

Although the operators $\mathcal C_i$ are unitarily
equivalent, this property alone does not imply that
they commute. In Appendix~\ref{app:comm}, we show
that each $\mathcal C_i$ is precisely the representation
of the original link Casimir $\bm L_i^2$ in the
gauge-fixed theory. Since the latter commute on
different links, we have
\begin{equation}
    [\mathcal C_i,\mathcal C_k]=0.
    \label{eq:Ci_commutation}
\end{equation}

\subsection{Electric spectrum of the reference link}
\label{sec:reference_spectrum}
Since the radial Casimirs are unitarily equivalent,
it is sufficient to first determine the spectrum of
the reference operator $\mathcal C_N$.
As discussed in Sec.~\ref{sec:model}, empty and
doubly occupied cells are color singlets, whereas
singly occupied cells transform under the spin-$1/2$
representation of SU(2). For a given occupation
configuration, we can therefore construct a basis
of matter states by coupling the color spins of
the singly occupied cells. The resulting states
$\ket{L,M,\beta}$ satisfy
\begin{align}
    \bm Q_{\rm tot}^2\ket{L,M,\beta}
    &=L(L+1)\ket{L,M,\beta},\\
    Q_{\rm tot}^3\ket{L,M,\beta}
    &=M\ket{L,M,\beta},
\end{align}
where $L$ is the total matter color spin, $M$ its
projection along the third color direction, and
$\beta$ distinguishes independent copies of the
same spin-$L$ representation.
The residual constraint $Q_{\rm tot}^3=0$
restricts the physical states to $M=0$ and
hence to integer values of $L$, including
nonsinglet matter states with $L>0$.

The eigenfunctions can therefore be written as $u(\phi)\langle f|L,0,\beta\rangle$, with radial equation obtained from Eq~(\ref{eq:CN})
\begin{equation}
 [-\partial_\phi^2+L(L+1)/\sin^2\phi]u=(4\lambda+1)u.
\end{equation}
The matter spin acts as an effective radial potential. As shown in Appendix~\ref{app:radial_spectrum}, the regular solutions vanish as $\phi^{L+1}$ near zero and as $(\pi-\phi)^{L+1}$ near $\pi$. Factoring out this behavior via $u=\sin^{L+1}\phi\,y(\cos\phi)$ reduces the equation to the Gegenbauer equation \cite{AbramowitzStegun1964}. Regularity quantizes the eigenvalues $4\lambda+1=(k+L+1)^2$, with $k\in\mathbb N_0$. Introducing $j=(k+L)/2$ gives
\begin{align}
    \lambda_j&=j(j+1),\\
    u_{j,L}(\phi)
    &=\mathcal N_{j,L}\sin^{L+1}\phi\,
    C_{2j-L}^{L+1}(\cos\phi),
    \label{eq:gegen}
\end{align}
with the restriction $2j-L\in\mathbb N_0$.
The normalization is derived in Appendix~\ref{app:radial_spectrum}. For a matter singlet the potential vanishes and $u_{j,0}=\sqrt{2/\pi}\sin[(2j+1)\phi]$.

We thus recover the SU(2) electric Casimir spectrum directly from the differential eigenvalue problem. The scalar equation agrees with the single-leaf electric equation of Ref.~\cite{Burbano} with the radial Haar factor absorbed into the wavefunction. Here $L$ originates from the dynamical matter. 

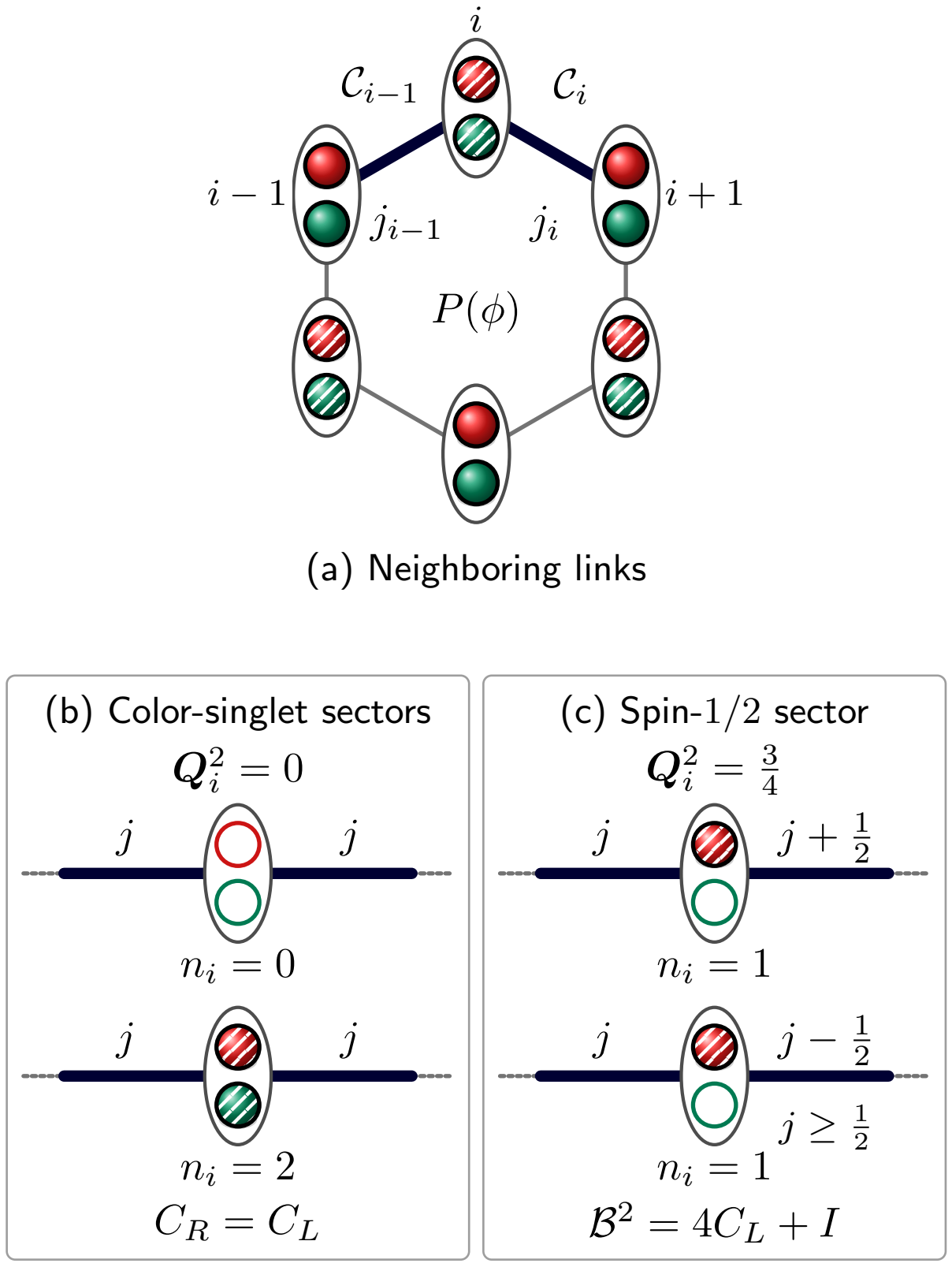
\begin{figure}[tbp]
\centering
\begin{tikzpicture}[scale=1.0]

\tikzset{
  srBond/.style={draw=black!55,line width=1.0pt,line cap=round},
  srActive/.style={draw=black!80!blue,line width=2.7pt,line cap=round},
  srFrame/.style={draw=black!38,line width=0.5pt,rounded corners=2pt},
  srCell/.style={draw=black!70,line width=0.8pt,fill=white},
  srAnn/.style={font=\normalsize,inner sep=1pt,fill=white},
  srPanel/.style={font=\small\sffamily},
  srSite/.style={font=\small\sffamily,inner sep=1pt,fill=white},
  srStripe/.style={pattern={Lines[angle=45,distance=2.5pt,line width=0.8pt]},pattern color=white!90,draw=none}
}
\colorlet{srRed}{red!90!white}
\colorlet{srGreen}{green!60!blue}

\newcommand{\srDrawCell}[2]{
  \begin{scope}[shift={#1}]
    \draw[srCell] (0,0) ellipse [x radius=0.279,y radius=0.576];
    \ifnum#2=0\relax
      \draw[srRed!80!black,line width=1pt,fill=white]
        (0,0.243) circle (0.18);
    \else
      \fill[black,opacity=0.18] (0,0.243) ++(0,-0.12) ellipse [x radius=0.162,y radius=0.081];
      \shade[ball color=srRed] (0,0.243) circle (0.18);
      \fill[srStripe] (0,0.243) circle (0.18);
      \draw[black,line width=1pt] (0,0.243) circle (0.18);
    \fi
    \ifnum#2=2\relax
      \fill[black,opacity=0.18] (0,-0.243) ++(0,-0.12) ellipse [x radius=0.162,y radius=0.081];
      \shade[ball color=srGreen] (0,-0.243) circle (0.18);
      \fill[srStripe] (0,-0.243) circle (0.18);
      \draw[black,line width=1pt] (0,-0.243) circle (0.18);
    \else
      \draw[srGreen!80!black,line width=1pt,fill=white]
        (0,-0.243) circle (0.18);
    \fi
  \end{scope}
}

\newcommand{\srLocal}[5]{
  \begin{scope}[shift={(#1,#2)}]
    \draw[srBond,densely dotted] (-1.80,0)--(-1.46,0);
    \draw[srBond,densely dotted] (1.46,0)--(1.80,0);
    \draw[srActive] (-1.46,0)--(-0.279,0);
    \draw[srActive] (0.279,0)--(1.46,0);
    \srDrawCell{(0,0)}{#3}
    \node[srAnn] at (-0.94,0.30) {$#4$};
    \node[srAnn] at (0.94,0.30) {$#5$};
    \node[srAnn] at (0,-0.78) {$n_i=#3$};
  \end{scope}
}

\begin{scope}[shift={(0,2.85)}]
  \def\srR{1.45}
  \foreach \k in {0,...,5}{
    \coordinate (srS\k) at ({90+60*\k}:\srR);
  }
  \draw[srBond] (srS0)--(srS1)--(srS2)--(srS3)--(srS4)--(srS5)--cycle;
  \draw[srActive] (srS1)--(srS0);
  \draw[srActive] (srS0)--(srS5);
  \foreach \k in {0,...,5}{
    \begin{scope}[shift={(srS\k)}]
      \draw[srCell] (0,0) ellipse [x radius=0.279,y radius=0.576];
      \fill[black,opacity=0.18] (0,0.243) ++(0,-0.12) ellipse [x radius=0.162,y radius=0.081];
      \shade[ball color=srRed] (0,0.243) circle (0.18);
      \fill[black,opacity=0.18] (0,-0.243) ++(0,-0.12) ellipse [x radius=0.162,y radius=0.081];
      \shade[ball color=srGreen] (0,-0.243) circle (0.18);
      \ifodd\k\relax
      \else
        \fill[srStripe] (0,0.243) circle (0.18);
        \fill[srStripe] (0,-0.243) circle (0.18);
      \fi
      \draw[black,line width=1pt] (0,0.243) circle (0.18);
      \draw[black,line width=1pt] (0,-0.243) circle (0.18);
    \end{scope}
  }
  \node[srSite] at (0,2.20) {$i$};
  \node[srSite] at (-1.92,0.73) {$i-1$};
  \node[srSite] at (1.92,0.73) {$i+1$};
  \node[srAnn] at (-0.8,1.63) {$\mathcal C_{i-1}$};
  \node[srAnn] at (0.8,1.63) {$\mathcal C_i$};
  \node[srAnn] at (-0.58,0.48) {$j_{i-1}$};
  \node[srAnn] at (0.58,0.48) {$j_i$};
  \node[srAnn] at (0,-0.26) {$P(\phi)$};
  \node[srPanel] at (0,-2.43) {(a) Neighboring links};
\end{scope}

\begin{scope}[shift={(0,-0.80)}]
\draw[srFrame] (-3.94,0.34) rectangle (-0.06,-4.56);
\srLocal{-2.0}{-1.32}{0}{j}{j}
\srLocal{-2.0}{-3.02}{2}{j}{j}
\node[srAnn] at (-2.0,-0.45) {$\bm Q_i^2=0$};
\node[srAnn] at (-2.0,-4.25) {$C_R=C_L$};
\node[srPanel] at (-2.0,0.02) {(b) Color-singlet sectors};

\draw[srFrame] (0.06,0.34) rectangle (3.94,-4.56);
\srLocal{2.0}{-1.32}{1}{j}{j+\frac12}
\srLocal{2.0}{-3.02}{1}{j}{j-\frac12}
\node[srAnn] at (2.0,-0.45) {$\bm Q_i^2=\frac34$};
\node[srSite] at (2.94,-3.45) {$j\geq\frac12$};
\node[srAnn] at (2.0,-4.25) {$\mathcal B^2=4C_L+I$};
\node[srPanel] at (2.0,0.02) {(c) Spin-$1/2$ sector};
\end{scope}

\end{tikzpicture}
\caption{Local selection rules for the electric representations on
  a spatial ring. As in Fig.~\ref{fig:gauges}, striped and solid
  markers distinguish odd (antimatter) and even (matter) cells.
  Cell $i$ is chosen odd for illustration; the selection rules apply
  to either parity. (a) The radial Casimirs $\mathcal C_{i-1}$ and
  $\mathcal C_i$ are associated with the two links adjacent to cell $i$
  (highlighted in blue). (b) An empty or doubly occupied cell carries
  zero color charge, so that the transformed Casimirs satisfy $C_R=C_L$ and the electric representation is
  unchanged. (c) A singly occupied cell carries color spin $1/2$.
  The differential identity $\mathcal B^2=4C_L+I$ gives the two possible
  outgoing representations $j\pm1/2$, with the lower branch allowed
  only for $j\geq1/2$. Here $j=j_{i-1}$. In (b) and (c), filled and
  hollow circles denote occupied and empty color modes, respectively.
  The singly occupied color mode in (c) is schematic: the two
  flux branches do not correspond to the two individual color components.}
\label{fig:local_rules}
\end{figure}

\subsection{Local selection rules from a differential identity}

Although the radial Casimirs commute, the electric
quantum numbers of neighboring links are constrained
by the matter occupation of the intervening cell.
To determine these constraints, we exploit the
unitary equivalence of the radial Casimirs established
in Eq.~\eqref{eq:Ci_unitary}.
Since the local Cartan charges commute with one
another, the operators defined in Eq.~\eqref{eq:Gi}
satisfy
\begin{equation}
    G_i=G_{i-1}e^{-2i\phi Q_i^3},
    \qquad G_0=I.
    \label{eq:Gi_recursion}
\end{equation}
It is therefore convenient to express the two
neighboring Casimirs in a common representation
by conjugating both operators by $G_{i-1}^\dagger$.
We define
\begin{align}
    C_L&=G_{i-1}^\dagger\mathcal C_{i-1}G_{i-1}
    =\mathcal C_N,
    \nonumber\\
    C_R&=G_{i-1}^\dagger\mathcal C_iG_{i-1}
    =e^{-2i\phi Q_i^3}C_Le^{2i\phi Q_i^3}.
    \label{eq:neighboring_casimirs}
\end{align}

For an empty or doubly occupied cell, the local
color charge vanishes, $\bm Q_i=0$.
Equation~\eqref{eq:neighboring_casimirs} then
reduces to $C_R=C_L$, and consequently
\begin{equation}
    j_i=j_{i-1},\qquad n_i=0,2.
\end{equation}

Consider now a singly occupied cell, for which
the local color charge $\bm Q_i$ acts as a
spin-$1/2$ operator.
To determine how this local charge relates the
spectra of the two neighboring Casimirs, we
separate it from the color charge of the
remaining cells,
\begin{equation}
    \bm Q_{\rm tot}=\bm Q_i+\bm Q_{\bar i},
    \qquad
    \bm Q_{\bar i}=\sum_{k\neq i}\bm Q_k.
\end{equation}
Since $\bm Q_{\bar i}^2$ commutes with both
$C_L$ and $C_R$, we can work in a sector of
fixed color spin $\tau$ of the remaining cells
and suppress the corresponding multiplicity index.

Since the red and green fermionic states carry
Cartan charges $+1/2$ and $-1/2$, respectively,
the constraint $Q_{\rm tot}^3=0$ restricts the
matter subspace for each allowed $\tau$ to the
two states
\begin{align}
    \ket{+}_\tau&=\ket{r}_i\otimes\ket{\tau,-1/2},
    \nonumber\\
    \ket{-}_\tau&=\ket{g}_i\otimes\ket{\tau,+1/2}.
    \label{eq:local_color_basis}
\end{align}
In this ordered basis, the local Cartan charge
and the total color Casimir are represented by
\begin{align}
    Q_i^3&=\frac12\sigma_z,
    \nonumber\\
    \bm Q_{\rm tot}^2&=a_\tau^2 I+a_\tau\sigma_x,
    \qquad a_\tau=\tau+\frac12.
    \label{eq:local_color_casimir}
\end{align}
The matrix elements of $\bm Q_{\rm tot}^2$ are
derived in Appendix~\ref{app:local_rules_identity}.
Throughout this derivation, the Pauli matrices act
on the two-dimensional subspace defined in
Eq.~\eqref{eq:local_color_basis}.

Using the differential expression of $\mathcal C_N$
in Eq.~\eqref{eq:CN}, the two neighboring Casimirs
can now be written as
\begin{align}
    4C_L
    &=-\partial_\phi^2 I
    +\frac{a_\tau^2 I+a_\tau\sigma_x}{\sin^2\phi}
    -I,
    \nonumber\\
    C_R&=e^{-i\phi\sigma_z}C_Le^{i\phi\sigma_z}.
    \label{eq:local_casimir_pair}
\end{align}

To relate their spectra, we evaluate the
difference between these two differential
operators. Since the transformation relating
$C_L$ and $C_R$ depends explicitly on $\phi$,
it modifies both the radial derivative and the
color potential.
As detailed in Appendix~\ref{app:local_rules_identity},
their difference can be expressed as
\begin{equation}
    C_R=C_L+\frac14 I+\frac12\mathcal B,
    \label{eq:CR_CL_B}
\end{equation}
where
\begin{equation}
    \mathcal B
    =-i\sigma_z\partial_\phi
    -a_\tau\sigma_x
    +a_\tau\cot\phi\,\sigma_y.
    \label{eq:B}
\end{equation}
Thus, the difference between the two second-order
radial Casimirs is expressed in terms of a
first-order differential operator.

Squaring $\mathcal B$ gives the differential
identity derived in
Appendix~\ref{app:local_rules_identity},
\begin{equation}
    \mathcal B^2=4C_L+I.
    \label{eq:B2}
\end{equation}
Equivalently, eliminating $\mathcal B$ between
Eqs.~\eqref{eq:CR_CL_B} and \eqref{eq:B2}
yields the symmetric quadratic relation
\begin{equation}
    (C_R-C_L)^2
    =\frac12(C_R+C_L)+\frac{3}{16}I.
    \label{eq:quadratic_casimir_relation}
\end{equation}
This identity constrains the joint spectrum of
the neighboring radial Casimirs without requiring
the explicit construction of their simultaneous
eigenfunctions.

Evaluating Eq.~\eqref{eq:quadratic_casimir_relation}
on a simultaneous eigenstate of $C_L$ and $C_R$,
with eigenvalues $j_{i-1}(j_{i-1}+1)$ and
$j_i(j_i+1)$, respectively, we obtain
\begin{align}
    &\left[(j_i-j_{i-1})^2-\frac14\right]
    \nonumber\\
    &\quad\times
    \left[(j_i+j_{i-1}+1)^2-\frac14\right]=0.
    \label{eq:factorized_selection_rule}
\end{align}
Since both electric quantum numbers are nonnegative,
the second factor is strictly positive. It follows
that $j_i=j_{i-1}\pm1/2$, with the lower branch
excluded when $j_{i-1}=0$.

Combining the results for the three local
occupation sectors, we finally obtain
\begin{equation}
    j_i=
    \begin{cases}
        j_{i-1},&n_i=0,2,\\
        j_{i-1}\pm\frac12,&n_i=1,
    \end{cases}
    \label{eq:rules}
\end{equation}
with $j_i\geq0$ and $j_N=j_0$. 
Figure~\ref{fig:local_rules} illustrates these
selection rules and their relation to the local
color content of each staggered cell.

These are precisely the angular-momentum coupling
rules of the conventional electric representation.
In that representation, coupling an incoming
electric spin $\bm J$ to a local matter spin
$\bm\sigma/2$ gives rise to the operator
\begin{equation}
    B=I+2\bm J\cdot\bm\sigma,
\end{equation}
which satisfies $B^2=4\bm J^2+I$.
Equation~\eqref{eq:B2} is the differential
counterpart of this angular-momentum identity.
Here, however, the selection rules are recovered
directly from the gauge-fixed differential
operators, without assuming the coupling between
electric and matter representations at the outset.

Equation~\eqref{eq:rules} establishes the necessary
compatibility conditions between neighboring
electric representations. For a given occupation
configuration $\bm n$, we call any sequence
$\bm j=(j_1,\ldots,j_N)$ satisfying these rules
and the periodicity condition $j_0=j_N$ an
admissible closed electric path.
To show that these conditions are also sufficient,
we now construct a simultaneous eigenfunction of
all the radial Casimirs for every such path.

\subsection{Construction of the joint electric eigenfunctions}

For a given occupation configuration
$\bm n=(n_1,\ldots,n_N)$, consider a closed electric path
\begin{equation}
    j_0\longrightarrow j_1\longrightarrow\cdots
    \longrightarrow j_N=j_0
\end{equation}
satisfying the local selection rules at every cell.
We denote the corresponding electric basis state
by $\ket{\bm n;\bm j}$.

We now construct this state in the gauge-fixed fermionic and holonomy basis
$\ket{f,\phi}=\ket{f}\otimes\ket{\phi}$.
Recall that the local fermionic Hilbert space is
spanned by the four states
$\ket{0}$, $\ket{r}$, $\ket{g}$ and $\ket{2}$.
A given occupation configuration $\bm n$ generally
corresponds to several fermionic configurations
$f=(f_1,\ldots,f_N)$, since a singly occupied cell
can contain either a red or a green fermion.
We denote by $\mathcal F_{\bm n}$ the set of
fermionic configurations compatible with $\bm n$.

In the flat-measure representation, we expand
the electric basis state as
\begin{equation}
    \ket{\bm n;\bm j}
    =
    \sum_{f\in\mathcal F_{\bm n}}
    \int_0^\pi\dd\phi\,
    \Psi_{\bm n,\bm j}(f,\phi)\ket{f,\phi},
    \label{eq:electric_basis_expansion}
\end{equation}
where
\begin{equation}
    \Psi_{\bm n,\bm j}(f,\phi)
    =
    \langle f,\phi|\bm n;\bm j\rangle.
\end{equation}
In the following, we show that these expansion
coefficients admit an exact matrix product
representation in terms of Clebsch--Gordan
coefficients and the spatial holonomy.

\subsubsection{Local coupling matrices}
Denoting the local matter spin by $s_i=0$
for $n_i=0,2$ and $s_i=1/2$ for $n_i=1$,
the selection rules of Eq.~\eqref{eq:rules}
correspond to the angular-momentum coupling
\begin{equation}
    j_{i-1}\otimes s_i\longrightarrow j_i.
\end{equation}
This suggests constructing the electric
eigenfunctions from the corresponding
Clebsch--Gordan coefficients.

For a fixed occupation configuration $\bm n$
and electric path $\bm j$, we associate with
each cell of the lattice a set of matrices $A_i^{f_i}$.
Their row and column indices are the magnetic
quantum numbers of the two adjacent electric
representations, and their matrix elements are
defined by
\begin{equation}
    [A_i^{f_i}]_{m_{i-1},m_i}
    =
    C^{j_i m_i}_{j_{i-1}m_{i-1},\,s_i q_{f_i}},
    \label{eq:CG}
\end{equation}
where $C^{JM}_{j_1m_1,\,j_2m_2}
=\langle j_1m_1,j_2m_2|JM\rangle$ denotes
the Clebsch--Gordan coefficient coupling spins
$j_1$ and $j_2$ to total spin $J$, and $q_{f_i}$
is the eigenvalue of the local Cartan charge
$Q_i^3$ on the state $\ket{f_i}$,
\begin{equation}
    q_r=\frac12,\qquad q_g=-\frac12,\qquad
    q_0=q_2=0.
\end{equation}
Each matrix $A_i^{f_i}$ thus has dimensions
$(2j_{i-1}+1)\times(2j_i+1)$.
Its matrix elements vanish unless the magnetic
selection condition
\begin{equation}
    m_i=m_{i-1}+q_{f_i}
    \label{eq:magnetic_selection}
\end{equation}
is satisfied. This relation expresses the conservation of
the third color component at each cell and is the
magnetic counterpart of the Cartan Gauss law in
Eq.~\eqref{eq:gauss_ut_long}. Consequently, for a
given fermionic configuration and closing magnetic
projection $m_0$, all intermediate projections are
determined by
\begin{equation}
    m_i=m_0+\sum_{k=1}^i q_{f_k}.
\end{equation}

For an empty or doubly occupied cell, the local
color spin vanishes and the adjacent electric
representations are identical. The corresponding
matrices reduce to the identity,
$A_i^{f_i}=I_{2j_i+1}$.
In all cases, $A_i^{f_i}$ is set to zero if
the fermionic label $f_i$ is incompatible with
the prescribed occupation $n_i$.

\begin{figure}[tbp]
\centering
\begin{tikzpicture}[font=\small,x=1cm,y=1cm]
\tikzset{
 cgTensor/.style={draw=fb,fill=fb!9,minimum size=.65cm,inner sep=2pt},
 gaugeTensor/.style={draw=fo,fill=fo!9,minimum height=.55cm,inner sep=2pt},
 magneticBond/.style={draw=fb,thick},
 physicalBond/.style={draw=black,thick},
 panelTitle/.style={font=\small\sffamily},
 stepArrow/.style={-{Latex[length=2.1mm]},thick},
 magneticLabel/.style={inner sep=2pt}
}
\newcommand{\exactRingRow}[1]{%
 \draw[magneticBond] (0,0)--(7.8,0)--(7.8,1.22)--(0,1.22)--cycle;
 \foreach \x/\k in {.45/1,2.75/2,5.05/3,7.35/4}{
  \node[cgTensor] (#1\k) at (\x,0) {$A_{\k}$};
  \draw[physicalBond] (#1\k.south)--++(0,-.35) node[below] {$f_{\k}$};
 }}
\begin{scope}[shift={(0,6.9)}]
 \node[panelTitle] at (3.9,1.88) {(a) Before gauge fixing};
 \exactRingRow{a}
 \foreach \x/\k in {1.6/1,3.9/2,6.2/3}{
  \node[gaugeTensor,font=\scriptsize] at (\x,0) {$D^{(j_{\k})}(U_{\k})$};
 }
 \node[gaugeTensor,minimum width=1.95cm] at (3.9,1.22) {$D^{(j_4)}(U_4)$};
 \node[magneticLabel,above] at (6.25,1.22) {$j_4=j_0$};
\end{scope}
\draw[stepArrow] (3.9,6.36)--(3.9,5.68);
\begin{scope}[shift={(0,3.45)}]
 \node[panelTitle] at (3.9,1.88) {(b) Boundary-twist gauge};
 \exactRingRow{b}
 \node[gaugeTensor,minimum width=1.95cm] at (3.9,1.22) {$D^{(j_0)}(P)$};
 \foreach \x/\k in {1.6/1,3.9/2,6.2/3}{
  \node[magneticLabel,above] at (\x,.06) {$m_{\k}$};
 }
 \node[magneticLabel,right] at (0,.74) {$m_0$};
 \node[magneticLabel,left] at (7.8,.74) {$m_4$};
\end{scope}
\draw[stepArrow] (3.9,2.91)--(3.9,2.23);
\node[anchor=west] at (4.02,2.57) {$G_2^\dagger$};
\begin{scope}
 \node[panelTitle] at (3.9,1.88) {(c) Holonomy on link $2$};
 \exactRingRow{c}
 \node[gaugeTensor,minimum width=1.42cm] (hol) at (3.9,0) {$D^{(j_2)}(P)$};
 \node[magneticLabel,above] at (1.6,.06) {$m_1$};
 \node[magneticLabel,above] at (hol.north) {$m_2$};
 \node[magneticLabel,above] at (6.2,.06) {$m_3$};
 \node[magneticLabel,above] at (3.9,1.22) {$m_4=m_0$};
\end{scope}
\end{tikzpicture}
\caption{Tensor representation of an electric eigenstate on a four-cell ring.
(a) Each link matrix $D^{(j_i)}(U_i)$ connects two Clebsch--Gordan
tensors $A_i$ and $A_{i+1}$.
(b) In the boundary-twist gauge, $U_1=U_2=U_3=I$ and $U_4=P(\phi)$.
The interior bonds still carry the magnetic indices $m_i=-j_i,\ldots,j_i$.
Summing over the magnetic indices and multiplying by $u_1(\phi)$
gives Eq.~\eqref{eq:exactMPS}.
(c) Acting with $G_2^\dagger$ moves the holonomy from the closing link
to link $2$, where it enters in representation $j_2$
[Eq.~\eqref{eq:cuttrace}]. The electric path and the order of
the local tensors remain unchanged.}
\label{fig:exact}
\label{fig:holonomy_move}
\end{figure}
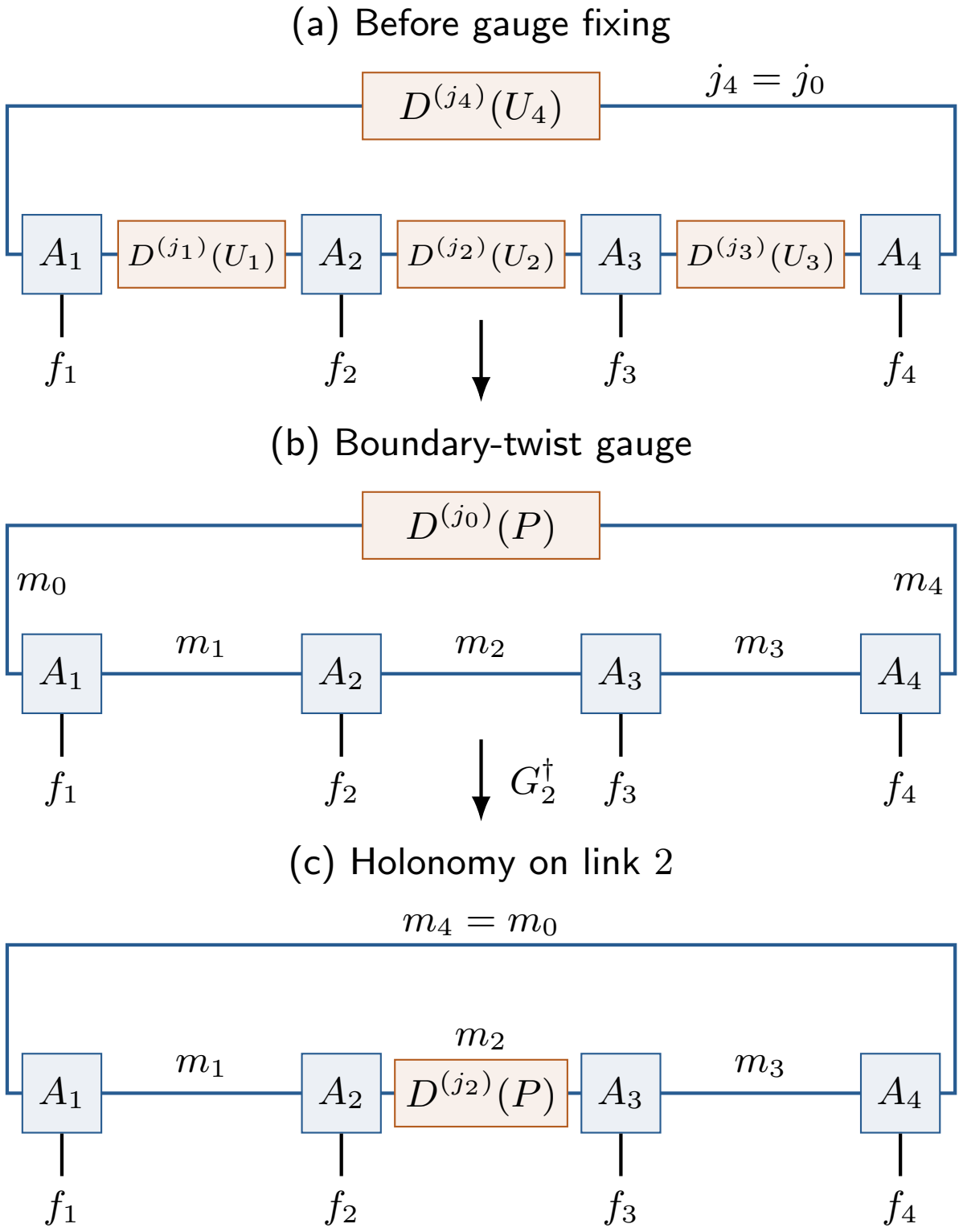
\subsubsection{Periodic contraction and holonomy dependence}

We now investigate how the contraction of the local Clebsch--Gordan matrices determines
the expansion coefficients
$\Psi_{\bm n,\bm j}(f,\phi)$.

For a fixed fermionic configuration $f$, contracting
the intermediate magnetic indices in the product
$A_1^{f_1}\cdots A_N^{f_N}$ yields a square matrix,
since periodicity requires $j_N=j_0$.
Taking the trace of this product would close the
magnetic path, but would not account for the
holonomy dependence of the wavefunction.

To understand how the holonomy enters the
construction, consider first a configuration
in which all cells are either empty or doubly
occupied. In this case, all local color charges
vanish, the electric representations are identical,
$j_0=\cdots=j_N=j$, and the local coupling matrices
reduce to identity matrices.
Taking the trace of their product would therefore
simply give $2j+1$, independently of $\phi$.

On the other hand, dividing the $L=0$ radial
eigenfunction of Eq.~\eqref{eq:gegen} in
Sec.~\ref{sec:reference_spectrum} by the Haar
factor $u_1(\phi)=\sqrt{2/\pi}\sin\phi$, we obtain
\begin{equation}
    \frac{u_{j,0}(\phi)}{u_1(\phi)}
    =
    \frac{\sin[(2j+1)\phi]}{\sin\phi}
    =
    \Tr[D^{(j)}(P(\phi))].
\end{equation}
The resulting expression is precisely the SU(2)
character of the holonomy in the spin-$j$
representation. This suggests inserting the
representation matrix of the holonomy into
the magnetic contraction.

The generalization to configurations containing
singly occupied cells can be understood by
considering the magnetic contraction prior to
gauge fixing, as illustrated in Fig.~\ref{fig:exact}a,b.
Each link variable $U_i$ enters the contraction
through its representation matrix $D^{(j_i)}(U_i)$.
In the boundary-twist gauge, all link matrices
are equal to the identity except the closing
link, which carries the spatial holonomy
$P(\phi)$. Since $D^{(j_i)}(I)=I_{2j_i+1}$,
only the representation matrix of the closing
link remains in the contraction.

In the diagonal color frame, the representation
matrix of the holonomy is given by
\begin{equation}
    [D^{(j)}(P(\phi))]_{mm'}
    =
    \delta_{mm'}e^{2im\phi}.
\end{equation}
We are therefore led to the following matrix
product representation of the expansion
coefficients in Eq.~\eqref{eq:electric_basis_expansion},
\begin{equation}
    \Psi_{\bm n,\bm j}(f,\phi)
    =
    u_1(\phi)\Tr\left[
        D^{(j_0)}(P(\phi))
        A_1^{f_1}\cdots A_N^{f_N}
    \right].
    \label{eq:exactMPS}
\end{equation}
Here, the factor $u_1(\phi)$ accounts for the
transformation from the Haar-weighted to the
flat-measure representation. 
The periodic contraction in Eq.~\eqref{eq:exactMPS}
is a particular realization of the generalized
trace functions introduced in the study of periodic
quantum spin Calogero--Moser systems
~\cite{Reshetikhin2023,ReshetikhinStokman2025}.
Here, the local intertwiners are expressed explicitly
in terms of the Clebsch--Gordan coefficients associated
with the staggered fermionic states.

The periodic contraction automatically enforces
the residual Gauss-law constraint. Indeed, summing
the magnetic selection rule of
Eq.~\eqref{eq:magnetic_selection} over all cells
and using $m_N=m_0$, we obtain
\begin{equation}
    \sum_{i=1}^N q_{f_i}=m_N-m_0=0.
\end{equation}
The expansion coefficients therefore vanish
for every fermionic configuration with nonzero
total Cartan charge.

\subsubsection{Joint electric eigenstates}

The states constructed from the matrix product
representation in Eq.~\eqref{eq:exactMPS} are
simultaneous eigenstates of all the radial Casimirs,
\begin{equation}
    \mathcal C_i\ket{\bm n;\bm j}
    =
    j_i(j_i+1)\ket{\bm n;\bm j}.
    \label{eq:joint_eigenvalue}
\end{equation}
The derivation of this result is given in
Appendix~\ref{app:joint_eigenstates}.
The main idea is to exploit the unitary relation
$\mathcal C_i=G_i\mathcal C_NG_i^\dagger$.
The action of $G_i^\dagger$ on the electric basis
state introduces local matter phases which can be
absorbed into the matrix product representation
using the magnetic selection rule satisfied by
the Clebsch--Gordan coefficients.
As a result, the holonomy insertion is moved from
the reference link $N$ to link $i$, as illustrated
in Fig.~\ref{fig:holonomy_move}c.

The action of the reference radial Casimir
$\mathcal C_N$ on the transformed state can then
be evaluated explicitly.
The terms arising from the radial derivatives
and the total matter color Casimir combine to
give the eigenvalue $j_i(j_i+1)$, independently
of the magnetic quantum numbers.
It follows that the electric Hamiltonian is
diagonal in the basis $\ket{\bm n;\bm j}$,
\begin{equation}
    H_e\ket{\bm n;\bm j}
    =
    \left[\sum_{i=1}^{N}j_i(j_i+1)\right]
    \ket{\bm n;\bm j}.
    \label{eq:electric_energy}
\end{equation}

\begin{figure*}[tbp]
\centering
\begin{tikzpicture}
\definecolor{hdBlue}{HTML}{285C91}
\definecolor{hdOrange}{HTML}{B45D20}
\definecolor{hdTeal}{HTML}{247D6B}
\begin{groupplot}[
  group style={group size=2 by 1,horizontal sep=1.7cm},
  width=7.0cm,height=4.8cm,scale only axis,
  axis line style={black!90,line width=.55pt},
  tick style={black!75,line width=.5pt},
  tick align=outside,
  xtick pos=left,
  ytick pos=left,
  tick label style={font=\small},
  label style={font=\small},
  major grid style={black!12,line width=.35pt},
  grid=major,
  legend style={font=\small,draw=none,fill=none,
    cells={anchor=west},inner sep=1pt},
  every axis plot/.append style={line width=.85pt},
]
\nextgroupplot[
  ymode=log, log basis y=10,
  xmin=3,xmax=41,ymin=1,ymax=1e25,
  xtick={4,12,20,28,40},
  ytick={1,1e5,1e10,1e15,1e20,1e25},
  xlabel={Number of cells $N$},ylabel={$d_{N,J}$},
  legend style={
    at={(0.03,0.60)},
    anchor=north west,
},
]
\addplot[hdBlue,no marks,forget plot] coordinates {
    (4,6.383076486e+00) (5,1.141839434e+01) (6,2.084704051e+01) (7,3.860121825e+01)
    (8,7.221626669e+01) (9,1.361722984e+02) (10,2.583687703e+02) (11,4.926899133e+02)
    (12,9.434293575e+02) (13,1.812835215e+03) (14,3.493783448e+03) (15,6.750630961e+03)
    (16,1.307254064e+04) (17,2.536445453e+04) (18,4.929963806e+04) (19,9.596948817e+04)
    (20,1.870789729e+05) (21,3.651407666e+05) (22,7.134912077e+05) (23,1.395616334e+06)
    (24,2.732463293e+06) (25,5.354512648e+06) (26,1.050106326e+07) (27,2.060952879e+07)
    (28,4.047631102e+07) (29,7.954464295e+07) (30,1.564153260e+08) (31,3.077436356e+08)
    (32,6.057939525e+08) (33,1.193089293e+09) (34,2.350825839e+09) (35,4.633998486e+09)
    (36,9.138368252e+09) (37,1.802806184e+10) (38,3.557853803e+10) (39,7.023888178e+10)
    (40,1.387106773e+11)
};
\addplot[hdBlue,only marks,mark=*,mark size=2.2pt,
  mark options={solid,fill=hdBlue!40,line width=.85pt}] coordinates {
    (4,6)
    (8,70)
    (12,924)
    (16,12870)
    (20,184756)
    (24,2704156)
    (28,40116600)
    (32,601080390)
    (36,9075135300)
    (40,137846528820)
};
\addlegendentry{$J=0$}
\addplot[hdOrange,no marks,forget plot] coordinates {
    (4,7.082770051e+01) (5,2.162911845e+02) (6,6.741225875e+02) (7,2.130866135e+03)
    (8,6.805356443e+03) (9,2.190611176e+04) (10,7.095405772e+04) (11,2.309785111e+05)
    (12,7.550365581e+05) (13,2.476723987e+06) (14,8.148467764e+06) (15,2.687726190e+07)
    (16,8.885080044e+07) (17,2.942981679e+08) (18,9.764869637e+08) (19,3.245014076e+09)
    (20,1.079864019e+10) (21,3.598032687e+10) (22,1.200201305e+11) (23,4.007672275e+11)
    (24,1.339495258e+12) (25,4.480922990e+12) (26,1.500173514e+13) (27,5.026167629e+13)
    (28,1.685118779e+14) (29,5.653289400e+14) (30,1.897711865e+15) (31,6.373833825e+15)
    (32,2.141890564e+16) (33,7.201218357e+16) (34,2.422223284e+17) (35,8.150988755e+17)
    (36,2.743997738e+18) (37,9.241124483e+18) (38,3.113325777e+19) (39,1.049239774e+20)
    (40,3.537266136e+20)
};
\addplot[hdOrange,only marks,mark=square*,mark size=2.2pt,
  mark options={solid,fill=hdOrange!40,line width=.85pt}] coordinates {
    (4,74)
    (8,6738)
    (12,745796)
    (16,87966418)
    (20,10711578924)
    (24,1330479035988)
    (28,167539375420232)
    (32,21310740213835474)
    (36,2731680035468195996)
    (40,352297521298969221788)
};
\addlegendentry{$J=1$}
\addplot[hdTeal,no marks,forget plot] coordinates {
    (4,1.057204570e+02) (5,3.528999306e+02) (6,1.202287958e+03) (7,4.154154553e+03)
    (8,1.450221115e+04) (9,5.102764324e+04) (10,1.806651195e+05) (11,6.428734907e+05)
    (12,2.297094092e+06) (13,8.236548863e+06) (14,2.962105244e+07) (15,1.067988118e+08)
    (16,3.859220620e+08) (17,1.397277561e+09) (18,5.067788019e+09) (19,1.840879833e+10)
    (20,6.696298274e+10) (21,2.438864590e+11) (22,8.892697980e+11) (23,3.245850499e+12)
    (24,1.185862559e+13) (25,4.336282036e+13) (26,1.586895758e+14) (27,5.811667225e+14)
    (28,2.129860468e+15) (29,7.810497846e+15) (30,2.865923780e+16) (31,1.052184656e+17)
    (32,3.864963255e+17) (33,1.420400891e+18) (34,5.222470495e+18) (35,1.921007139e+19)
    (36,7.069021430e+19) (37,2.602299235e+20) (38,9.583272674e+20) (39,3.530375396e+21)
    (40,1.300980368e+22)
};
\addplot[hdTeal,only marks,mark=triangle*,mark size=2.8pt,
  mark options={solid,fill=hdTeal!40,line width=.85pt}] coordinates {
    (4,146)
    (8,16530)
    (12,2418512)
    (16,392913810)
    (20,67243836696)
    (24,11844547349520)
    (28,2123282774606468)
    (32,385103635347992466)
    (36,70436354305851343976)
    (40,12965594396153462891480)
};
\addlegendentry{$J=2$}
\nextgroupplot[
  xmin=-.25,xmax=8.25,ymin=.65,ymax=1.44,
  xtick={0,2,4,6,8},ytick={.7,.9,1.1,1.3},
  xlabel={Electric cutoff $J$},ylabel={$p_J=\ln\rho_J$},
]
\addplot[red,densely dashed,no marks] coordinates {
  (-.25,1.38629436112) (8.25,1.38629436112)
};
\node[anchor=south east,font=\small,text=red,inner sep=2pt]
  at (axis cs:0.68,1.32) {$\ln 4$};
\addplot[black,mark=*,mark size=1.9pt,
  mark options={solid,fill=black!40,line width=.8pt}] coordinates {
  (0,0.69314718056)
  (0.5,1.09861228867)
  (1,1.22794717730)
  (1.5,1.28593078128)
  (2,1.31695789692)
  (2.5,1.33551086724)
  (3,1.34749091780)
  (3.5,1.35567669819)
  (4,1.36151820964)
  (4.5,1.36583293341)
  (5,1.36911047334)
  (5.5,1.37165868898)
  (6,1.37367907809)
  (6.5,1.37530803218)
  (7,1.37664055290)
  (7.5,1.37774446454)
  (8,1.37866924014)
 };
\end{groupplot}
\coordinate (hdInset) at ([xshift=1.cm,yshift=-.14cm]group c1r1.north west);
\begin{axis}[
  at={(hdInset)},
  anchor=north west,
  width=2.60cm,height=1.15cm,scale only axis,
  xmin=3,xmax=41,ymode=log,log basis y=10,ymin=.05,ymax=40,
  xtick={4,20,40},ytick={.1,1,10},
  yticklabels={$0.1$,$1$,$10$},
  xlabel={$N$},ylabel={$\epsilon_{N,J}$ (\%)},
  tick align=outside,xtick pos=left,ytick pos=left,
  tick label style={font=\tiny},
  label style={font=\scriptsize},
  xlabel style={at={(axis description cs:.5,-.20)},anchor=north},
  ylabel style={at={(axis description cs:-.15,.5)},anchor=south},
  axis line style={black!90,line width=.4pt},
  tick style={black!75,line width=.4pt},
  major tick length=2pt,
  axis background/.style={fill=white},
  grid=major,major grid style={black!12,line width=.25pt},
  every axis plot/.append style={line width=.6pt},
]
\addplot[hdBlue,mark=*,mark size=.8pt,mark options={solid,fill=hdBlue!40,line width=.4pt}] coordinates {
  (4,6.38461) (6,4.23520) (8,3.16610) (10,2.52729)
  (12,2.10274) (14,1.80022) (16,1.57374) (18,1.39786)
  (20,1.25732) (22,1.14245) (24,1.04681) (26,0.96594)
  (28,0.89666) (30,0.83666) (32,0.78418) (34,0.73790)
  (36,0.69677) (38,0.65999) (40,0.62689)
};
\addplot[hdOrange,mark=square*,mark size=.8pt,mark options={solid,fill=hdOrange!40,line width=.4pt}] coordinates {
  (4,4.28689) (6,0.27772) (8,0.99965) (10,1.27613)
  (12,1.23902) (14,1.12441) (16,1.00536) (18,0.90074)
  (20,0.81278) (22,0.73934) (24,0.67767) (26,0.62534)
  (28,0.58046) (30,0.54157) (32,0.50756) (34,0.47757)
  (36,0.45092) (38,0.42709) (40,0.40565)
};
\addplot[hdTeal,mark=triangle*,mark size=.8pt,mark options={solid,fill=hdTeal!40,line width=.4pt}] coordinates {
  (4,27.58873) (6,18.54418) (8,12.26733) (10,7.94978)
  (12,5.02036) (14,3.06453) (16,1.77946) (18,0.94782)
  (20,0.41766) (22,0.08526) (24,0.11886) (26,0.24055)
  (28,0.30979) (30,0.34598) (32,0.36164) (34,0.36475)
  (36,0.36041) (38,0.35182) (40,0.34097)
};
\end{axis}
\node[anchor=south west,font=\small\bfseries,inner sep=0pt]
  at ([yshift=5pt]group c1r1.north west) {(a)};
\node[anchor=south west,font=\small\bfseries,inner sep=0pt]
  at ([yshift=5pt]group c2r1.north west) {(b)};
\end{tikzpicture}
\caption{Growth of the physical Hilbert-space dimension at half
filling. (a) Exact dimensions (symbols), obtained from
Eq.~\eqref{eq:count_exact}, and their large-$N$ asymptotic forms
(solid lines), given by Eq.~\eqref{eq:count_asymptotic} for $J>0$
and by $d_{N,0}\sim 2^N\sqrt{2/(\pi N)}$ for $J=0$.
The inset shows the relative error
$\epsilon_{N,J}=100|d_{N,J}^{\rm asymp}/d_{N,J}-1|$
in percent, with the same colors as the main panel. The non-monotonic behavior of the relative error
originates from the competition between the
algebraic finite-size corrections to the
dominant contribution and the exponentially
suppressed contributions of the remaining
transfer-matrix eigenvalues. The minima in
the inset correspond to an approximate
cancellation of these corrections.
(b) Exponential growth rate $p_J=\ln\rho_J$ for the allowed
integer and half-integer cutoffs. The dashed line denotes
$\ln 4$, the growth rate of the gauge-fixed radial basis at
fixed sine-mode cutoff $M$.}
\label{fig:hilbert_dimension}
\end{figure*}
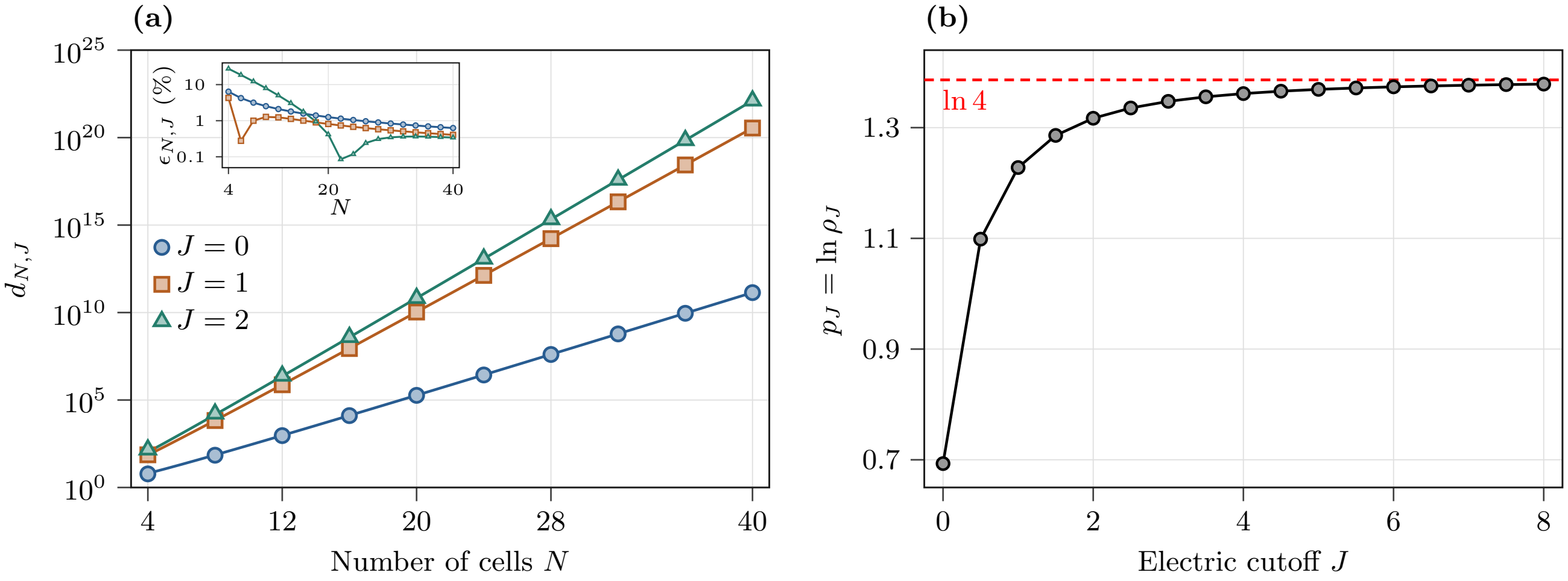

\subsubsection{Orthonormality and completeness}

For a given occupation configuration, each allowed
representation $j_i$ appears only once in the
Clebsch--Gordan decomposition of $j_{i-1}\otimes s_i$.
Consequently, specifying an admissible electric path
$\bm j=(j_1,\ldots,j_N)$ uniquely determines the
sequence of local Clebsch--Gordan matrices, once
their phase and normalization conventions are fixed.

In Appendix~\ref{app:cg}, we show that the Haar
integral of the squared trace amplitude, summed
over the fermionic configurations, gives unit norm.
States with different occupation configurations
are orthogonal by construction, whereas distinct
electric paths at fixed occupations differ in
at least one of the eigenvalues of the radial
Casimirs. The resulting states therefore satisfy
\begin{equation}
    \langle\bm n';\bm j'|\bm n;\bm j\rangle
    =\delta_{\bm n',\bm n}\delta_{\bm j',\bm j}.
    \label{eq:electric_orthonormality}
\end{equation}

To establish completeness, we compare the number
of admissible closed electric paths at fixed
$\bm n$ and $j_0$ with the dimension of the
corresponding eigenspace of $\mathcal C_N$.
Recall that, for a given electric quantum number
$j_0$, the radial spectral problem admits matter
color spins $L\leq 2j_0$. Denoting by
$d_{\bm n}(L)$ the multiplicity of spin $L$ in
the decomposition of the matter Hilbert space,
the dimension of this eigenspace is therefore
\begin{equation}
    \dim\mathcal H_{\bm n,j_0}
    =\sum_{L=0}^{2j_0}d_{\bm n}(L).
    \label{eq:radial_eigenspace_dimension}
\end{equation}
As shown in Appendix~\ref{app:cg}, the same
expression counts the number of admissible
closed electric paths starting and ending in
the representation $j_0$. This equality follows
from the equivalence of two orders of angular-momentum
coupling, in which the local matter spins are
either coupled successively to the electric
representation or first combined into a total
matter spin $L$. The orthonormal states constructed
in Eq.~\eqref{eq:exactMPS} thus form a complete
basis of the physical Hilbert space.

The resulting construction is equivalent to the
standard spin-network representation
~\cite{Baez1996,BaezKrasnov} restricted to a
tree-fixed periodic lattice.
At fixed occupations, the corresponding
invariant-tensor spaces also follow from the
untwisted cyclic reduction of Ref.~\cite{Feher2015}.

The present derivation establishes this correspondence
explicitly in the staggered fermionic Fock basis.
In particular, the electric eigenvalue equations
are verified directly for the radial differential
Casimirs obtained by solving Gauss's law.

Since each electric basis state is also characterized
by a definite occupation configuration $\bm n$,
the action of the staggered mass Hamiltonian is
simply given by
\begin{equation}
    \Hm\ket{\bm n;\bm j}
    =
    \left[
        \sum_{i=1}^{N}(-1)^in_i
    \right]\ket{\bm n;\bm j}.
    \label{eq:mass_eigenvalue}
\end{equation}
Both the electric and mass contributions to the
Hamiltonian are therefore diagonal in this basis,
while the kinetic term couples different occupation
configurations and electric paths.

\subsection{Connection between the holonomy and electric representations}
\label{sec:spectralconsequences}
The orthonormality and completeness of the electric
basis allow us to establish an explicit unitary
transformation between the fermion--holonomy and
electric representations of the physical Hilbert space.
Let $\mathcal P_{\rm adm}$ denote the set of admissible
closed electric paths and their associated occupation
configurations. An arbitrary physical state $\ket{\psi}$
can be expanded either in the electric basis,
\begin{equation}
    \ket{\psi}
    =
    \sum_{(\bm n,\bm j)\in\mathcal P_{\rm adm}}
    c_{\bm n,\bm j}\ket{\bm n;\bm j},
\end{equation}
or in the fermion--holonomy basis,
\begin{equation}
    \ket{\psi}
    =
    \sum_f\int_0^\pi\dd\phi\,
    \psi(f,\phi)\ket{f,\phi},
\end{equation}
where $c_{\bm n,\bm j}=\langle\bm n;\bm j|\psi\rangle$
and $\psi(f,\phi)=\langle f,\phi|\psi\rangle$ are
the corresponding expansion coefficients.
Using the matrix product representation of the
overlaps $\Psi_{\bm n,\bm j}(f,\phi)
=\langle f,\phi|\bm n;\bm j\rangle$ derived in
Eq.~\eqref{eq:exactMPS}, we obtain
\begin{equation}
    \psi(f,\phi)
    =
    \sum_{(\bm n,\bm j)\in\mathcal P_{\rm adm}}
    c_{\bm n,\bm j}\Psi_{\bm n,\bm j}(f,\phi).
    \label{eq:basisbridge}
\end{equation}
Conversely, the electric basis coefficients are
given by
\begin{equation}
    c_{\bm n,\bm j}
    =
    \sum_f\int_0^\pi\dd\phi\,
    \Psi_{\bm n,\bm j}^*(f,\phi)\psi(f,\phi).
    \label{eq:inversebridge}
\end{equation}

This transformation allows us to exploit the
local structure of the Hamiltonian in the
electric representation while retaining direct
access to the probability distribution of the
spatial holonomy.

\subsection{Electric cutoff and basis dimension}

The physical Hilbert space remains infinite
dimensional even at finite $N$, since electric
flux of arbitrarily large magnitude can circulate
around the ring. In the electric representation,
a gauge-invariant truncation can be introduced
by restricting the representations on every link
to $0\leq j_i\leq J$. We denote the projector
onto the corresponding electric paths by $P_J$.

To determine the dimension of the truncated Hilbert
space, we label each electric representation by
$k_i=2j_i$ and assign a weight $z^{n_i}$ to the
occupation of each cell. The local selection
rules~\eqref{eq:rules} then define the transfer
matrix
\begin{equation}
    T(z)=(1+z^2)I+zA_{2J+1},
    \label{eq:count_transfer}
\end{equation}
where
\begin{equation}
    [A_{2J+1}]_{kk'}
    =\delta_{k,k'+1}+\delta_{k,k'-1},
\end{equation}
with $k,k'=0,\ldots,2J$.
The diagonal elements describe empty or doubly
occupied cells, while the off-diagonal elements
describe singly occupied cells.
Taking the trace of $T(z)^N$ imposes periodicity
of the electric path, and extracting the coefficient
of $z^N$ selects the sector at half filling,
\begin{equation}
    d_{N,J}=[z^N]\Tr[T(z)^N].
    \label{eq:count}
\end{equation}

Since $A_{2J+1}$ is a symmetric tridiagonal
Toeplitz matrix with vanishing diagonal and unit
off-diagonal entries, its eigenvalues are known
analytically~\cite{BrouwerHaemers2012},
\begin{equation}
    \lambda_q
    =
    2\cos\left(\frac{q\pi}{2J+2}\right),
    \qquad q=1,\ldots,2J+1.
    \label{eq:count_eigenvalues}
\end{equation}
The generating function can therefore be evaluated
in closed form. As derived in
Appendix~\ref{app:count}, the dimension at
half filling is given by
\begin{equation}
    d_{N,J}
    =
    \sum_{r=0}^{N/2}
    \frac{N!}{(2r)![(N/2-r)!]^2}
    \sum_{q=1}^{2J+1}\lambda_q^{2r}.
    \label{eq:count_exact}
\end{equation}
Each term counts the states containing $2r$
singly occupied cells, $N/2-r$ empty cells,
and $N/2-r$ doubly occupied cells.
Setting $z=1$ in the generating function instead
gives the dimension summed over all fermion-number
sectors. We thus recover the periodic
KS and LSH dimensions reported in Table~III
of Ref.~\cite{Davoudi}, with the identification
$\Lambda=2J$.

For fixed $J>0$ and large even $N$,
Eq.~\eqref{eq:count_exact} gives
\begin{equation}
    d_{N,J}
    \sim
    \sqrt{\frac{\rho_J}{\pi N}}\,
    \rho_J^N,
    \label{eq:count_asymptotic}
\end{equation}
where
\begin{equation}
    \rho_J=2+2\cos\left(\frac{\pi}{2J+2}\right).
    \label{eq:rho_J}
\end{equation}
By comparison, truncating the gauge-fixed radial
basis to $M$ sine modes gives a Hilbert space of
dimension $M\binom{N}{N/2}^{2}$, since Cartan
neutrality and half filling require $N/2$ fermions
of each color. Since $\rho_J<4$ for any finite
$J$, the electric basis has a smaller exponential
growth rate at fixed cutoff. The two truncations
are, however, different, and their efficiency must
be assessed through the convergence of physical
observables.

Figure~\ref{fig:hilbert_dimension}(a) shows the
agreement between the exact dimensions and their
asymptotic forms, while
Fig.~\ref{fig:hilbert_dimension}(b) illustrates
the dependence of the exponential growth rate
$\ln\rho_J$ on the electric cutoff and its
convergence to $\ln 4$.

\section{Hamiltonian in the electric basis}
\label{sec:mpo}
Although solving Gauss's law introduces long-range
interactions between the matter charges in the
holonomy representation, the Hamiltonian in the
electric basis involves only local terms.
We now derive these terms and use them to construct
the Hamiltonian matrix at a finite electric cutoff $J$.

\subsection{Local representation of physical states}

Since the selection rules in
Eq.~\eqref{eq:rules} relate the occupation of each
cell to the electric representations on its two
neighboring links, we associate with cell $i$ the
local label
\begin{equation}
    p_i=(j_{i-1},n_i,j_i).
    \label{eq:local_label}
\end{equation}
Writing $h=j+1/2$, the allowed labels can be
classified into four families,
\begin{align}
    A_j&=(j,0,j), & B_j&=(j,2,j),\\
    E_j&=(j,1,h), & F_j&=(h,1,j).
    \label{eq:allowed_labels}
\end{align}
At a given electric cutoff $J$, the first two
families contain $2J+1$ labels each, with
$0\leq j\leq J$, while the last two contain
$2J$ labels each, with $0\leq j\leq J-1/2$.
Denoting by $\mathcal H_i$ the local Hilbert space
spanned by the corresponding states $\ket{p_i}$,
we have
\begin{equation}
    d_{\rm loc}=\dim\mathcal H_i=8J+2,
    \label{eq:local_dimension}
\end{equation}
as in the LSH formulation of Ref.~\cite{Gupta2026}.

Each electric basis state can now be represented
as a product of local states,
\begin{equation}
    \ket{\bm n;\bm j}
    \longleftrightarrow
    \bigotimes_{i=1}^{N}\ket{p_i}.
    \label{eq:local_embedding}
\end{equation}
Since each link representation appears in the
local labels of both neighboring cells, only
product states satisfying the electric matching
conditions
\begin{equation}
    j_{R,i}=j_{L,i+1},
    \qquad i=1,\ldots,N,
    \label{eq:flux_matching}
\end{equation}
with periodic identification $N+1\equiv1$,
and the half-filling constraint $\sum_i n_i=N$
belong to the physical basis.

Assigning the electric energy of link $i$ to cell
$i$, the mass and electric contributions to the
Hamiltonian can be written as a sum of on-site
operators,
\begin{equation}
    \mass\Hm+\frac{1}{2x}\He
    =\sum_{i=1}^{N}H_i.
\end{equation}
These operators are diagonal in the local basis,
with matrix elements
\begin{equation}
    \bra{p}H_i\ket{p}
    =\mass(-1)^i n
    +\frac{j_R(j_R+1)}{2x},
    \label{eq:diagonal_energy_elecbasis}
\end{equation}
where $p=(j_L,n,j_R)$.

\subsection{Matrix elements of the kinetic Hamiltonian}
Using the expansion coefficients derived in
Eq.~\eqref{eq:exactMPS}, the matrix elements
of the kinetic Hamiltonian can be written as
\begin{align}
    &\bra{\bm n';\bm j'}\Hk\ket{\bm n;\bm j}
    \nonumber\\
    &\quad=
    \sum_{f',f}\int_0^\pi\dd\phi\,
    \Psi_{\bm n',\bm j'}^*(f',\phi)
    \nonumber\\
    &\qquad\qquad\times
    \bra{f'}H_{\rm kin}^{\rm BT}(\phi)\ket{f}
    \Psi_{\bm n,\bm j}(f,\phi).
    \label{eq:kinetic_matrix_elements}
\end{align}

Consider a fermion hopping between cells $i$ and
$i+1$. Since the hopping operator commutes with the
electric Casimirs on all other links, the initial
and final electric paths can differ only on link $i$.
To evaluate the corresponding matrix element, it
is convenient to move the holonomy insertion to
a link whose electric representation is unchanged.
As shown in Appendix~\ref{app:hops}, the invariance
of the resulting hopping operator under simultaneous
color rotations of the two cells allows us to replace
the radial integral, after summing over fermionic
configurations, by an integral over SU(2).
Using the orthogonality of the representation
matrices, the remaining sums reduce to contractions
of Clebsch--Gordan coefficients associated with
the two cells involved in the hopping process.

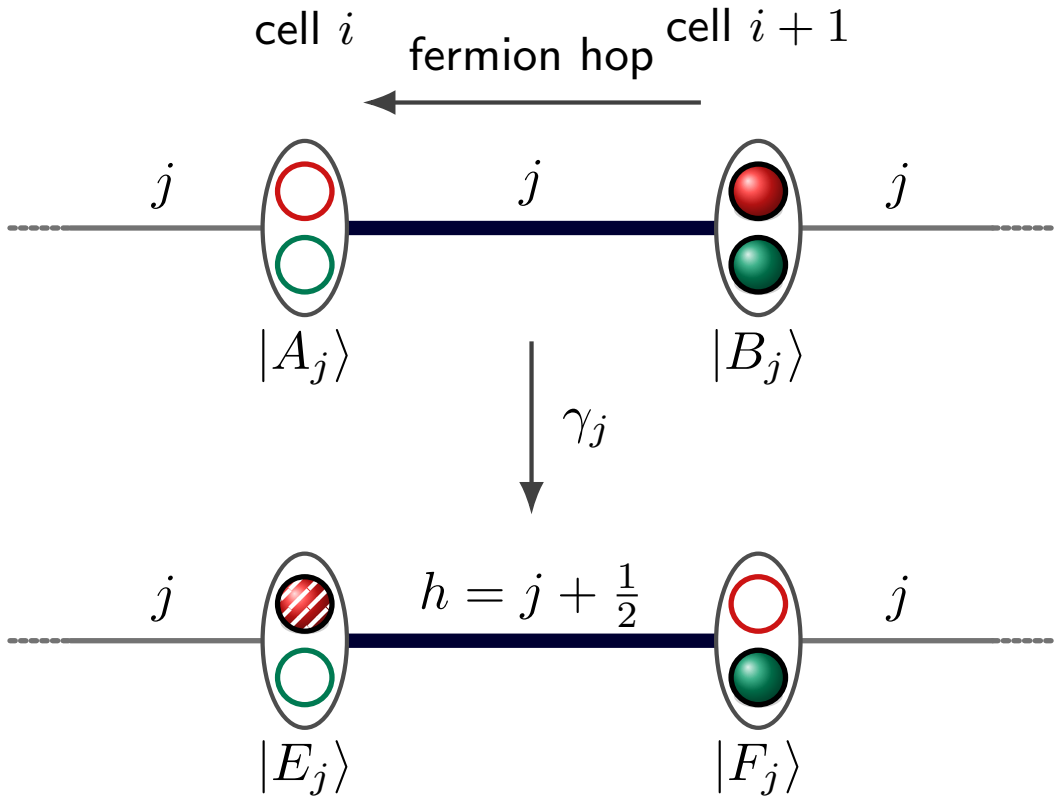
\begin{figure}[tbp]
\centering
\begin{tikzpicture}[scale=1.0]
\tikzset{
  hopBond/.style={draw=black!55,line width=1.0pt,line cap=round},
  hopActive/.style={draw=black!80!blue,line width=2.7pt,line cap=round},
  hopFrame/.style={draw=black!38,line width=0.5pt,rounded corners=2pt},
  hopCell/.style={draw=black!70,line width=0.8pt,fill=white},
  hopAnn/.style={font=\normalsize,inner sep=1pt,fill=white},
  hopPanel/.style={font=\small\sffamily},
  hopArrow/.style={-{Latex[length=2.2mm]},draw=black!75,line width=0.8pt},
  hopStripe/.style={pattern={Lines[angle=45,distance=2.5pt,line width=0.8pt]},pattern color=white!90,draw=none}
}
\colorlet{hopRed}{red!90!white}
\colorlet{hopGreen}{green!60!blue}

\newcommand{\hopMode}[4]{%
  \ifnum#3=1\relax
    \fill[black,opacity=0.18] (0,#1) ++(0,-0.12)
      ellipse [x radius=0.162,y radius=0.081];
    \shade[ball color=#2] (0,#1) circle (0.18);
    \ifodd#4\relax
      \fill[hopStripe] (0,#1) circle (0.18);
    \fi
    \draw[black,line width=1pt] (0,#1) circle (0.18);
  \else
    \draw[#2!80!black,line width=1pt,fill=white]
      (0,#1) circle (0.18);
  \fi
}
\newcommand{\hopDrawCell}[4]{%
  \begin{scope}[shift={#1}]
    \draw[hopCell] (0,0) ellipse [x radius=0.279,y radius=0.576];
    \hopMode{0.243}{hopRed}{#2}{#4}
    \hopMode{-0.243}{hopGreen}{#3}{#4}
  \end{scope}
}
\newcommand{\hopLinks}[2]{
  \begin{scope}[shift={(0,#1)}]
    \draw[hopBond,densely dotted] (-3.45,0)--(-3.05,0);
    \draw[hopBond] (-3.05,0)--(-1.779,0);
    \draw[hopActive] (-1.221,0)--(1.221,0);
    \draw[hopBond] (1.779,0)--(3.05,0);
    \draw[hopBond,densely dotted] (3.05,0)--(3.45,0);
    \node[hopAnn] at (-2.43,0.28) {$j$};
    \node[hopAnn] at (0,0.30) {$#2$};
    \node[hopAnn] at (2.43,0.28) {$j$};
  \end{scope}
}


\node[hopPanel] at (-1.50,2.58) {cell $i$};
\node[hopPanel] at (1.50,2.58) {cell $i+1$};
\draw[hopArrow] (1.12,2.08)--(-1.12,2.08);
\node[hopPanel,above=1pt] at (0,2.08) {fermion hop};
\hopLinks{1.25}{j}
\hopDrawCell{(-1.5,1.25)}{0}{0}{1}
\hopDrawCell{(1.5,1.25)}{1}{1}{0}
\node[hopAnn] at (-1.5,0.40) {$\ket{A_j}$};
\node[hopAnn] at (1.5,0.40) {$\ket{B_j}$};

\draw[hopArrow] (0,0.50)--(0,-0.65);
\node[hopAnn,anchor=west] at (0.16,-0.075) {$\gamma_j$};

\hopLinks{-1.48}{h=j+\frac12}
\hopDrawCell{(-1.5,-1.48)}{1}{0}{1}
\hopDrawCell{(1.5,-1.48)}{0}{1}{0}
\node[hopAnn] at (-1.5,-2.32) {$\ket{E_j}$};
\node[hopAnn] at (1.5,-2.32) {$\ket{F_j}$};
\end{tikzpicture}
\caption{Representative hopping process between two neighboring cells,
$\ket{A_j}_i\otimes\ket{B_j}_{i+1}\to
\ket{E_j}_i\otimes\ket{F_j}_{i+1}$, with dimensionless matrix element
$\gamma_j=\sqrt{(2j+2)/(2j+1)}$. The occupations change from $(0,2)$
to $(1,1)$, while the intervening electric representation (blue)
increases from $j$ to $h=j+1/2$. The exterior representations remain
unchanged. As in Fig.~\ref{fig:local_rules}, filled and hollow circles
denote occupied and empty color modes, and stripes distinguish odd
cells (here $i$ is chosen odd). The color configuration of the final
state is schematic; the electric basis state is not a definite local
color configuration. The reverse transition is obtained by Hermitian
conjugation.}
\label{fig:local_hopping_rule}
\end{figure}

The resulting transitions change the occupations
of the two cells by one in opposite directions,
while the electric representation on their common
link changes by $\pm1/2$. All other occupations
and electric representations remain unchanged.
We use the Condon--Shortley convention for the
Clebsch--Gordan coefficients and the fermionic
ordering $(1r,1g,2r,2g,\ldots)$.
Apart from the overall hopping coefficient $1/2$,
the amplitudes have magnitudes equal to unity or
to square roots of ratios of the dimensions of
neighboring electric representations, with signs
determined by the coupling and fermionic conventions.
In particular, the transition from
$\ket{A_j}_i\ket{B_j}_{i+1}$ to
$\ket{E_j}_i\ket{F_j}_{i+1}$ has a reduced hopping amplitude
\begin{equation}
    \gamma_j=\sqrt{\frac{2j+2}{2j+1}},
    \label{eq:gamma_hopping}
\end{equation}
as illustrated in Fig.~\ref{fig:local_hopping_rule}.
The resulting local dynamics is that of the
equivalent electric and LSH formulations
~\cite{Banuls,LSH}.

To express the hopping Hamiltonian in terms of
operators acting on individual cells, we introduce
the transition operators $T_{ab}=\ket a\bra b$
on the local label space and define
\begin{align}
    X_{j1}&=T_{E_j A_j}-\gamma_j^{-1}T_{B_h F_j},\\
    Y_{j1}&=\gamma_jT_{F_j B_j}+T_{A_h E_j},\\
    X_{j2}&=T_{E_j B_j}+\gamma_j^{-1}T_{A_h F_j},\\
    Y_{j2}&=\gamma_jT_{F_j A_j}-T_{B_h E_j}.
\end{align}
For each pair of representations $j$ and $h=j+1/2$,
the operators $X_{j\mu}$ and $Y_{j\mu}$ change the
right and left electric labels, respectively, from
$j$ to $h$. The index $\mu$ distinguishes the two
directions of fermion hopping. For $\mu=1$, a
fermion moves from cell $i+1$ to cell $i$, whereas
for $\mu=2$ it moves in the opposite direction.
The dimensionless hopping operator acting on cells
$i$ and $i+1$ is then
\begin{equation}
    K_i=
    \sum_{j=0}^{J-1/2}\sum_{\mu=1}^2
    X_{j\mu}^{(i)}\otimes Y_{j\mu}^{(i+1)}
    +\mathrm{h.c.},
    \label{eq:hopping}
\end{equation}
where $j$ increases in half-integer steps.
This expression collects the eight independent
two-cell transitions listed in
Appendix~\ref{app:hops} and their Hermitian
conjugates.

The same local amplitudes apply to hopping across
the periodic boundary, as can be seen by moving
the holonomy insertion from the closing link to
link $1$. With the chosen fermionic ordering,
the closing hopping term acquires an additional
sign $(-1)^{N_f-1}$, which reduces to $-1$ at
half filling for even $N$.
The Hamiltonian projected onto the truncated
physical space, $H_J=P_JHP_J$, can therefore
be written as
\begin{equation}
    H_J=\sum_{i=1}^N H_i
    +\frac12\sum_{i=1}^{N-1}K_i
    -\frac12K_{N,1},
    \label{eq:localH}
\end{equation}
where $K_{N,1}$ is defined as in
Eq.~\eqref{eq:hopping}, with $i=N$ and $i+1=1$,
and the diagonal operators $H_i$ are given by
Eq.~\eqref{eq:diagonal_energy_elecbasis}.
Although the Hamiltonian is now expressed entirely
in terms of local operators, the closing hopping
term still changes the electric representation
$j_0=j_N$ associated with the holonomy insertion
in Eq.~\eqref{eq:exactMPS}.

\subsection{Exact diagonalization}
\label{sec:ed}
At fixed electric cutoff $J$, we generate the
$d_{N,J}$ physical basis states counted in
Eq.~\eqref{eq:count_exact} by enumerating all
closed electric paths satisfying the local
selection rules of Eq.~\eqref{eq:rules} and
the half-filling constraint.

The diagonal matrix elements are obtained by summing
the on-site contributions in
Eq.~\eqref{eq:diagonal_energy_elecbasis} over all cells.
The off-diagonal elements are obtained by applying
the local hopping operators in Eq.~\eqref{eq:hopping}
to each path and identifying the resulting paths
in the basis, including the transitions across the
periodic boundary.
For a given input configuration, hopping on each
link generates at most two distinct final states,
independently of the electric cutoff $J$.
The Hamiltonian matrix therefore contains at most
$2N+1$ nonzero elements per row, and its lowest
eigenvalues and eigenvectors can be obtained using
iterative sparse diagonalization methods.

Unless explicitly stated otherwise, exact diagonalization calculations are performed in the full physical
Hilbert space at half filling and finite electric
cutoff $J$, without imposing any additional
momentum-sector restriction.

Despite the sparsity of the Hamiltonian, the
dimension of the physical Hilbert space grows
exponentially with $N$ at fixed $J$
[Eq.~\eqref{eq:count_asymptotic}].
For instance, at $J=2$, the dimension increases
from $1476$ for $N=6$ to approximately
$1.18\times10^{13}$ for $N=24$.
In the latter case, storing a single real
double-precision state vector would require
approximately $95$~TB of memory.
To investigate larger lattices, we exploit
the local structure of Eq.~\eqref{eq:localH}
and approximate the ground state using
matrix product states.

\section{Tensor-network approach}
\label{sec:algorithm}

We seek the coefficients
$c_{\bm n,\bm j}$ of the electric basis expansion
that minimize the energy

\begin{equation}
    E[\psi]=
    \frac{\bra{\psi}H_J\ket{\psi}}
    {\langle\psi|\psi\rangle}.
    \label{eq:variational_energy}
\end{equation}
To reduce the number of variational parameters,
we represent these coefficients by a matrix
product state (MPS) of finite bond dimension
and optimize its tensors using the density
matrix renormalization group
(DMRG)~\cite{White,Schollwock}.

The two matrix product representations used in our formulation serve different purposes.
The one derived in Eq.~\eqref{eq:exactMPS}
expresses an individual electric basis state in
terms of its fermionic and holonomy degrees of
freedom. Its tensors are fixed by the local
Clebsch--Gordan coefficients. The variational
MPS introduced here determines the amplitudes
of the different electric basis states in the
ground-state expansion. Its bond dimensions
are governed by the correlations in the
variational state.

\subsection{Matrix product operator representation}

The Hamiltonian in Eq.~\eqref{eq:localH} contains
on-site contributions $H_i$ and products of operators
acting on neighboring cells. This structure allows us
to express the Hamiltonian as an MPO,
\begin{equation}
    H_J=\bm v_L^{\mathsf T}
    M^{(1)}M^{(2)}\cdots M^{(N)}\bm v_R,
    \label{eq:mpo_representation}
\end{equation}
where the entries of $M^{(i)}$ are operators
acting on the local Hilbert space of cell $i$,
and the boundary vectors $\bm v_L$ and $\bm v_R$
select the first and last auxiliary indices,
respectively.

To construct these matrices, we group the terms in
Eq.~\eqref{eq:hopping}, including their Hermitian
conjugates, into pairs of local operators
$(X_\ell,Y_\ell)$, such that
\begin{equation}
    K_i=\sum_{\ell=1}^{q}
    X_\ell^{(i)}\otimes Y_\ell^{(i+1)}.
    \label{eq:mpo_hopping_pairs}
\end{equation}
Since there are $2J$ pairs of neighboring electric
representations and four operator products for each
pair, we have $q=8J$.

As detailed in Appendix~\ref{app:mpo}, the bulk
Hamiltonian requires $q$ auxiliary indices for
the hopping terms and two additional indices
for the on-site terms and the propagation of
identities. The closing interaction requires
another $q$ auxiliary indices connecting
cells $1$ and $N$. The corresponding auxiliary
dimensions therefore satisfy
\begin{equation}
    D_{\rm MPO}^{\rm bulk}\leq 8J+2,\qquad
    D_{\rm MPO}^{\rm ring}\leq16J+2.
    \label{eq:mpodim}
\end{equation}

These dimensions can be reduced by exploiting the
electric matching constraint~\eqref{eq:flux_matching}.
In Eq.~\eqref{eq:hopping}, $X_{j\mu}$ acts on states
whose right electric representation is $j$, whereas
$Y_{k\mu}$ acts on states whose left electric
representation is $k$.
Since these representations must coincide on a
physical state, the product
$X_{j\mu}^{(i)}\otimes Y_{k\mu}^{(i+1)}$
annihilates every physical state for $j\neq k$.
The same argument applies to the Hermitian conjugates.
In other words, the information about the shared
electric representation is already encoded in the
physical basis states through the matching constraint.
It is therefore redundant to retain this information
in the MPO auxiliary indices.

Consequently, defining
\begin{equation}
    \overline X_\mu=\sum_j X_{j\mu},\qquad
    \overline Y_\mu=\sum_j Y_{j\mu},
    \label{eq:grouped_operators}
\end{equation}
the hopping operator can be written on the physical
subspace as
\begin{equation}
    K_i=\sum_{\mu=1}^2
    \overline X_\mu^{(i)}\otimes
    \overline Y_\mu^{(i+1)}+\mathrm{h.c.}
    \label{eq:groupedhop}
\end{equation}
Only four operator products are now required,
independently of the electric cutoff $J$.
Since the matching constraint also holds across
the periodic boundary, the same reduction applies
to the closing interaction.
Repeating the MPO construction with $q=4$ gives
\begin{equation}
    D_{\rm MPO}^{\rm bulk}\leq6,\qquad
    D_{\rm MPO}^{\rm ring}\leq10.
    \label{eq:groupedmpo}
\end{equation}
The bulk dimension agrees with that of the LSH
construction in Ref.~\cite{Gupta2026}, while the
four additional auxiliary indices account for the
closing interaction.

These dimensions are upper bounds. The two
constructions are equivalent on the physical
subspace but need not coincide on the full
tensor product of local Hilbert spaces.
All subsequent tensor-network calculations
use the reduced MPO with $D_{\rm MPO}=10$.

\subsection{Matrix product states and gauge constraints}

Using the local labels $p_i$ introduced in
Sec.~\ref{sec:mpo}, a physical state is specified
by its coefficients $c(p_1,\ldots,p_N)$ in the
electric basis. We represent these coefficients
by a matrix product state,
\begin{equation}
    c(p_1,\ldots,p_N)
    =B_1^{p_1}B_2^{p_2}\cdots B_N^{p_N},
    \label{eq:coefficient_mps}
\end{equation}
where $B_i^{p_i}$ is a matrix of dimension
$D_{i-1}\times D_i$, with $D_0=D_N=1$.
The product contracts the auxiliary indices
$\alpha_i$ connecting consecutive tensors.
Unlike the magnetic matrices in Eq.~\eqref{eq:exactMPS},
the entries of these matrices are variational
parameters. Although the physical lattice is
periodic, we employ an MPS with open auxiliary
boundaries and enforce periodicity through the
structure of its auxiliary indices.

The electric matching constraint of
Eq.~\eqref{eq:flux_matching} is implemented by
associating the representation $j_i$ with the
auxiliary index $\alpha_i$ shared by cells $i$
and $i+1$. For a local label $p_i=(L,n,R)$,
the tensor $B_i^{p_i}$ can then connect only
indices carrying representations $L$ and $R$
on its left and right, respectively.

Two additional conditions must be imposed.
First, the electric path must close, requiring
$j_N=j_0$. To enforce this condition, we retain
the electric representation of the closing link,
$b=j_0$, as an additional auxiliary label
throughout the network.
Second, to impose half filling, we introduce
the cumulative excess occupation
\begin{equation}
    \nu_i=\sum_{k=1}^i(n_k-1).
    \label{eq:excess_occupation}
\end{equation}
The occupation of cell $i$ thus determines
the change $\nu_i-\nu_{i-1}=n_i-1$,
while the total fermion-number constraint
requires $\nu_N=\nu_0=0$.

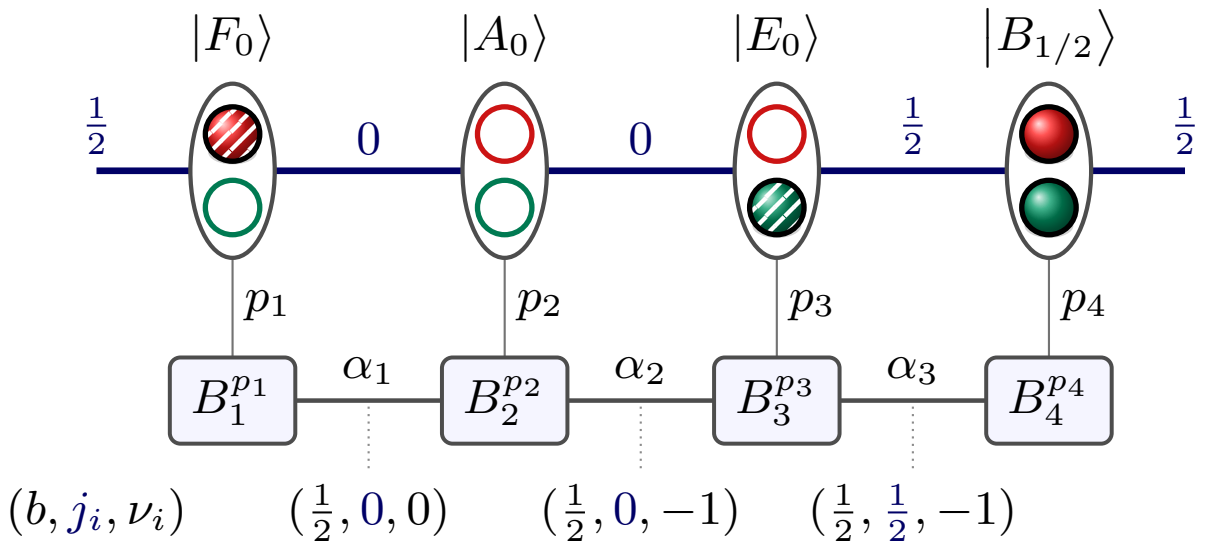
\begin{figure}[tbp]
\centering
\begin{tikzpicture}[font=\small,inner sep=1pt]
\colorlet{flux}{black!60!blue}
\colorlet{clrR}{red!90!white}
\colorlet{clrG}{green!60!blue}
\newcommand{\mpsMode}[4]{%
  \ifnum#3=1\relax
    \fill[black,opacity=.18] (0,#1) ++(0,-.12)
       ellipse [x radius=.162,y radius=.081];
    \shade[ball color=#2] (0,#1) circle (.18);
    \ifodd#4\relax
      \fill[pattern={Lines[angle=45,distance=2.5pt,line width=.8pt]},
        pattern color=white] (0,#1) circle (.18);
    \fi
    \draw[black,line width=1pt] (0,#1) circle (.18);
  \else
    \draw[#2!80!black,line width=1pt,fill=white] (0,#1) circle (.18);
  \fi}
\draw[flux,line width=1.25pt] (0,0)--(7.2,0);
\draw[black!70,line width=.85pt] (.9,-1.52)--(6.3,-1.52);
\foreach \i/\lab/\redocc/\greenocc in
  {1/F_0/1/0,2/A_0/0/0,3/E_0/0/1,4/B_{1/2}/1/1}{
  \begin{scope}[shift={({1.8*\i-.9},0)}]
    \draw[black!55] (0,-.57)--(0,-1.25);
    \draw[draw=black!70,line width=.8pt,fill=white]
      (0,0) ellipse [x radius=.279,y radius=.576];
    \mpsMode{.243}{clrR}{\redocc}{\i}
    \mpsMode{-.243}{clrG}{\greenocc}{\i}
    \node at (0,.88) {$\left|\lab\right\rangle$};
    \node[anchor=west] at (.04,-.89) {$p_{\i}$};
    \node[draw=black!70,line width=.75pt,fill=blue!4,
      rounded corners=2pt,minimum height=.57cm,minimum width=.83cm]
      at (0,-1.52) {$B_{\i}^{p_{\i}}$};
  \end{scope}}
\foreach \x/\spin in {0/{\frac12},1.8/0,3.6/0,5.4/{\frac12},7.2/{\frac12}}{
  \node[flux,above=2pt] at (\x,0) {$\spin$};}
\foreach \i/\nuval/\spin in {1/0/0,2/-1/0,3/-1/{\frac12}}{
  \node[above=2pt] at (1.8*\i,-1.52) {$\alpha_{\i}$};
  \draw[black!45,densely dotted] (1.8*\i,-1.56)--(1.8*\i,-1.99);
  \node at (1.8*\i,-2.26) {$(\frac12,{\color{flux}\spin},\nuval)$};}
\node at (0,-2.26) {$(b,{\color{flux}j_i},\nu_i)$};
\end{tikzpicture}
\caption{Electric path for $N=4$ at half filling and the
corresponding MPS. Each bond $\alpha_i$ carries the sector
$(b,j_i,\nu_i)$ shown below it ($a_i$ omitted). The link
representation $j_i$ varies along the path, while $b=j_0=j_4=1/2$
ensures closure. The last cell restores $\nu_4=0$.
The colors illustrate one fermionic configuration.}
\label{fig:mps_constraints}
\end{figure}

The internal auxiliary index $\alpha_i$ can
therefore be decomposed as
\begin{equation}
    \alpha_i=(b,j_i,\nu_i,a_i),
    \label{eq:mps_auxiliary}
\end{equation}
where the first three labels specify a sector
$\lambda_i=(b,j_i,\nu_i)$, and $a_i$ distinguishes
the variational degrees of freedom within that
sector.
For a given local label $p=(L,n,R)$, the only
nonzero blocks of an interior tensor connect
sectors according to
\begin{equation}
    (b,L,\nu)\longrightarrow(b,R,\nu+n-1).
    \label{eq:blocks}
\end{equation}
The first tensor connects the left boundary
to sectors $(b,R,n-1)$ with $L=b$, whereas
the last tensor connects sectors $(b,L,\nu)$
to the right boundary only if
$R=b$ and $\nu+n-1=0$.
These conditions enforce electric matching,
periodicity and half filling directly at
the level of the MPS.
An example of this construction for a four-cell
lattice at half filling is shown in
Fig.~\ref{fig:mps_constraints}, where the electric
path determines the allowed sequence of auxiliary
sectors of the MPS.

The boundary representation $b$ can take
any allowed value up to $J$. Although it is
carried unchanged through the auxiliary indices
of a given electric path, it is not a conserved
quantum number of the Hamiltonian.
Indeed, the closing hopping term in
Eq.~\eqref{eq:localH} couples electric paths
whose boundary representations differ by
$1/2$. The corresponding off-diagonal
contributions must therefore be retained
in the MPO contractions.

Denoting by $d_i(\lambda_i)$ the number of
variational degeneracy indices within sector
$\lambda_i$, the bond dimension between cells
$i$ and $i+1$ is
\begin{equation}
    D_i=\sum_{\lambda_i}d_i(\lambda_i).
    \label{eq:mps_bond_dimension}
\end{equation}
In the numerical calculations, we impose a
maximum bond dimension $D$, such that $D_i\leq D$
on every auxiliary bond.
Unlike the magnetic dimensions $2j_i+1$
of the exact electric eigenfunctions, $D$
is not bounded by $2J+1$.
With sufficiently large degeneracy dimensions,
the MPS can represent any state in the
truncated physical Hilbert space.

We minimize Eq.~\eqref{eq:variational_energy}
using two-site DMRG. At each step, the optimized
two-site tensor is decomposed by performing a
singular value decomposition (SVD) independently
in each intermediate sector. We rank the singular
values across all sectors and retain at most the
$D$ largest ones, preserving the block structure
of Eq.~\eqref{eq:blocks}.
The physical constraints are thus enforced without
penalty terms. We denote the resulting normalized
MPS by $\ket{\psi_{\rm DMRG}}$.

The auxiliary encoding of the boundary
representation introduces a limitation when
truncating the variational space.
Since the singular values are ranked across
all sectors, the truncation may discard every
singular value associated with a given boundary
representation $b$ on an auxiliary bond.
If a value of $b$ is absent from the exterior
auxiliary indices of a local two-site update,
that update cannot generate configurations
carrying this value.
Consequently, entire boundary flux sectors
may become inaccessible to subsequent local
optimization, even though the Hamiltonian
couples them.
This motivates the introduction of additional
variational directions capable of changing
the electric flux around the entire ring.

\subsection{Wilson-loop enrichment}

\paragraph{Action on the electric basis.}
To reintroduce electric paths that may have been
discarded during DMRG truncation, we consider
the spatial Wilson loop
$\WW=\Tr[D^{(1/2)}(P)]=2\cos\phi$.
Its action on the electric basis can be understood
from Eq.~\eqref{eq:exactMPS}. Multiplying the
electric eigenfunction by the Wilson loop and
using the identity
$\Tr(A)\Tr(B)=\Tr(A\otimes B)$ amounts to
replacing the holonomy representation by
\begin{equation}
    D^{(j_0)}(P)\longrightarrow
    D^{(j_0)}(P)\otimes D^{(1/2)}(P).
\end{equation}
According to the SU(2) angular-momentum addition
rule, the resulting representation decomposes as
\begin{equation}
    j_0\otimes\frac12
    =\left(j_0+\frac12\right)
    \oplus\left(j_0-\frac12\right),
\end{equation}
with only the increasing branch allowed for
$j_0=0$.

Since $\WW$ commutes with the transformations
$G_i^\dagger$ that move the holonomy insertion
to any link $i$, the same argument applies to
every electric representation. Consequently,
the nonvanishing matrix elements of the Wilson
loop satisfy
\begin{equation}
    n_i'=n_i,\qquad
    j_i'=j_i\pm\frac12,
    \qquad i=1,\ldots,N,
    \label{eq:wilson_selection}
\end{equation}
subject to the local selection rules of
Eq.~\eqref{eq:rules}.
While a single fermionic hopping process changes
the electric representation on only one link,
the Wilson loop simultaneously changes the
electric representations on all links without
modifying the matter occupations.
In particular, it changes the boundary
representation $b=j_0$, thereby generating
electric paths that may be inaccessible to
the local DMRG updates described above.

In Appendix~\ref{app:loop}, we derive
Eq.~\eqref{eq:wilson_selection} directly from
the integration over the holonomy and the
contraction of the Clebsch--Gordan matrices
entering Eq.~\eqref{eq:exactMPS}.
We further show that the Wilson-loop matrix
elements factorize as
\begin{equation}
    \bra{\bm n';\bm j'}\WW\ket{\bm n;\bm j}
    =\delta_{\bm n',\bm n}
    \prod_{i=1}^N R_i^{(1/2)},
    \label{eq:loopfactor}
\end{equation}
where $R_i^{(1/2)}$ is a scalar determined by
the occupation of cell $i$ and the electric
representations on its two neighboring links
in the initial and final paths.
For paths satisfying Eq.~\eqref{eq:wilson_selection},
$R_i^{(1/2)}=1$ at empty and doubly occupied
cells, while the coefficients for singly occupied
cells are given explicitly in
Eqs.~\eqref{eq:loop_up} and~\eqref{eq:loop_down}.

Thus, although the Wilson loop extends around
the entire lattice, its matrix elements are
completely determined by local contributions.
In particular, evaluating a matrix element
between two given electric paths requires
only $\mathcal O(N)$ operations.
The same factorization holds for the characters
$\chi_s(P)=\Tr[D^{(s)}(P)]$ of arbitrary SU(2)
representations, allowing us to evaluate higher
moments of the Wilson loop and reconstruct the
holonomy distribution.

\paragraph{Energetic motivation.}
To understand why the configurations generated
by the Wilson loop may be relevant to the
ground-state calculation, consider the normalized
ground state $\ket{\Omega}$ of the untruncated
Hamiltonian $H$, with energy $E_0$.
We have
\begin{equation}
    (H-E_0)\WW\ket{\Omega}
    =[H,\WW]\ket{\Omega}.
    \label{eq:wilson_residual}
\end{equation}
In the holonomy representation, both the kinetic
and mass terms commute with $\WW$, as do the
charge-dependent interaction kernels.
The only nonvanishing contribution to the
commutator comes from the radial derivative
in the electric Hamiltonian.
Introducing $\nabla_\phi=\partial_\phi-i\mathcal D$,
where $\mathcal D$ is defined in
Eq.~\eqref{eq:BT_ring}, and using
\begin{equation}
    [\nabla_\phi^2,w(\phi)]
    =w''(\phi)+2w'(\phi)\nabla_\phi,
\end{equation}
with $w(\phi)=2\cos\phi$, we obtain
\begin{equation}
    [H,\WW]=\frac{N}{4x}\cos\phi
    +\frac{N}{2x}\sin\phi\,\nabla_\phi.
    \label{eq:commW}
\end{equation}
Taking a second commutator with the Wilson loop
eliminates the radial derivative and yields
\begin{equation}
    [\WW,[H,\WW]]
    =\frac{N}{x}\sin^2\phi.
    \label{eq:double_commW}
\end{equation}
Evaluating this identity in the ground state
gives
\begin{equation}
    \bra{\Omega}\WW(H-E_0)\WW\ket{\Omega}
    =\frac{N}{2x}\langle\sin^2\phi\rangle,
    \label{eq:wilson_energy_identity}
\end{equation}
where the expectation value is taken in
$\ket{\Omega}$.

Since $\WW\ket{\Omega}$ generally has a nonzero
overlap with the ground state, the additional
variational direction is obtained by removing
its component parallel to $\ket{\Omega}$.
Defining
\begin{equation}
    \ket{\delta W}
    =(\WW-\langle\WW\rangle)\ket{\Omega},
\end{equation}
we find from Eq.~\eqref{eq:wilson_energy_identity}
that
\begin{equation}
    \frac{\bra{\delta W}(H-E_0)\ket{\delta W}}
    {\langle\delta W|\delta W\rangle}
    =
    \frac{N}{2x}
    \frac{\langle\sin^2\phi\rangle}
    {\langle\WW^2\rangle-\langle\WW\rangle^2}.
    \label{eq:wilson_excitation_energy}
\end{equation}
This expression relates the energy cost of the
orthogonal direction generated by the Wilson loop
to its ground-state fluctuations.
At fixed lattice size, the explicit factor $1/x$
suggests that such a direction may become
energetically favorable at weak coupling, provided
the ratio of expectation values remains sufficiently
controlled.

At finite electric cutoff, the projection onto
the truncated Hilbert space introduces additional
contributions. Defining $\WW_J=P_J\WW P_J$ and
$Q_J=I-P_J$, we find
\begin{align}
    [H_J,\WW_J]
    &=P_J[H,\WW]P_J-P_J H Q_J\WW P_J
    \nonumber\\
    &\quad+P_J\WW Q_J H P_J.
    \label{eq:projected_commW}
\end{align}
Since the electric and mass terms are diagonal
in the electric basis, only the kinetic term
contributes to the last two terms.
These involve intermediate electric representations
outside the truncated space and can become
significant when the state has appreciable
weight near the cutoff.
The preceding argument therefore provides an
energetic motivation for Wilson-loop enrichment
without implying a universal weak-coupling scaling
at fixed $J$.

\paragraph{Variational enrichment.}
Starting from $\ket{\psi_{\rm DMRG}}$, we now
seek the lowest-energy state in the subspace
\begin{equation}
    \mathcal K_W=\operatorname{span}\big\{
    \WW_J^k\ket{\psi_{\rm DMRG}}
    \,\big|\,0\leq k<K_W\big\}.
    \label{eq:KW}
\end{equation}
Here $K_W$ denotes the maximum number of vectors
in the variational subspace, including the
initial MPS.
For example, if the initial state contains
only paths with $b=0$, one application of
$\WW_J$ can generate paths with $b=1/2$,
and a second application can reach $b=1$,
provided these paths satisfy the local selection
rules and the electric cutoff.

The factorization in Eq.~\eqref{eq:loopfactor}
allows us to implement the action of $\WW_J$
directly in the local representation introduced
in Sec.~\ref{sec:mpo}. For two local labels
$p_i=(j_{i-1},n_i,j_i)$ and
$p'_i=(j'_{i-1},n'_i,j'_i)$, we define the
local operator $W_i$ through its matrix elements
\begin{equation}
    \bra{p'_i}W_i\ket{p_i}
    =\delta_{n'_i,n_i}R_i^{(1/2)}.
\end{equation}
We set the matrix element to zero if either
link violates Eq.~\eqref{eq:wilson_selection}.
Denoting by $\mathcal P_{\rm phys}$ the projector
onto the physical subspace of the truncated
tensor product of local spaces, we can thus write
\begin{equation}
    \WW_J=\mathcal P_{\rm phys}
    \left(\bigotimes_{i=1}^N W_i\right)
    \mathcal P_{\rm phys}.
    \label{eq:localWilson}
\end{equation}
The projection ensures that the electric
representations generated independently at
neighboring cells coincide on their common link
and that the resulting electric path closes.

Applying the Wilson loop to an MPS generally
increases its bond dimension. Indeed, recall
that the auxiliary indices carry both the
boundary representation $b$ and the electric
representation $j_i$. According to
Eq.~\eqref{eq:wilson_selection}, each pair
$(b,j_i)$ can give rise to up to four new
pairs $(b\pm1/2,j_i\pm1/2)$, subject to the
electric cutoff and the local selection rules.
Consequently, successive applications of
$\WW_J$ can rapidly increase the computational
cost of representing the generated states.

To control this growth, we compress the MPS
after each application of the Wilson loop,
with relative tolerance $\eta_W$ and maximum
bond dimension $D_W$.
Denoting the compression operation by
$\mathcal T_{D_W,\eta_W}$, we recursively
construct the normalized states
\begin{align}
    \ket{w_0}&=\ket{\psi_{\rm DMRG}},
    \nonumber\\
    \ket{w_{k+1}}&=
    \frac{\mathcal T_{D_W,\eta_W}(\WW_J\ket{w_k})}
    {\|\mathcal T_{D_W,\eta_W}(\WW_J\ket{w_k})\|}.
    \label{eq:wilson_vectors}
\end{align}
Since each application of $\WW_J$ acts on the
previously compressed state, the resulting
vectors may span a different subspace from
the exact Krylov subspace of Eq.~\eqref{eq:KW}.

We then seek the linear combination
\begin{equation}
    \ket{\phi_W}=\sum_k c_k\ket{w_k}
\end{equation}
that minimizes the energy functional of
Eq.~\eqref{eq:variational_energy}.
Since the states $\ket{w_k}$ are generally
nonorthogonal, we evaluate the overlap and
Hamiltonian matrices
\begin{align}
    S_{kl}&=\langle w_k|w_l\rangle,
    \nonumber\\
    H_{kl}&=\bra{w_k}H_J\ket{w_l},
\end{align}
and solve the generalized eigenvalue problem
\begin{equation}
    \bm H\bm c=E\bm S\bm c.
    \label{eq:wilson_ritz}
\end{equation}
To avoid numerical instabilities associated
with nearly linearly dependent vectors, we
diagonalize the overlap matrix and discard
eigenvectors whose eigenvalues fall below a
prescribed threshold relative to its largest
eigenvalue. The lowest eigenvalue within the
retained subspace gives the minimum variational
energy prior to the final compression.
We finally compress and normalize the
corresponding linear combination $\ket{\phi_W}$
to obtain the Wilson-enriched MPS $\ket{\psi_W}$.

\subsection{Hamiltonian residual enrichment}

While the Wilson loop generates fluctuations of
the electric flux around the entire lattice, its
action preserves the fermionic occupation of
every cell. The Hamiltonian, on the other hand,
also couples different occupation configurations
through the hopping term. We therefore perform
a second variational optimization using the
Hamiltonian itself to generate additional states.

Since the final compression of the Wilson-enriched
state can change its energy, we evaluate the
expectation value of the Hamiltonian again for
the normalized MPS,
\begin{equation}
    E_W=\bra{\psi_W}H_J\ket{\psi_W}.
\end{equation}
The extent to which this state satisfies the
eigenvalue equation can be quantified by the
residual
\begin{equation}
    \ket{r_W}=(H_J-E_W I)\ket{\psi_W}.
    \label{eq:residual_W}
\end{equation}
Its squared norm is precisely the energy variance,
\begin{equation}
    \langle r_W|r_W\rangle
    =\bra{\psi_W}H_J^2\ket{\psi_W}-E_W^2,
\end{equation}
and vanishes if and only if $\ket{\psi_W}$
is an eigenstate of $H_J$.

By construction, the residual is orthogonal
to the Wilson-enriched state,
$\langle\psi_W|r_W\rangle=0$.
Furthermore, Eq.~\eqref{eq:residual_W} implies
\begin{equation}
    \bra{r_W}H_J\ket{\psi_W}
    =\langle r_W|r_W\rangle.
\end{equation}
Whenever the residual is nonzero, it therefore
provides a variational direction along which
the energy can be lowered. This property holds
for the exact residual and is not necessarily
preserved under MPS compression.

Particular care is required when constructing
the Hamiltonian residual. Near an eigenstate,
the norms of $H_J\ket{\psi_W}$ and
$E_W\ket{\psi_W}$ can be much larger than
the norm of their difference. Compressing
these vectors separately may therefore
introduce an error comparable to the residual
itself. We instead apply the shifted Hamiltonian
directly to the MPS and evaluate the norm of
the resulting vector before performing any
truncation.

Introducing the shifted Hamiltonian
$R=H_J-E_W I$, we generalize this construction
by considering the Krylov subspace
\begin{equation}
    \mathcal K_H=
    \operatorname{span}\left\{
    \ket{\psi_W},R\ket{\psi_W},\ldots,
    R^{K_H-1}\ket{\psi_W}
    \right\}.
    \label{eq:KH}
\end{equation}
The energy shift leaves the exact Krylov
subspace unchanged and ensures that the first
additional vector is the residual of the
Wilson-enriched state.

As in the Wilson-loop enrichment, we compress
and normalize the MPS after each application
of $R$. We then evaluate the overlap and
Hamiltonian matrices in the resulting set of
states and determine the optimal linear
combination by solving the generalized
eigenvalue problem of Eq.~\eqref{eq:wilson_ritz}.
The resulting state is subsequently compressed
and normalized. 

Performing the two variational optimizations
successively avoids storing all combinations
of Wilson-loop and Hamiltonian powers.
The enriched MPS can then be used as the
initial state for additional DMRG sweeps
to further optimize the local correlations.

Although the energy minimization within the
span of the compressed vectors remains
variational, the subsequent compression of
the optimal linear combination can increase
its energy. We therefore evaluate all observables on
the final compressed states, except for the
coupling scan described in Sec.~\ref{sec:large_N}.

The complete variational procedure, including
the initial state preparation, local optimization
and successive enrichment steps, is summarized
in Appendix~\ref{app:algorithm}.

\section{Global gauge observables}
\label{sec:observables}

\paragraph{Electric flux and spatial Wilson loop.}
The probability of finding the electric
representation $j$ on link $i$ is given by
\begin{equation}
    P_i(j)=\langle\Pi_i^{(j)}\rangle
    =\sum_{\bm n,\bm j}
    |c_{\bm n,\bm j}|^2\delta_{j_i,j},
    \label{eq:flux_probability}
\end{equation}
where $\Pi_i^{(j)}$ projects onto electric
paths satisfying $j_i=j$.
While this observable depends only on the
probabilities of the electric paths, the spatial
Wilson loop also probes the relative phases
of their amplitudes, as follows from
Eq.~\eqref{eq:loopfactor}.

\paragraph{Reconstruction of the holonomy distribution.}
In the flat-measure representation, the
probability density of the holonomy angle is
given by
\begin{equation}
    \rho(\phi)=\sum_f|\psi(f,\phi)|^2,
    \qquad
    \int_0^\pi\rho(\phi)\dd\phi=1.
\end{equation}
Following the character expansion used for
Wilson-loop distributions in pure Yang--Mills
theory~\cite{Buividovich2007}, we expand
$\rho(\phi)/u_1^2(\phi)$ in SU(2) characters,
\begin{equation}
    \chi_s(P(\phi))
    =\frac{\sin[(2s+1)\phi]}{\sin\phi}.
\end{equation}
Since the characters are orthonormal with
respect to the Haar measure
$u_1^2(\phi)\dd\phi$, the expansion coefficients
are given by
\begin{equation}
    \rho_s=\int_0^\pi\dd\phi\,
    \rho(\phi)\chi_s(P)
    =\langle\chi_s(P)\rangle.
    \label{eq:rho_coefficients}
\end{equation}

For any two electric paths retained at cutoff
$J$, Eq.~\eqref{eq:loop_range} requires
$s\leq j_i+j'_i\leq 2J$ on every link for a
nonvanishing matrix element. Consequently,
$\rho_s=0$ for $s>2J$, and the character
expansion terminates exactly,
\begin{equation}
    \rho(\phi)=\frac{2\sin^2\phi}{\pi}
    \sum_{s=0,\frac12,\ldots,2J}
    \rho_s\chi_s(P).
    \label{eq:rho}
\end{equation}
Here $\rho_0=1$ by normalization and
$\rho_{1/2}=\langle\WW\rangle$.
Thus, at fixed electric cutoff $J$, the full
holonomy distribution can be reconstructed
exactly from $4J+1$ coefficients, independently
of the lattice size.
We evaluate these coefficients directly from
the variational MPS using
Eq.~\eqref{eq:general_loopfactor}, without
discretizing the holonomy angle.

At finite $J$, evaluating higher characters
differs from successively applying the projected
Wilson-loop operator $\WW_J$.
For instance, since $\chi_1(P)=\WW^2-I$,
inserting $I=P_J+Q_J$ between the two
Wilson-loop operators gives
\begin{equation}
    \rho_1=\langle\WW_J^2\rangle-1
    +\|Q_J\WW\ket{\psi}\|^2.
\end{equation}
The last term accounts for electric paths
that exceed the cutoff after the first
application of $\WW$ and return after the
second. Such intermediate paths are excluded
from the variational enrichment of
Eq.~\eqref{eq:KW}.
\paragraph{Accuracy of the Wilson-loop expectation value.}
Let $\ket{\Omega_0}$ denote the nondegenerate
ground state of $H_J$, with energy $E_0$,
and let $E_1$ denote the first excited-state
energy. For a normalized variational state
$\ket{\psi}$ with energy
$E=\bra{\psi}H_J\ket{\psi}<E_1$,
the ground-state fidelity
$F=|\langle\Omega_{0}|\psi\rangle|^2$ satisfies
\begin{equation}
    1-F\leq\min\left\{
    \frac{E-E_0}{\Delta},
    \frac{r_J^2}{(E_1-E)^2}
    \right\},
\end{equation}
where $\Delta=E_1-E_0$ is the spectral gap
and $r_J=\|(H_J-EI)\ket{\psi}\|$ is the
residual norm.

Denoting the expectation value of an operator
$O$ in a normalized state $\ket{\varphi}$ by
$\langle O\rangle_\varphi
=\bra{\varphi}O\ket{\varphi}$,
and using $\|\WW_J\|\leq2$, the trace distance
between the two pure states gives
\begin{equation}
    |\langle\WW_J\rangle_\psi
    -\langle\WW_J\rangle_{\Omega_{0}} |
    \leq4\sqrt{1-F}
    \leq\frac{4r_J}{E_1-E}.
    \label{eq:err}
\end{equation}

These bounds require independent knowledge
of the spectral separation and can become
particularly conservative when the gap is
small. Furthermore, when the Wilson-loop
expectation value is close to zero, even a
small absolute error can translate into a
large relative error. An accurate ground-state
energy alone may therefore be insufficient to
establish convergence of global gauge
observables. In the following section, we
examine both the variational error at fixed
$J$ and the truncation error introduced by
the electric cutoff.

\section{Numerical results}
\label{sec:results}

We now investigate the numerical performance of
the electric representation and the tensor-network
approach introduced in Sec.~\ref{sec:algorithm}.
We first verify the analytical expressions derived
in the preceding sections and examine the convergence
of the ground-state properties with the electric
cutoff $J$. We then benchmark the variational
algorithm against exact diagonalization (ED) and
investigate the effects of Wilson-loop and
Hamiltonian residual enrichment. Finally, we study
the global gauge observables introduced in
Sec.~\ref{sec:observables}.

Throughout this section, we consider periodic
lattices with an even number of cells at half
filling and set $\mass=1$. All energies are given
in the convention of Eq.~\eqref{eq:H}, without
additive electric or mass constants. Comparisons
with ED are performed at the same electric cutoff
$J$ on every link.

\subsection{Validation of the electric representation}
\label{sec:validation}

The explicit expression for the electric eigenfunctions
in Eq.~\eqref{eq:exactMPS} allows us to verify the preceding analytical results independently. In particular, we can evaluate
the matrix elements of the kinetic Hamiltonian and
the Wilson loop directly in the holonomy
representation and compare them with those obtained
from the local expressions in the electric basis.

For this purpose, recall that the holonomy matrix
$D^{(j_0)}(P)$ is diagonal, with entries
$e^{2im\phi}$. Expanding the trace in
Eq.~\eqref{eq:exactMPS}, we obtain
\begin{equation}
    \Psi_\alpha(f,\phi)
    =u_1(\phi)\sum_{m=-j_0}^{j_0}
    e^{2im\phi}
    [A_1^{f_1}\cdots A_N^{f_N}]_{mm},
\end{equation}
where $\alpha=(\bm n,\bm j)$ labels an electric
basis state. Since $u_1(\phi)\propto\sin\phi$
and $j_0\leq J$, each wavefunction is a finite
sum of Fourier harmonics $e^{ik\phi}$ with
$|k|\leq 2J+1$. We therefore write
\begin{equation}
    \Psi_\alpha(f,\phi)
    =\frac{1}{\sqrt{\pi}}
    \sum_{k=-2J-1}^{2J+1}
    \mathcal U_{(f,k),\alpha}e^{ik\phi},
\end{equation}
where the columns of $\mathcal U$ label the
electric basis states and the rows label the
fermionic configurations and Fourier indices
$(f,k)$.

Although the holonomy angle is restricted to
$[0,\pi]$, reversing the color axis maps
$\phi$ to $-\phi$ and acts unitarily on the
fermionic degrees of freedom. Consequently,
the overlap integrand summed over fermionic
configurations is even in $\phi$. We can thus
extend the integration to $[-\pi,\pi]$ and
use Fourier orthogonality to obtain
\begin{align}
    &\sum_f\int_0^\pi\dd\phi\,
    \Psi_\alpha^*(f,\phi)\Psi_\beta(f,\phi)
    \nonumber\\
    &\qquad=
    \sum_{f,k}\mathcal U_{(f,k),\alpha}^*
    \mathcal U_{(f,k),\beta}.
\end{align}
The orthonormality of the electric basis
therefore requires
$\mathcal U^\dagger\mathcal U=I$.
The same symmetry argument applies to the
matrix elements of gauge-invariant operators,
including the kinetic Hamiltonian and the
spatial Wilson loop.

In the Fourier representation, the phases $e^{\pm i\phi}$ appearing
in the closing hopping term shift the Fourier
index by one unit, $k\mapsto k\pm1$, while
multiplication by the Wilson loop
$\WW=e^{i\phi}+e^{-i\phi}$ amounts to the sum
of the two shifts. We can therefore evaluate
the matrices
\begin{equation}
    \mathcal U^\dagger\Hk\mathcal U,
    \qquad
    \mathcal U^\dagger\WW\mathcal U
\end{equation}
directly from the microscopic fermionic operators
and the holonomy phases, without using the local
hopping or Wilson-loop coefficients.

We compare the resulting matrix elements with
those obtained from Eqs.~\eqref{eq:hopping},
\eqref{eq:localH} and~\eqref{eq:general_loopfactor}
for $N=4,6,8$ and electric cutoffs $J=1/2,1,2$,
corresponding to physical Hilbert spaces ranging
from $38$ to $16\,530$ states.
In all cases, the largest absolute matrix element
of $\mathcal U^\dagger\mathcal U-I$ and the
maximum absolute discrepancies in the hopping
and Wilson-loop matrix elements remain below
$4\times10^{-15}$.

We further verify the general character matrix
elements derived in Appendix~\ref{app:loop}
by direct numerical integration over the
holonomy angle using a midpoint quadrature
with 32 equally spaced points on $[0,\pi]$.
For $N=4$ and the three cutoffs considered
above, we include all characters with $s\leq2J$.
The maximum absolute discrepancy over the
$13\,640$ matrix elements tested is below
$2\times10^{-15}$.

Finally, we verify the equivalence of the two
MPO constructions discussed in Sec.~\ref{sec:algorithm}
by comparing their matrix elements in the
physical electric basis with the Hamiltonian
matrix constructed independently for ED.
For $N=4$, we consider the electric cutoffs
$J=1/2,1,2,5/2,3,7/2$ and eight values of $x$
ranging from $0.1$ to $10^4$.
For both constructions, the maximum absolute
discrepancy over all matrix elements and
parameter combinations remains below
$2\times10^{-15}$.

We next investigate the electric cutoff required
to accurately reproduce the ground-state
properties of the theory.

\subsection{Convergence with the electric cutoff}
\label{sec:cutoff}

\begin{figure*}[tbp]
    \centering
    \includegraphics[width=\textwidth]
    {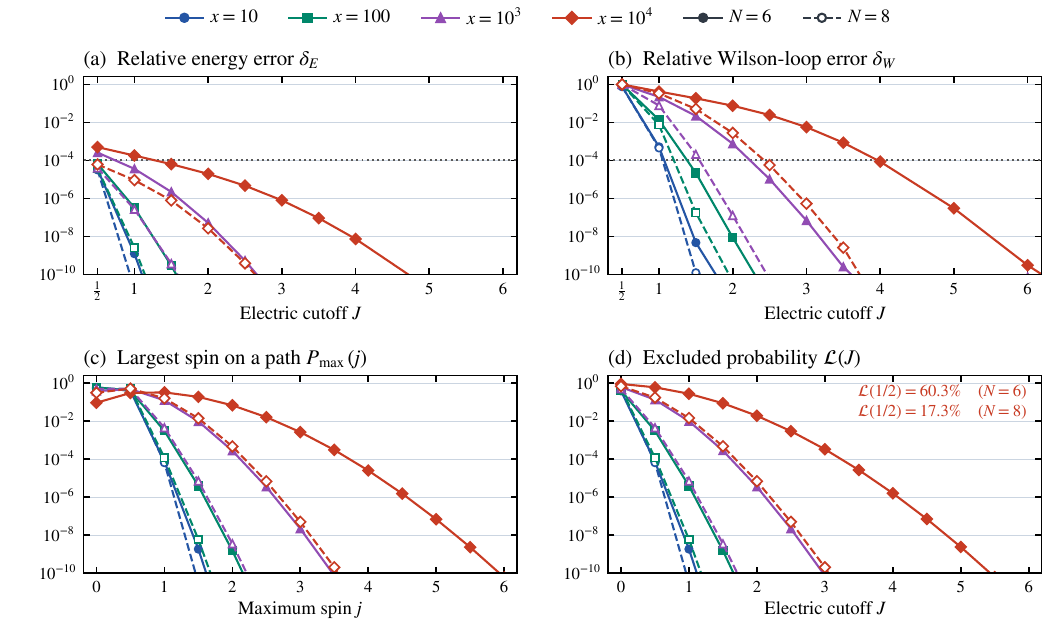}
    \caption{
    Convergence with the electric cutoff for
    periodic lattices of $N=6$ (solid lines,
    filled symbols) and $N=8$ (dashed lines,
    open symbols) cells at half filling, with
    $\mass=1$.
    Relative errors in (a) the ground-state
    energy and (b) the Wilson-loop expectation
    value, as defined in Eq.~\eqref{eq:cutoff_error}.
    The horizontal dotted lines indicate a
    relative error of $10^{-4}$.
    (c) Probability distribution of the largest
    electric representation along a path in the
    reference ground state at $J_{\rm ref}=8$.
    (d) Total probability carried by electric
    paths excluded by the cutoff $J$.
    The indicated values correspond to
    $J=1/2$ and $x=10^4$.
    Lines are guides to the eye.
    }
    \label{fig:cutoff}
\end{figure*}

Since the electric energy associated with a link
carrying representation $j$ is $j(j+1)/(2x)$,
the energetic cost of populating higher electric
representations decreases with increasing $x$.
To investigate the resulting dependence on the
electric cutoff, we perform ED for $N=6,8$,
with $1/2\leq J\leq8$ and
$x=1,10,100,500,10^3,10^4$.
For an observable $O$, we define the relative
truncation error as
\begin{equation}
    \delta_O(J)=
    \frac{|O(J)-O(J_{\rm ref})|}
    {|O(J_{\rm ref})|},
    \label{eq:cutoff_error}
\end{equation}
where $J_{\rm ref}=8$.
For both lattice sizes and all couplings
considered, increasing $J$ from $7$ to $8$
changes the ground-state energy and the
Wilson-loop expectation value by less than
$2\times10^{-11}$ in absolute value.

As shown in Figs.~\ref{fig:cutoff}(a,b),
both observables generally require larger
electric cutoffs as $x$ increases, although
the Wilson loop is considerably more sensitive
to the truncation.
For $N=6$ and $x=10^4$, for instance, a cutoff
$J=2$ yields a relative energy error of
$1.95\times10^{-5}$, while the corresponding
error in the Wilson loop is approximately
$7.5\%$.
At this coupling, the smallest cutoff yielding a relative accuracy of $10^{-4}$
in the Wilson loop decreases from $J=4$ for
$N=6$ to $J=5/2$ for $N=8$.

This difference in sensitivity can be understood
in part from the variational character of the
ground-state energy. The energy error is
quadratic in the amplitude of the component
orthogonal to the reference ground state,
whereas corrections to the Wilson-loop
expectation value can arise already at first
order. Furthermore, Eq.~\eqref{eq:wilson_selection}
shows that the Wilson loop probes coherences
between electric paths differing by $1/2$ on
every link.

An electric path is
discarded whenever the representation on any
link exceeds $J$. We therefore consider the
probability distribution of the largest electric
representation along a path in the reference
ground state $\ket{\Omega_{\rm ref}}$,
\begin{equation}
    P_{\max}(j)=
    \sum_{\bm n,\bm j'}
    |c_{\bm n,\bm j'}^{\rm ref}|^2
    \delta_{j,\max_i j'_i},
    \label{eq:max_flux}
\end{equation}
where $c_{\bm n,\bm j'}^{\rm ref}$ are its
expansion coefficients in the electric basis.
As shown in Fig.~\ref{fig:cutoff}(c), the
distribution broadens with increasing $x$.
At weak coupling, this broadening is more
pronounced for the smaller lattice, consistent
with the slower convergence observed in
Figs.~\ref{fig:cutoff}(a,b).

The total probability carried by the discarded
electric paths is then given by
\begin{align}
    \mathcal L(J)
    &=1-\bra{\Omega_{\rm ref}}P_J
    \ket{\Omega_{\rm ref}}
    \nonumber\\
    &=\sum_{j>J}P_{\max}(j),
    \label{eq:excluded_weight}
\end{align}
where $P_J$ projects onto the physical Hilbert
space with electric cutoff $J$.
This quantity determines the maximum fidelity
achievable within the truncated Hilbert space.
Indeed, for any normalized state $\ket{\psi_J}$
satisfying $P_J\ket{\psi_J}=\ket{\psi_J}$,
the Cauchy--Schwarz inequality implies
\begin{align}
    |\langle\Omega_{\rm ref}|\psi_J\rangle|^2
    &=|\bra{\Omega_{\rm ref}}P_J
    \ket{\psi_J}|^2
    \nonumber\\
    &\leq 1-\mathcal L(J).
    \label{eq:cutoff_fidelity}
\end{align}
The bound is saturated by the normalized
projection of $\ket{\Omega_{\rm ref}}$ onto
the truncated space whenever this projection
is nonzero. Thus, $\mathcal L(J)$ gives the
minimum infidelity with respect to the reference
ground state, independently of the numerical
method employed.

 At $x=10^4$ and
$J=1/2$, the relative energy errors are only
$4.99\times10^{-4}$ and $6.09\times10^{-5}$
for $N=6$ and $8$, respectively [Figs.~\ref{fig:cutoff}(a,d)].
Nevertheless, the corresponding excluded
probabilities are approximately $60.3\%$ and
$17.3\%$, limiting the maximum achievable
fidelities to $39.7\%$ and $82.7\%$.
The relative Wilson-loop errors exceed $99\%$
for both lattice sizes.

The ground-state energy alone is therefore insufficient to assess convergence with the electric cutoff.
We next investigate the additional error
introduced by the finite MPS bond dimension
by comparing with ED at fixed $J$.

\subsection{DMRG convergence and boundary electric flux}
\label{sec:dmrg_benchmark}

We first benchmark the MPS ground state against
ED for $N=6$, $J=2$ and $x=500$.
Recall that the electric representation $b$ on
the closing link is carried by every auxiliary
bond of the MPS. Consequently, the ability of
local variational updates to explore different
boundary electric representations depends on
the auxiliary spaces retained during the sweeps.
We investigate how this dependence affects the
convergence of the ground-state energy and the
spatial Wilson loop.

\paragraph{Initialization and sweep protocol.}
In the staggered vacuum, doubly occupied and empty
cells alternate. Since both are color singlets,
the local selection rules require the electric
representation to be the same on every link.
We therefore consider the family of initial states
\begin{equation}
    \ket{\psi_{\rm init}(\eta)}
    =
    \mathcal N_\eta
    \sum_{b=0,1/2,\ldots,J}
    \eta^{2b}
    \ket{2,0,\ldots,2,0\,;\,b,\ldots,b},
    \label{eq:dmrg_initial_state}
\end{equation}
where $\mathcal N_\eta$ is a normalization constant.
The choice $\eta=0$ selects the zero-flux vacuum,
whereas $\eta=1$ assigns equal amplitudes to all
allowed uniform electric representations.
We also consider $\eta=0.2$, for which the
amplitudes decrease with increasing $b$.

For each bond dimension cap $D$, the optimization
is initialized independently. Before the first
sweep, we minimize the energy in the span of the
initial state and its compressed Hamiltonian
residual, and compress the resulting state to $D$.
This preparation introduces configurations connected
to the staggered vacuum by the hopping Hamiltonian.
In particular, even for $\eta=0$, hopping across
the closing link generates a component with $b=1/2$.
We subsequently perform up to ten two-site DMRG
sweeps, stopping when the absolute difference
between successive energies falls below $10^{-11}$.

\begin{figure*}[tbp]
    \centering
    \includegraphics[width=\textwidth]
    {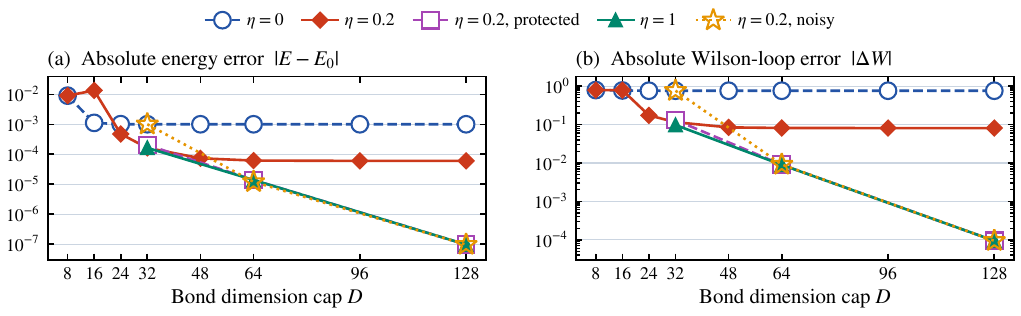}
    \caption{
    Absolute errors in (a) the ground-state energy
    and (b) the Wilson-loop expectation value
    relative to ED for $N=6$, $J=2$ and $x=500$.
    Circles, diamonds and triangles denote ordinary
    DMRG initialized with $\eta=0$, $0.2$ and $1$,
    respectively. Squares and stars correspond to
    flux protection and early-sweep noise,
    respectively, both initialized with $\eta=0.2$.
    Lines connect independent calculations at
    different bond dimension caps $D$.
    The results obtained with $\eta=1$, flux
    protection and early-sweep noise nearly
    overlap for $D\geq64$.
    }
    \label{fig:dmrg_flux}
\end{figure*}

\paragraph{Dependence on the initial flux distribution.}
Figure~\ref{fig:dmrg_flux} shows a pronounced
dependence of the DMRG convergence on the initial
distribution of boundary electric flux.
For $\eta=0$, both the energy and Wilson-loop
errors saturate with increasing bond dimension.
At $D=128$, we obtain
$\langle\WW\rangle=0.03117$, compared with
$0.79622$ from ED.
Increasing $\eta$ to $0.2$ improves this value
to $0.71503$, although the Wilson-loop error
again saturates. With equal initial amplitudes,
the absolute Wilson-loop error decreases to
$9.36\times10^{-5}$ at the same bond dimension.

To understand the origin of this dependence,
consider first the initialization with $\eta=0$.
After the residual preparation, only the boundary
representations $b=0$ and $1/2$ are present.
Since a two-site update acts within the auxiliary
spaces retained on either side of the optimized
cells, it cannot generate a boundary representation
absent from these spaces. Increasing $D$ therefore
allows a more accurate description of configurations
within the available sectors without providing
access to the remaining ones.

We verify this interpretation by repeating the ED
calculation with $b=0,1/2$ on the closing link and
$J=2$ elsewhere, reducing the Hilbert-space
dimension from $1476$ to $539$.
At $D=128$, the DMRG state obtained with $\eta=0$
has unit fidelity with the ground state of this
restricted Hamiltonian to machine precision.
Its residual norm is $2.28\times10^{-15}$ when
projected onto the restricted space and
$1.69\times10^{-2}$ in the full space.
The optimization has thus converged within the
available boundary electric representations.

\paragraph{Loss and recovery of boundary flux sectors.}
The initialization with $\eta=0.2$ illustrates
another difficulty. Although all five boundary
representations are initially present, some
can be eliminated during the optimization.
To examine this mechanism, we follow the
probabilities $P_N(b)$ on the closing link
during the first sweep at $D=128$.

The first local energy minimization, on cells
$(1,2)$, reduces $P_N(1)$ from $2.66\times10^{-3}$
to $9.41\times10^{-27}$. Since the squared
singular values associated with a given boundary
representation sum to its probability, such a
suppression can lead to the elimination of the
entire sector during truncation.
In this case, the largest singular value in the
$b=1$ sector, $7.36\times10^{-14}$, remains
above the numerical threshold of $10^{-14}$,
allowing the sector to survive.
The $b=2$ and $b=3/2$ sectors, however, are
eliminated during the first and second updates,
respectively.

Upon optimizing cells $(3,4)$, the probability
$P_N(1)$ recovers to $2.98\times10^{-3}$ and
eventually reaches $8.80\times10^{-3}$.
A boundary representation carrying negligible
weight during one local optimization can thus
become important in subsequent updates.
Discarding such a representation may restrict
the variational search even when the available
bond dimension has not been exhausted.

The loss of boundary electric representations
does not violate Gauss's law, since every retained
electric path satisfies the local selection rules
and the periodic matching condition. However,
hopping across the closing link can change $b$,
so the resulting gauge-invariant subspace need
not be invariant under the Hamiltonian.
Furthermore, singling out the closing link can
break the two-cell translation symmetry of the
ground state. We quantify this effect by comparing
the electric flux distributions on links related
by a translation of two cells,
\begin{equation}
    \epsilon_P=
    \max_i\frac12\sum_j
    |P_i(j)-P_{i+2}(j)|,
    \label{eq:translation_violation}
\end{equation}
with link indices taken modulo $N$.
While ED in the full physical Hilbert space gives
$\epsilon_P<5\times10^{-16}$, restricting the
closing link to $b=0,1/2$ increases this value
to $5.69\times10^{-5}$.
Ordinary DMRG with $\eta=0$ and $D=128$
reproduces the restricted ED flux distributions
on every link to within $3\times10^{-16}$.

\paragraph{Flux protection.}
To investigate whether preserving the available
boundary representations improves convergence,
we modify the singular-value truncation by
reserving one auxiliary direction for each $b$
before ranking the remaining singular values.
If all singular values associated with a given
$b$ fall below threshold, we retain a coordinate
direction selected by the largest absolute
matrix element of its leading block and project
the optimized tensor onto this direction.
This procedure preserves the availability of
each boundary representation while allowing
its probability to vanish.
For $\eta=0.2$ and $D=128$, all five boundary
representations are retained throughout the
optimization, and the final probability
$P_N(1)=0.01437$ agrees closely with the ED
value of $0.01438$.

\paragraph{Early-sweep noise.}
As an independent check, we introduce a small
random perturbation to the optimized two-site
tensor $\mathcal A_{i,i+1}$ before its
singular-value decomposition,
\begin{equation}
    \mathcal A_{i,i+1}\longrightarrow
    \frac{\mathcal A_{i,i+1}+\epsilon_s\Xi}
    {\|\mathcal A_{i,i+1}+\epsilon_s\Xi\|_F},
    \label{eq:dmrg_noise}
\end{equation}
where $\|\cdot\|_F$ denotes the Frobenius norm.
The entries of $\Xi$ within the allowed
quantum-number blocks are drawn independently
from a Gaussian distribution with zero mean
and variance $1/d_{\rm eff}$, where $d_{\rm eff}$
is the dimension of the local variational space.
We choose $\epsilon_s=10^{-2},10^{-3},10^{-4}$
during the first three sweeps, respectively,
and set $\epsilon_s=0$ thereafter. The energy
convergence criterion is applied only between
successive sweeps without noise.

For $D=128$ and $\eta=0.2$, the perturbation
allows all five boundary representations to
survive the first two-site update and reduces
the ground-state infidelity with respect to ED
from $4.80\times10^{-3}$ to $2.18\times10^{-8}$.
At this bond dimension, ordinary DMRG with
equal initial amplitudes, flux protection and
early-sweep noise converge to the same
variational state within numerical precision.
All three calculations yield absolute energy
and Wilson-loop errors of $9.62\times10^{-8}$
and $9.36\times10^{-5}$, respectively, with a translation asymmetry of the electric-flux distribution
$\epsilon_P\simeq1.40\times10^{-8}$.

\paragraph{Competition for a finite bond dimension.}
At smaller bond dimensions, the allocation of
auxiliary dimensions among the different electric
representations becomes increasingly important.
For example, at $D=32$, the largest singular
value associated with $b=1$ during the backward
update on cells $(3,4)$ of the second noisy sweep
is $8.26\times10^{-5}$. Although well above the
numerical threshold, it ranks $56$th among the
singular values of all quantum-number blocks
and is consequently discarded.
Flux protection retains all five boundary
representations in this case, but yields a
larger absolute Wilson-loop error ($0.132$)
than ordinary DMRG with equal initial amplitudes
($0.098$), which retains only three.

A boundary electric representation can thus
be lost either through the suppression of its
amplitude during local energy minimization or
through competition for a finite number of
auxiliary dimensions during truncation.
Retaining additional boundary representations
can improve the variational approximation,
although at fixed $D$ this may reduce the
resources available to resolve the internal
structure of the more heavily populated sectors.

In the following enrichment benchmarks, we use
equal initial amplitudes ($\eta=1$) and compare
ordinary DMRG with three independent realizations
of early-sweep noise. For each $(N,x,D)$, we
select the state with the lowest variational
energy as the common starting point for the
enrichment calculations.

\subsection{Effect of Wilson-loop enrichment}
\label{sec:wilson_benchmark}

As seen above, local DMRG updates can restrict the set of accessible electric paths.
Additional electric configurations can be generated by applying the spatial Wilson loop. Its action preserves the matter occupations
while changing the electric representation on
every link by half a unit of angular momentum
[Eq.~\eqref{eq:wilson_selection}].
We now investigate whether the resulting
variational directions can improve the
ground-state approximation.

\paragraph{Variational protocol.}
For each $(N,x,D)$, we start from the optimized
state $\ket{\psi_{\rm DMRG}}$ selected according
to the procedure described in
Sec.~\ref{sec:dmrg_benchmark}.
Following Sec.~\ref{sec:algorithm}, we apply
$\WW_J$ four times in succession, compressing
each generated state to a bond dimension cap
$D_W=D$. Together with the initial state, these
vectors span a five-dimensional variational
subspace ($K_W=5$) in all cases considered.

Solving the generalized eigenvalue problem in
Eq.~\eqref{eq:wilson_ritz} determines the
normalized linear combination $\ket{\phi_W}$
that minimizes the energy within this subspace.
We then compress $\ket{\phi_W}$ to the original
bond dimension cap $D$ and normalize the result
to obtain the Wilson-enriched state $\ket{\psi_W}$.

To distinguish the effect of enrichment from
that of further local optimization, we compare
$\ket{\psi_W}$ with the states obtained by
restarting DMRG from either $\ket{\psi_W}$ or
$\ket{\psi_{\rm DMRG}}$. We refer to the latter
procedure as an ordinary DMRG restart.
Both restarts use the same bond dimension cap,
sweep limit and energy convergence criterion,
without flux protection or noise.

\begin{figure*}[tbp]
    \centering
    \includegraphics[width=\textwidth]
    {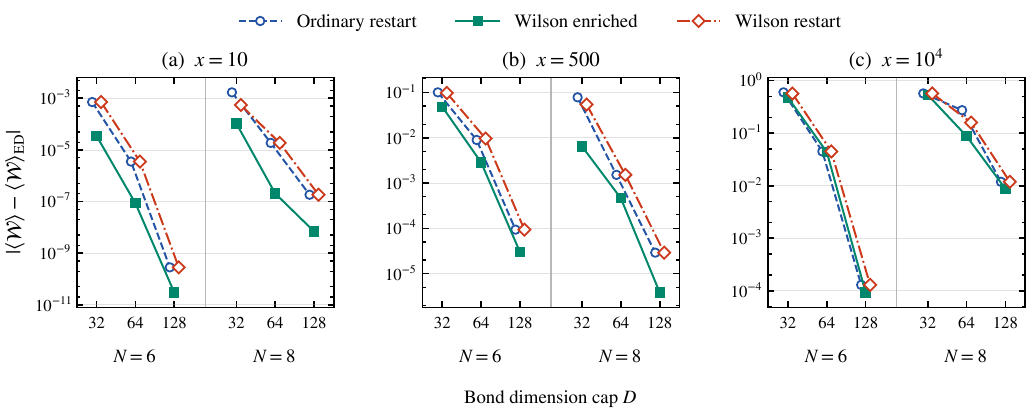}
    \caption{
    Absolute Wilson-loop error with respect to
    ED for $N=6,8$, $J=2$ and (a) $x=10$,
    (b) $x=500$ and (c) $x=10^4$.
    For each lattice size, we consider bond
    dimension caps $D=32,64,128$.
    Circles denote ordinary DMRG restarts,
    squares the Wilson-enriched states immediately
    after compression, and diamonds the results
    of restarting DMRG from these states.
    All three calculations share the same initial
    optimized MPS, selected as described in
    Sec.~\ref{sec:dmrg_benchmark}.
    We use $\eta=1$ and $D_W=D$ throughout.
    Markers are displaced horizontally for clarity.
    The vertical scales differ between panels.
    }
    \label{fig:wilson_stages}
\end{figure*}

\paragraph{Accuracy of the Wilson-loop expectation value.}
As shown in Fig.~\ref{fig:wilson_stages},
Wilson-loop enrichment yields a more accurate
Wilson-loop expectation value than the ordinary
DMRG restart for all $18$ combinations of
$N$, $x$ and $D$ considered.
The reduction in the absolute error ranges
from a factor of $1.02$ to approximately $92$,
with a median factor of $3.2$.
The improvement is particularly pronounced at
$x=10$, where the error decreases by approximately
one to two orders of magnitude for both lattice
sizes, whereas at $x=10^4$ the reduction factors
range from $1.02$ to $3.12$.

The improvement persists even when the ordinary
DMRG restart already provides an accurate
approximation to the ground state.
For example, at $N=8$, $x=10$ and $D=64$,
the ordinary restart yields a ground-state
infidelity of $2.75\times10^{-9}$ and an
absolute energy error of $1.84\times10^{-8}$.
Wilson-loop enrichment reduces the absolute
Wilson-loop error from $1.87\times10^{-5}$
to $2.04\times10^{-7}$, even though both states
retain the same boundary representations
$b=0,1/2,1$. The benefit of enrichment thus
extends beyond restoring boundary representations
lost during the DMRG sweeps.

The Wilson-enriched state also exhibits a
smaller ground-state infidelity in $17$ of
the $18$ cases. In the remaining case, both
infidelities are of order $10^{-14}$.
Nevertheless, the energy of the compressed
Wilson-enriched state is higher than that of
the ordinary restart in all $18$ calculations,
although some differences are close to
numerical precision.

\paragraph{Effect of MPS compression.}
To understand this increase in energy, we
distinguish the variational minimization within
the Wilson subspace from the subsequent
compression. Since $\ket{\psi_{\rm DMRG}}$
belongs to this subspace, the normalized
Ritz state satisfies
\begin{equation}
    \bra{\phi_W}H_J\ket{\phi_W}
    \leq
    \bra{\psi_{\rm DMRG}}H_J
    \ket{\psi_{\rm DMRG}}.
    \label{eq:wilson_variational_bound}
\end{equation}
This bound compares the Ritz energy with that
of the initial MPS before either restart and
does not necessarily hold after compressing $\ket{\phi_W}$.

For instance, at $N=8$, $x=500$ and $D=32$,
the absolute energy error decreases from
$2.49\times10^{-5}$ to $1.66\times10^{-5}$
during the variational minimization, while
compression increases it to $4.72\times10^{-5}$.
The absolute Wilson-loop error decreases from
$7.82\times10^{-2}$ to $6.29\times10^{-3}$
and increases only slightly to $6.42\times10^{-3}$
upon compression. Thus, compression removes
the entire gain in energy while preserving
most of the improvement in the Wilson loop.

At $D_W=D$, none of the $72$ intermediate
compressions and only one of the $18$ final
compressions satisfy the prescribed relative
tolerance of $10^{-7}$.
Figure~\ref{fig:wilson_stages} therefore
characterizes the performance of the enrichment
at a fixed bond dimension cap.

\paragraph{Effect of subsequent DMRG sweeps.}
In all $18$ cases, restarting DMRG from
$\ket{\psi_W}$ increases the absolute
Wilson-loop error, even though the additional
sweeps can lower the variational energy.
For the preceding example, the Wilson-loop
error increases from $6.42\times10^{-3}$ to
$5.43\times10^{-2}$, while the energy error
decreases from $4.72\times10^{-5}$ to
$3.05\times10^{-5}$. The ground-state
infidelity simultaneously increases from
$1.93\times10^{-5}$ to $7.44\times10^{-4}$.

To understand how the energy can decrease
while the ground-state fidelity deteriorates,
we expand a normalized variational state in
the eigenbasis of $H_J$,
\begin{equation}
    \ket{\psi}=\sum_n c_n\ket{\Omega_n},
    \qquad
    H_J\ket{\Omega_n}=E_n\ket{\Omega_n},
\end{equation}
where $\ket{\Omega_0}$ denotes the ground state.
The energy error and the ground-state infidelity,
with $F=|c_0|^2$, are then given by
\begin{align}
    E-E_0&=\sum_{n>0}|c_n|^2(E_n-E_0),
    \nonumber\\
    1-F&=\sum_{n>0}|c_n|^2.
\end{align}
While the infidelity measures the total
excited-state probability, the energy error
weights each contribution by its excitation
energy. For $F<1$, their ratio
\begin{equation}
    \overline{\Delta}_{\rm exc}
    =\frac{E-E_0}{1-F}
    =\frac{\sum_{n>0}|c_n|^2(E_n-E_0)}
    {\sum_{n>0}|c_n|^2}
    \label{eq:mean_excitation}
\end{equation}
therefore gives the mean excitation energy
of the component of $\ket{\psi}$ orthogonal
to the ground state.

For the preceding example, restarting DMRG
reduces $\overline{\Delta}_{\rm exc}$ from
$2.44$ to $0.0411$. This reduction by a
factor of approximately $59$ more than
compensates for the increase in excited-state
probability by a factor of approximately $38$,
explaining the decrease in variational energy.

The Wilson-loop expectation value is also
sensitive to coherences between the ground
and excited states. Defining
$\Delta W=\langle\WW_J\rangle_\psi
-\langle\WW_J\rangle_{\Omega_0}$
and choosing the overall phase of $\ket{\psi}$
such that $c_0=\sqrt{F}$, we obtain, for
$F$ close to unity,
\begin{align}
    \Delta W
    &=2\sqrt{F}\,\mathrm{Re}
    \sum_{n>0}c_n
    \bra{\Omega_0}\WW_J\ket{\Omega_n}
    \nonumber\\
    &\quad+\mathcal O(1-F).
    \label{eq:wilson_error_expansion}
\end{align}
The leading correction can therefore be
linear in the excited-state amplitudes,
whereas the energy error is quadratic.
For a small spectral gap, an
appreciable admixture of low-lying excited
states may entail only a small energy cost.

These results demonstrate that Wilson-loop
enrichment can substantially improve the
accuracy of global gauge observables at fixed
bond dimension, although subsequent local
energy minimization can undo much of this
improvement. We therefore investigate whether
Hamiltonian residual enrichment can further
lower the variational energy while preserving
the accuracy gained through the Wilson loop.

\subsection{Effect of Hamiltonian residual enrichment}
\label{sec:residual_benchmark}

\paragraph{Variational protocol.}
We consider an eight-cell lattice with electric
cutoff $J=2$, bond dimension cap $D=64$ and
fifteen values of $x$ between $0.1$ and $10^4$.
At each coupling, we select the initial state
$\ket{\psi_{\rm DMRG}}$ according to the
procedure described in Sec.~\ref{sec:dmrg_benchmark}.

Starting from this common state, we construct
the Hamiltonian subspace of Eq.~\eqref{eq:KH}
either directly or after Wilson-loop enrichment
with $K_W=5$. In the latter case, the initial
vector of the Hamiltonian subspace is the
compressed Wilson-enriched state $\ket{\psi_W}$.
In both cases, we consider $K_H=2,3,5$ and
keep the energy shift fixed at the expectation
value of $H_J$ in the initial vector of the
corresponding subspace.

To compare the two procedures at the same
number of operator applications, we also
consider $K_H=9$ when starting directly from
$\ket{\psi_{\rm DMRG}}$. The eight applications
of the shifted Hamiltonian can then be compared
with four applications of $\WW_J$ followed by
four applications of the shifted Hamiltonian
($K_W=K_H=5$), although their computational
costs may differ. We also investigate the
reverse ordering of the two enrichment
procedures with $K_H=K_W=5$.

We impose the same bond dimension cap $D$
on the generated vectors and on the optimized
linear combination at each stage. No additional
DMRG sweeps are performed after enrichment.
For comparison, we retain the ordinary DMRG
restart described in Sec.~\ref{sec:wilson_benchmark}.

\begin{figure*}[tbp]
    \centering
    \includegraphics[width=\textwidth]
    {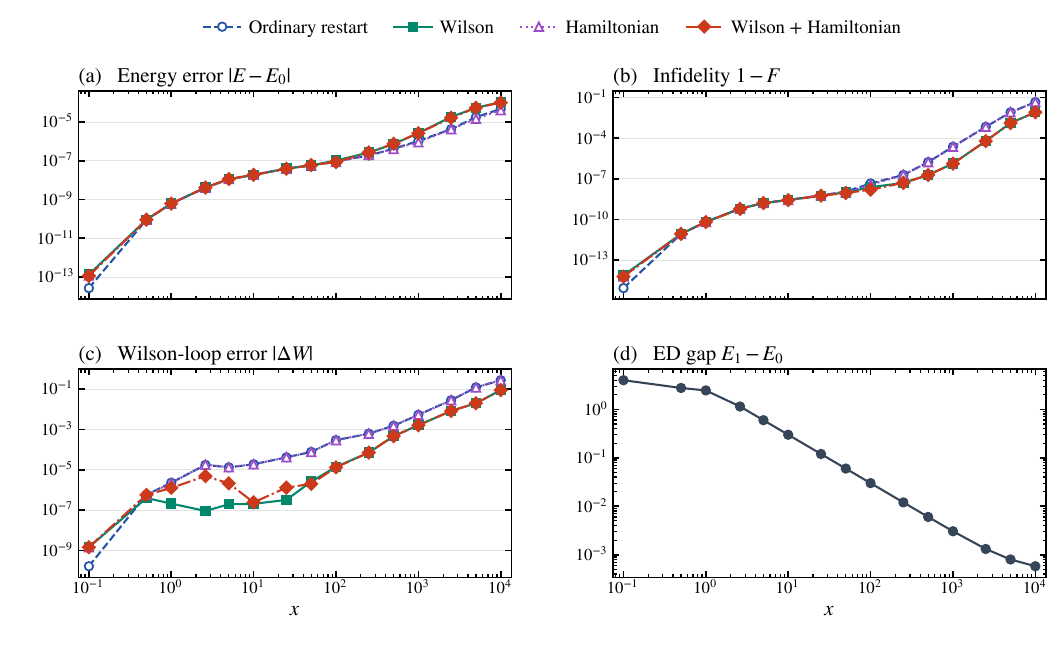}
    \caption{
    Coupling dependence of the variational errors
    for $N=8$, $J=2$ and $D=64$.
    The panels show (a) the absolute ground-state
    energy error, (b) the ground-state infidelity,
    (c) the absolute Wilson-loop error and
    (d) the spectral gap obtained by ED.
    Circles and squares denote the ordinary DMRG
    restart and Wilson-loop enrichment ($K_W=5$),
    respectively. Triangles denote Hamiltonian
    residual enrichment alone ($K_H=9$) and
    diamonds Wilson-loop enrichment followed by
    Hamiltonian residual enrichment
    ($K_W=K_H=5$).
    All variational errors are evaluated after
    compression with respect to the ED ground
    state at the same electric cutoff.
    Several curves overlap.
    }
    \label{fig:coupling_scan}
\end{figure*}

\paragraph{Coupling dependence of the variational errors.}
At strong coupling, the ordinary DMRG restart
already provides an accurate approximation to
the ground state, and the different enrichment
procedures yield comparable energy errors and
infidelities after compression
[Figs.~\ref{fig:coupling_scan}(a,b)].

As $x$ increases, the distinction between
the two enrichment procedures becomes more
pronounced, particularly for the Wilson-loop
expectation value [Fig.~\ref{fig:coupling_scan}(c)].
At $x=10$, Hamiltonian residual enrichment
alone changes the absolute Wilson-loop error
from $1.87\times10^{-5}$ for the ordinary
restart to $1.86\times10^{-5}$.
Wilson-loop enrichment reduces this error
to $2.04\times10^{-7}$. Subsequent Hamiltonian
residual enrichment largely preserves this
improvement, yielding an error of
$2.43\times10^{-7}$, approximately $77$ times
smaller than that obtained with the Hamiltonian
alone.

At $x=100$, Hamiltonian residual enrichment
of $\ket{\psi_W}$ improves all three quantities
shown in Fig.~\ref{fig:coupling_scan}(a)--(c).
The resulting absolute energy error of
$8.55\times10^{-8}$ is comparable to that
obtained with the Hamiltonian alone
($8.49\times10^{-8}$), while the absolute
Wilson-loop error is considerably smaller
($1.32\times10^{-5}$ compared with
$2.93\times10^{-4}$).

For all thirteen sampled couplings $x\geq1$,
the combined procedure with $K_W=K_H=5$ yields
a smaller Wilson-loop error and a higher
ground-state fidelity than Hamiltonian residual
enrichment alone with $K_H=9$, despite the
latter yielding a lower variational energy
in every case. This behavior is consistent
with the different dependence of the energy
error and the infidelity on the excitation
spectrum discussed in
Sec.~\ref{sec:wilson_benchmark}.

\paragraph{Complementarity of the two enrichment procedures.}
To understand the origin of these differences,
consider the action of the two operators on a
normalized initial state
$\ket{a}=\sum_n c_n\ket{\Omega_n}$ with energy
$E_a=\bra{a}H_J\ket{a}$, where $\ket{\Omega_n}$
are the eigenstates of $H_J$ with energies $E_n$.
In the absence of compression, successive
applications of the shifted Hamiltonian give
\begin{equation}
    (H_J-E_a I)^k\ket{a}
    =\sum_n c_n(E_n-E_a)^k\ket{\Omega_n}.
\end{equation}
An arbitrary linear combination of these states
can therefore be written as
\begin{equation}
    \ket{\psi}
    =\sum_n c_n
    p_{K_H-1}(E_n-E_a)\ket{\Omega_n},
\end{equation}
where $p_{K_H-1}$ is a polynomial of degree
at most $K_H-1$.
Minimizing the energy within this subspace
thus amounts to determining a polynomial
that reweights the spectral components of
the initial state. For a small number of
Hamiltonian applications, it can be difficult
to distinguish closely spaced energy levels
while simultaneously suppressing higher-energy
contributions.

The Wilson loop, on the other hand, can directly
mix different energy eigenstates,
\begin{equation}
    \WW_J\ket{a}
    =\sum_{m,n}c_n
    \bra{\Omega_m}\WW_J\ket{\Omega_n}
    \ket{\Omega_m}.
\end{equation}
It can therefore generate components absent
from the initial state through nonvanishing
off-diagonal matrix elements. In the electric
basis, this property is reflected in the
simultaneous change of the electric representation
on every link according to
Eq.~\eqref{eq:wilson_selection}.
The two operators thus generate complementary
variational directions, a distinction that
may become particularly relevant as the
spectral gap decreases
[Fig.~\ref{fig:coupling_scan}(d)].

Indeed, at large $x$, the Wilson-enriched and
sequentially enriched states yield very similar
Wilson-loop errors and infidelities, as do
the ordinary DMRG restart and Hamiltonian
residual enrichment alone
[Figs.~\ref{fig:coupling_scan}(b,c)].
Much of the improvement in these quantities
therefore originates from the inclusion of
the Wilson loop.

\paragraph{Effect of ordering and compression.}
Reversing the order of the two enrichment
procedures yields similar energy errors,
ground-state infidelities and residual norms.
The mutual infidelity of the two final compressed
states remains below $6.3\times10^{-5}$
throughout the scan. The Wilson-loop expectation
value, however, exhibits a more pronounced
sensitivity to the ordering, particularly at
small and intermediate $x$.

At $x=2.6$, for instance, the absolute Wilson-loop
error before the final compression is
$7.06\times10^{-8}$ when Hamiltonian residual
enrichment is applied last and $4.04\times10^{-7}$
when Wilson-loop enrichment is applied last.
Compression reverses their relative accuracy,
yielding errors of $4.87\times10^{-6}$ and
$7.74\times10^{-8}$, respectively, although
the mutual infidelity of the resulting states
is only $2.59\times10^{-10}$.
This sensitivity is consistent with the linear
dependence of the leading Wilson-loop correction
on the excited-state amplitudes in
Eq.~\eqref{eq:wilson_error_expansion}.
At every sampled coupling $x\geq50$, applying
Hamiltonian residual enrichment last yields
the smaller Wilson-loop error after compression.

The final compression also limits the energetic
improvement attainable through Hamiltonian
residual enrichment. At $x=10$, the energy
error of the Wilson-enriched state decreases
from $1.85\times10^{-8}$ to $6.05\times10^{-10}$
upon minimizing the energy in the Hamiltonian
subspace with $K_H=5$. Compressing the optimized
linear combination back to $D=64$ increases
the error to $1.87\times10^{-8}$.

None of the $300$ intermediate compressions
and only nine of the $135$ compressions of
optimized linear combinations, all at $x=0.1$,
satisfy the prescribed relative tolerance
of $10^{-7}$.
Wilson-loop enrichment generates additional
electric-flux configurations, while Hamiltonian
residual enrichment can further lower the energy.
At fixed bond dimension, however, compression
can offset much of the latter improvement.

\begin{figure*}[tbp]
\centering
\includegraphics[width=\textwidth]{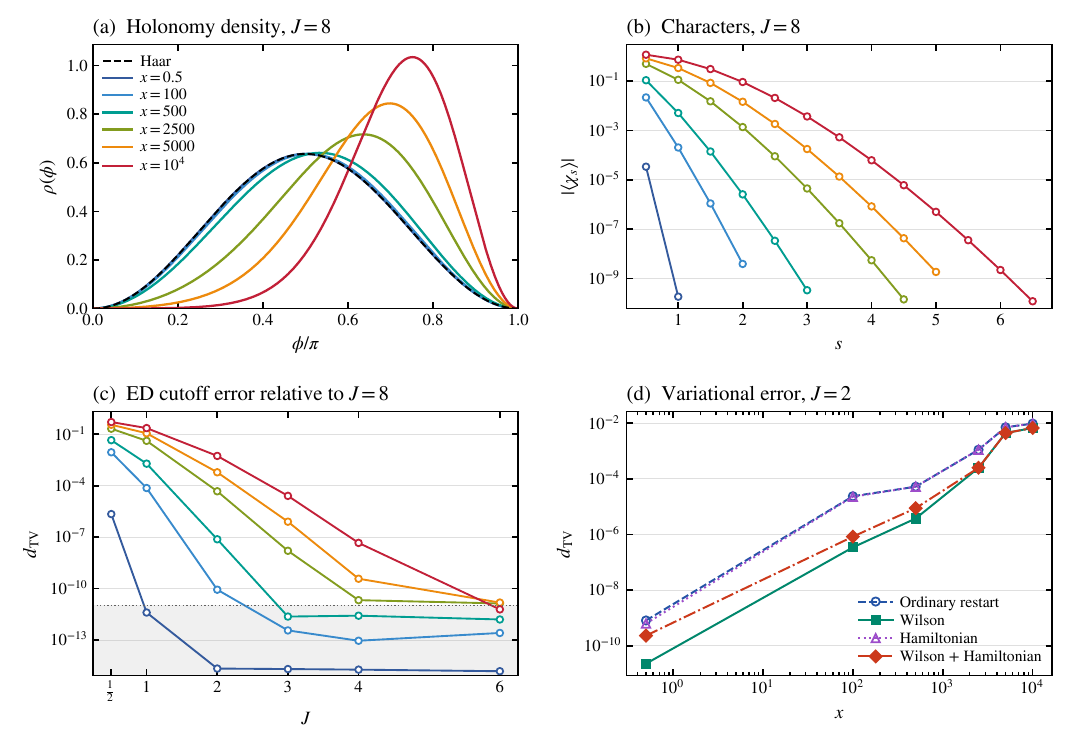}
\caption{Ground-state holonomy distribution for $N=8$
at half filling and $\mass=1$.
(a) Probability density $\rho(\phi)$ obtained by
ED at $J=8$. The dashed black line denotes the
Haar density $(2/\pi)\sin^2\phi$.
(b) Corresponding character coefficients
$|\rho_s|$ for $s>0$, omitting values below
$10^{-10}$.
(c) Total variation distance $d_{\rm TV}$ between
the ED distributions at cutoffs $J$ and
$J_{\rm ref}=8$. The shaded region indicates
$d_{\rm TV}<10^{-11}$.
Colors in (a)--(c) denote the same values of $x$.
(d) Total variation distance between the MPS and
ED distributions at $J=2$, with $D=128$.
The four curves correspond to an ordinary DMRG
restart, Wilson-loop enrichment ($K_W=5$),
Hamiltonian residual enrichment ($K_H=9$),
and the two enrichments applied in that order
($K_W=K_H=5$).}
\label{fig:holonomy_distribution}
\end{figure*}

\subsection{Reconstruction of the holonomy distribution}
\label{sec:holonomy_results}

The fundamental Wilson loop determines only the
first nontrivial coefficient in the character
expansion of Eq.~\eqref{eq:rho}. We now examine
whether the improvement in $\langle\WW\rangle$
obtained through Wilson-loop enrichment extends
to the full holonomy distribution.

At strong coupling, the electric energy favors
paths with $j_i=0$ on every link. For these paths,
the entire angular dependence of
Eq.~\eqref{eq:exactMPS} resides in $u_1(\phi)$,
giving the Haar density
$\rho(\phi)=(2/\pi)\sin^2\phi$.
For $N=8$, the ED distribution at $x=0.5$ is
already nearly indistinguishable from this limit.
As $x$ increases, probability shifts towards
larger holonomy angles and higher characters
contribute more appreciably to the distribution
[Figs.~\ref{fig:holonomy_distribution}(a,b)].

The role of the different characters follows
from their reflection property
$\chi_s(\pi-\phi)=(-1)^{2s}\chi_s(\phi)$.
Since the Haar density is invariant under this
reflection, integer-spin and half-odd-integer
characters determine the symmetric and
antisymmetric parts of $\rho(\phi)$ about
$\pi/2$, respectively. The fundamental Wilson
loop probes only the $s=1/2$ contribution to
the latter.

To quantify the accuracy of the reconstructed
distributions, we introduce the total variation
distance between two probability densities
$\rho$ and $\widetilde\rho$,
\begin{equation}
    d_{\rm TV}(\rho,\widetilde\rho)
    =\frac12\int_0^\pi\dd\phi\,
    |\rho(\phi)-\widetilde\rho(\phi)|.
    \label{eq:holonomy_tv}
\end{equation}
Figure~\ref{fig:holonomy_distribution}(c)
shows the effect of the electric cutoff on the
ED distribution. At $x=10^4$, the distance to
the reference distribution at $J_{\rm ref}=8$
decreases from $5.48\times10^{-3}$ at $J=2$
to $4.64\times10^{-8}$ at $J=4$.

To isolate the variational error, we compare
the MPS and ED distributions at the same
cutoff $J=2$ [Fig.~\ref{fig:holonomy_distribution}(d)].
We use the four procedures of
Fig.~\ref{fig:coupling_scan} with $D=128$.
For each final MPS, we exploit the factorization
of the character matrix elements in
Eq.~\eqref{eq:general_loopfactor} to evaluate
$\langle\chi_s(P)\rangle$ by contracting the
corresponding local operators between the MPS
and its conjugate. The resulting nine coefficients
determine the full holonomy distribution through
Eq.~\eqref{eq:rho}, without explicitly constructing
the wavefunction in the holonomy representation.
For comparison, the ED distribution is obtained
directly from the Fourier representation of the
wavefunction introduced in Sec.~\ref{sec:validation}.

Wilson-loop enrichment reduces the total variation
distance relative to the ordinary DMRG restart
at all six couplings, with the largest improvement
observed at $x=100$, where the distance decreases
by a factor of $69$.
At $x=10^4$, the remaining variational error of
$6.74\times10^{-3}$ is comparable to the error
introduced by the electric cutoff.

The distinction between the accuracy of the
Wilson loop and that of the full distribution
is particularly clear at $x=500$.
Subsequent Hamiltonian residual enrichment
changes the absolute error in $\langle\WW\rangle$
by less than $1\%$, while the absolute error
in the spin-$3/2$ character more than doubles.
The corresponding total variation distance
increases from $3.77\times10^{-6}$ to
$8.85\times10^{-6}$.
\subsection{Spatial Wilson loop on larger lattices}
\label{sec:large_N}

We finally investigate the spatial Wilson loop on
a periodic lattice of $N=24$ cells, for which the
dimension of the physical Hilbert space already
exceeds $10^{13}$ at $J=2$, placing it well beyond the reach of direct ED.

For this purpose, we exploit the fact that the
Wilson-loop operator is independent of the
coupling $x$. Starting from a DMRG state obtained
at a reference coupling $x_0$, we construct the
Wilson vectors of Eq.~\eqref{eq:wilson_vectors}
and use the resulting variational subspace for
all values of $x$. Since the coupling dependence
of the Hamiltonian enters exclusively through
the electric term, its matrix elements in this
subspace satisfy
\begin{align}
    H_{kl}(x)
    &=H_{kl}(x_0)
    +\frac12\left(\frac1x-\frac1{x_0}\right)
    \bra{w_k}\He\ket{w_l}.
    \label{eq:projected_coupling_scan}
\end{align}
The matrix elements of the electric Hamiltonian,
the Wilson loop and the overlap matrix can
therefore be evaluated once for the entire
coupling scan. At each value of $x$, we then
solve the generalized eigenvalue problem of
Eq.~\eqref{eq:wilson_ritz} and evaluate the
Wilson-loop expectation value directly in the
optimized linear combination, without further
compression or Hamiltonian residual enrichment.
The bond dimension cap $D$ thus applies to the
individual Wilson vectors.
\begin{figure*}[tbp]
    \centering
    \includegraphics[width=\textwidth]
    {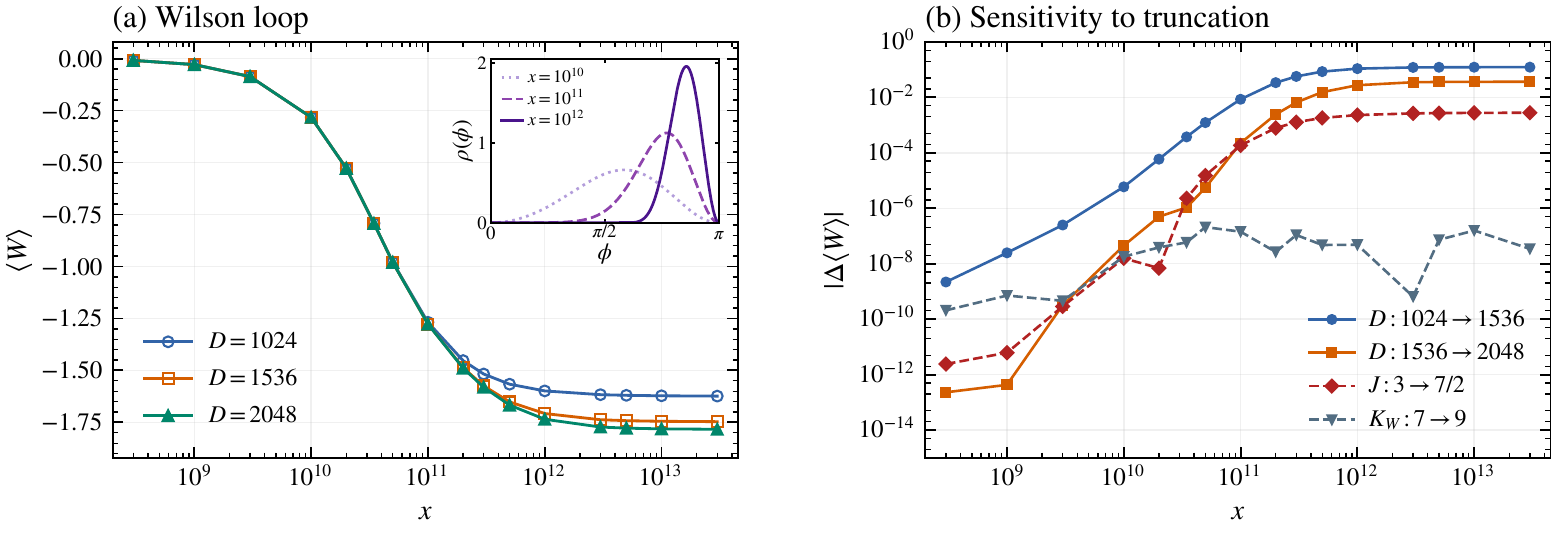}
    \caption{
    Spatial Wilson loop and holonomy distribution
    on a periodic lattice of $N=24$ cells at half
    filling and $\mass=1$.
    (a) Wilson-loop expectation value as a
    function of $x$ for different bond dimension
    caps $D$, with $J=7/2$ and $K_W=7$.
    The inset shows the probability density
    $\rho(\phi)$ of the spatial holonomy angle
    reconstructed from Eq.~\eqref{eq:rho} at
    three representative couplings for $D=2048$.
    (b) Absolute changes in the Wilson-loop
    expectation value upon increasing the bond
    dimension cap $D$, the electric cutoff $J$
    and the number of Wilson vectors $K_W$.
    The comparisons in $D$ are performed at
    $J=7/2$ and $K_W=7$, the comparison in $J$
    at $D=1024$ and $K_W=7$, and the comparison
    in $K_W$ at $J=7/2$ and $D=2048$.
    Lines connecting symbols are guides to the eye.
    }
    \label{fig:N24_Wilson}
\end{figure*}

Guided by preliminary numerical calculations
and an analytical estimate of the characteristic
coupling scale, to be discussed in a forthcoming
work, we consider sixteen values of $x$ between
$3\times10^8$ and $3\times10^{13}$.
For all calculations, we use the same initial
state obtained by ordinary DMRG at
$x_0=3.45\times10^{10}$, $J=3$ and $D=768$.
When increasing the electric cutoff to $J=7/2$,
we embed this state in the enlarged physical
Hilbert space by assigning zero amplitude to
the additional electric paths. These paths can
subsequently be populated through the action
of the Wilson loop.
Figure~\ref{fig:N24_Wilson}(a) shows that the
magnitude of the Wilson-loop expectation value
increases with $x$ and approaches a plateau
for each bond dimension considered.
The three calculations agree closely over
the initial part of the crossover, while
appreciable differences emerge at larger $x$.
For instance, increasing $D$ from $1536$ to
$2048$ changes the Wilson-loop expectation
value by less than $6\times10^{-6}$ for all
sampled couplings up to $x=5\times10^{10}$.

To examine how the crossover affects the holonomy distribution, we use the character expansion of
Eq.~\eqref{eq:rho} and reconstruct $\rho(\phi)$
by evaluating the matrix elements of the
characters $\chi_s(P)$ between the Wilson
vectors. At $J=7/2$, only fifteen expansion
coefficients are required to recover the full
distribution of the variational state.
The inset of Fig.~\ref{fig:N24_Wilson}(a)
shows the resulting probability densities at
$x=10^{10}$, $10^{11}$ and $10^{12}$.
Since $\WW=2\cos\phi$, the increasingly negative
Wilson-loop expectation value reflects a
redistribution of probability towards larger
holonomy angles.

The dependence on the different truncation
parameters is examined in
Fig.~\ref{fig:N24_Wilson}(b).
At the largest coupling considered,
$x=3\times10^{13}$, increasing $D$ from
$1024$ to $1536$ changes the Wilson-loop
expectation value by $0.123$, while a further
increase to $D=2048$ reduces this difference
to $0.0366$. At the same coupling, increasing
the electric cutoff from $J=3$ to $7/2$ at
$D=1024$ changes the expectation value by
$2.79\times10^{-3}$.
The dependence on the number of Wilson vectors
is particularly weak at $D=2048$, where
increasing $K_W$ from $7$ to $9$ changes the
expectation value by less than
$2.1\times10^{-7}$ throughout the coupling scan.

The remaining sensitivity to the bond dimension
at weak coupling is consistent with the
compression errors encountered during the
construction of the Wilson vectors.
Even at $D=2048$, the prescribed relative
tolerance $\eta_W=10^{-7}$ is not reached in
five of the eight applications of the Wilson
loop. While the present approach allows us to
resolve the crossover and reconstruct the
holonomy distribution on a lattice well beyond
the reach of ED, a precise determination of
the plateau height requires further convergence
with respect to the variational and electric
truncations.

\section{Conclusions and outlook}
\label{sec:conclusions}

In this work, we have established an explicit connection
between the gauge-fixed holonomy and electric representations
of SU(2) lattice gauge theory with staggered fermions
on a spatial ring.

Starting from the gauge-fixed Hamiltonian, we have
factorized the nonlocal electric interactions into
a sum of mutually commuting radial differential
operators, one for each link of the lattice.
Their spectral properties yield the familiar
angular-momentum coupling rules of the electric
representation. We have also constructed their
simultaneous eigenfunctions explicitly as matrix
products of Clebsch--Gordan matrices and the
spatial holonomy.

This construction uses the locality of the
Hamiltonian in the electric representation while
retaining direct access to the global gauge
degree of freedom.
The Hamiltonian admits an MPO representation
whose auxiliary dimension is bounded independently
of the electric cutoff.
Moreover, at a finite cutoff $J$, only $4J+1$
character expectation values are required to
reconstruct the full probability distribution
of the spatial holonomy angle, irrespective of
the lattice size.

Our numerical results show that convergence of
the ground-state energy can be misleading when
assessing the accuracy of global gauge observables
at weak coupling.
In particular, local DMRG updates can eliminate
entire boundary electric-flux sectors from the
variational space while preserving gauge invariance.
To address this difficulty, we have introduced
a variational enrichment procedure based on the
spatial Wilson loop.
Its action generates electric-flux fluctuations
around the entire lattice.
Comparisons with exact diagonalization demonstrate
substantial improvements in both the ground-state
fidelity and the accuracy of the Wilson-loop
expectation value.

Finally, we have applied this approach to a
periodic lattice of $24$ cells.
We have resolved a pronounced crossover in the
Wilson-loop expectation value and reconstructed
the corresponding holonomy distributions.
At weak coupling, compression errors during
Wilson-loop enrichment still limit the accuracy
of the calculation.
The physical origin of this crossover and its
dependence on the lattice size and fermion mass
remain open questions.

An extension to SU(3) would require accounting
for the two independent holonomy angles and
the multiplicities that can arise in the coupling
of electric and matter representations.
It would also be interesting to investigate
whether the present construction can be extended
to lattices with several independent spatial
loops.

\begin{acknowledgments}
This research was conducted independently, without
institutional affiliation or research funding.
The original research idea, formulation of the
problem, and scientific direction of this work
are my own.

I acknowledge the use of ChatGPT (OpenAI) for assistance with certain
analytical derivations and numerical implementations,
and the preparation of the manuscript.
I take full responsibility for the scientific
content of this work and any remaining errors.
\end{acknowledgments}

\section*{Data and code availability}

The numerical data and source code supporting
the results of this work are available from
the author upon reasonable request. The source
code is under active development as part of
ongoing research.

\appendix
\section{Gauge fixing and solution of Gauss's law}
\label{app:ut_ring}

\subsection{Local color frames and periodicity}

To distribute the spatial holonomy uniformly around the
ring, we introduce local SU(2) rotations $V_n$ and write
$f_n^{\rm old}=V_n f_n^{\rm UT}$. In the uniform-twist
(UT) gauge, the link matrix in each hopping term must
satisfy
\begin{equation}
    V_n^\dagger U_n V_{n+1}=U(\phi),
    \qquad U(\phi)=e^{i\theta T^3},
    \quad \theta=\frac{2\phi}{N}.
    \label{eq:UT_condition_ring}
\end{equation}
Writing $W_n=U_1\cdots U_n$ with $W_0=I$, we iterate
the recurrence $V_{n+1}=U_n^\dagger V_n U(\phi)$ to obtain
\begin{equation}
    V_n=W_{n-1}^\dagger V_1 U(\phi)^{n-1}.
\end{equation}
Since $W_N=P_N$ and $U(\phi)^N=P(\phi)$, periodicity
$V_{N+1}=V_1$ requires $V_1^\dagger P_N V_1=P(\phi)$.
With the diagonalization $P_N=S^\dagger P(\phi)S$
of Sec.~\ref{sec:model}, we may therefore choose
$V_1=S^\dagger$ and obtain
\begin{equation}
    V_n=W_{n-1}^\dagger S^\dagger U(\phi)^{n-1}.
    \label{eq:V_ut_ring}
\end{equation}
The first factor compensates for parallel transport
from cell $1$ to cell $n$, while the last distributes
the twist uniformly. Equation~\eqref{eq:UT_condition_ring}
then holds also on the closing link, so that red and
green fermions acquire phases $e^{i\phi}$ and $e^{-i\phi}$,
respectively, around the ring.

Restricting $\phi$ to $[0,\pi]$ fixes the ordering of
the holonomy eigenvalues. For $0<\phi<\pi$, the
eigenvalues are distinct, but we may still replace
$S$ by $e^{i\alpha T^3}S$ for any real $\alpha$.
By Eq.~\eqref{eq:V_ut_ring}, this induces the same
rotation $V_n\to V_n e^{-i\alpha T^3}$ at every cell.
The generator $Q_{\rm tot}^3=\sum_n Q_n^3$ of this
residual U(1) symmetry must therefore annihilate
physical states.
At $\phi=0$ and $\pi$, the holonomy is
proportional to the identity and is therefore
invariant under arbitrary $SU(2)$ color rotations.

\subsection{Gauss's law in the uniform-twist gauge}

Since the rotations in Eq.~\eqref{eq:V_ut_ring} depend on
the links, transforming the electric generators directly
would require differentiating the local color frames.
We avoid this step by applying Gauss's law to the
original physical wavefunction $\Psi_{\rm phys}(f;\{U_n\})$
before setting $U_n=U(\phi)$ for all $n$.
Here $f$ labels the fermionic configuration.
Denoting evaluation in the UT gauge by $|_{\rm UT}$,
we write
\begin{equation}
    \Phi(f,\phi)=\left.\Psi_{\rm phys}\right|_{\rm UT},
    \qquad
    \mathcal E_i^a\Phi
    =\left.(L_i^a\Psi_{\rm phys})\right|_{\rm UT}.
    \label{eq:restricted_electric_field}
\end{equation}
The order matters because a variation of a single link
generally takes the configuration outside the UT gauge.

The left and right generators describe the same electric
field in the color frames at the two ends of a link.
They are related by
\begin{align}
    R_i^a&=\sum_b\mathcal R_{ab}(U_i)L_i^b,
    \nonumber\\
    \mathcal R_{ab}(U_i)&=2\Tr(T^a U_i^\dagger T^b U_i).
\end{align}
For $U_i=U(\phi)$, this is a rotation through $\theta$
about the third color axis. Gauss's law thus becomes
\begin{equation}
    \mathcal E_i^a\Phi
    -\sum_b\mathcal R_{ab}(U(\phi))\mathcal E_{i-1}^b\Phi
    =Q_i^a\Phi.
    \label{eq:gauss_ut_ring}
\end{equation}
To separate the longitudinal and transverse components,
we use $T^\pm=T^1\pm iT^2$. Since $U(\phi)$ commutes
with $T^3$ and $U(\phi)T^\pm U(\phi)^\dagger
=e^{\pm i\theta}T^\pm$, the same phases multiply
$\mathcal E_{i-1}^\pm=\mathcal E_{i-1}^1\pm i\mathcal E_{i-1}^2$.
With $Q_i^\pm=Q_i^1\pm iQ_i^2$, Eq.~\eqref{eq:gauss_ut_ring}
reduces to
\begin{align}
    (\mathcal E_i^3-\mathcal E_{i-1}^3)\Phi
    &=Q_i^3\Phi,
    \label{eq:cartan_gauss}\\
    (\mathcal E_i^\pm-e^{\pm i\theta}\mathcal E_{i-1}^\pm)\Phi
    &=Q_i^\pm\Phi,
    \label{eq:transverse_gauss}
\end{align}
with all indices taken modulo $N$.

To determine the electric energy, we use the Hermiticity
of $L_i^a$ to write the quadratic form of $\He$ for a
smooth physical state as
\begin{equation}
    q_e[\Psi_{\rm phys}]
    =\langle\Psi_{\rm phys}|\He|\Psi_{\rm phys}\rangle
    =\sum_{i,a}\|L_i^a\Psi_{\rm phys}\|^2.
\end{equation}
At fixed links, a gauge transformation rotates the color
components of each field and acts unitarily on the
fermionic states. The sum of the squared fermionic norms
is therefore gauge invariant. Reducing the link integral
to the radial Haar measure $\dd\mu(\phi)$ derived in
Appendix~\ref{app:radial_ring}, we obtain the electric
quadratic form
\begin{equation}
    q_e[\Phi]=\int_0^\pi\dd\mu(\phi)
    \sum_{i,a}\|\mathcal E_i^a\Phi\|_f^2,
    \label{eq:electric_form_ut}
\end{equation}
where $\|\cdot\|_f$ is the fermionic norm at fixed
$\phi$. The electric energy can therefore be calculated from the fields evaluated in the UT gauge.

\subsection{Real-space inversion}
\label{app:inversion_ring}

We solve Eqs.~\eqref{eq:cartan_gauss}
and~\eqref{eq:transverse_gauss} at fixed $0<\phi<\pi$.
The key difference is the phase accumulated by the
transverse fields over one period. In the following,
$(s)_N$ denotes $s\bmod N$.

\subsubsection{Longitudinal field and kernel}

Iterating Eq.~\eqref{eq:cartan_gauss} gives
\begin{equation}
    \mathcal E_i^3\Phi
    =\mathcal E_0^3\Phi+\sum_{a=1}^i Q_a^3\Phi.
\end{equation}
At $i=N$, periodicity imposes $Q_{\rm tot}^3\Phi=0$
but leaves the uniform field undetermined. We separate
this mode from the zero-mean part by writing
\begin{align}
    \bar{\mathcal E}^3\Phi
    &=\frac{1}{\sqrt N}\sum_i\mathcal E_i^3\Phi,
    \nonumber\\
    \mathcal E_i^3\Phi
    &=\frac{\bar{\mathcal E}^3\Phi}{\sqrt N}
    +\delta\mathcal E_i^3\Phi,
    \qquad \sum_i\delta\mathcal E_i^3\Phi=0.
\end{align}
Translation invariance allows us to express the
zero-mean solution as a convolution,
\begin{equation}
    \delta\mathcal E_i^3\Phi
    =\sum_a g_{(i-a)_N}Q_a^3\Phi.
\end{equation}
The periodic Green function $g_s$ satisfies
\begin{equation}
    g_s-g_{s-1}=\delta_{s0}-\frac1N,
    \qquad \sum_{s=0}^{N-1}g_s=0.
\end{equation}
The subtraction ensures that the right-hand side sums
to zero. It leaves Gauss's law unchanged because
$Q_{\rm tot}^3\Phi=0$.
For $1\leq s<N$, the recurrence gives $g_s=g_0-s/N$.
The zero-mean condition then fixes $g_0$, yielding
\begin{equation}
    g_s=\frac{N-1-2s}{2N},\qquad 0\leq s<N.
    \label{eq:cartan_green_ring}
\end{equation}

The uniform and zero-mean fields are orthogonal in the
sum over links in Eq.~\eqref{eq:electric_form_ut}.
The uniform mode contributes $\|\bar{\mathcal E}^3\Phi\|_f^2$,
while the overlap of the fields generated by charges at
$a$ and $b$ gives the longitudinal kernel. With $d=|a-b|$,
periodicity gives
\begin{align}
    K^\parallel_{ab}
    &=\sum_i g_{(i-a)_N}g_{(i-b)_N}
    \nonumber\\
    &=\sum_s g_s^2
    -\frac12\sum_s(g_{(s+d)_N}-g_s)^2.
\end{align}
From Eq.~\eqref{eq:cartan_green_ring},
$\sum_s g_s^2=(N^2-1)/(12N)$.
The shift by $d$ changes $g_s$ by $-d/N$ for $N-d$
values of $s$ and by $(N-d)/N$ for the $d$ values
that wrap around the ring. The second sum is therefore
$d(N-d)/N$, giving
\begin{equation}
    K^\parallel_{ab}
    =\frac{N^2-1}{12N}-\frac d2+\frac{d^2}{2N},
\end{equation}
as in Eq.~\eqref{eq:Kpar_ring}. The constant term
multiplies $(Q_{\rm tot}^3)^2$ and vanishes on
physical states.

\subsubsection{Transverse fields and kernel}

When we iterate Eq.~\eqref{eq:transverse_gauss} around
the ring, each charge acquires the phase associated
with its transport to link $i$. Periodicity now gives
\begin{equation}
    (1-e^{\pm2i\phi})\mathcal E_i^\pm\Phi
    =\sum_{s=0}^{N-1}e^{\pm is\theta}Q_{i-s}^\pm\Phi.
\end{equation}
Since the prefactor is nonzero for $0<\phi<\pi$,
both transverse fields are uniquely determined.
Defining $h_s=e^{is\theta}/(1-e^{2i\phi})$ for
$0\leq s<N$, we obtain
\begin{align}
    \mathcal E_i^+\Phi&=\sum_a h_{(i-a)_N}Q_a^+\Phi,
    \nonumber\\
    \mathcal E_i^-\Phi&=\sum_a h_{(i-a)_N}^*Q_a^-\Phi.
\end{align}
At $\phi=0,\pi$ the inversion is singular. We discuss
the endpoint conditions in Appendix~\ref{app:radial_ring}.

The transverse contribution to the integrand of
Eq.~\eqref{eq:electric_form_ut} is the average of
$\sum_i\|\mathcal E_i^+\Phi\|_f^2$ and
$\sum_i\|\mathcal E_i^-\Phi\|_f^2$. The latter gives
\begin{align}
    \sum_i\|\mathcal E_i^-\Phi\|_f^2
    &=\sum_{a,b}K^\perp_{ab}
    \langle\Phi|Q_a^+Q_b^-|\Phi\rangle_f,
    \nonumber\\
    K^\perp_{ab}&=\sum_i h_{(i-a)_N}h_{(i-b)_N}^*.
\end{align}
The sum for $\mathcal E_i^+$ gives the same kernel with
the charges in reverse order. Since $[Q_a^+,Q_b^-]=2\delta_{ab}Q_a^3$
and $K^\perp_{aa}=N/(4\sin^2\phi)$ is independent of
$a$, the difference vanishes by Cartan neutrality.

To evaluate the kernel, set $r=(b-a)_N$ and $s=(i-b)_N$.
Using $|1-e^{2i\phi}|^2=4\sin^2\phi$, we find
\begin{equation}
    K^\perp_{ab}
    =\frac{1}{4\sin^2\phi}
    \sum_{s=0}^{N-1}e^{i\theta[(s+r)_N-s]}.
\end{equation}
The difference $(s+r)_N-s$ equals $r$ for $N-r$
terms and $r-N$ for the remaining $r$ terms. Hence
\begin{equation}
    K^\perp_{ab}(\phi)
    =\frac{e^{ir\theta}}{4\sin^2\phi}
    \left(N-r+re^{-2i\phi}\right),
\end{equation}
which reproduces Eq.~\eqref{eq:Kroot_ring}.
The two terms correspond to the two paths connecting the charges around the ring, with relative phase $e^{-2i\phi}$.
As an overlap of field amplitudes, the kernel is
Hermitian and positive semidefinite.

This determines all charge-dependent terms in
Eq.~\eqref{eq:electric_form_ut}. It remains to relate
the uniform longitudinal field $\bar{\mathcal E}^3$
to variations of the holonomy angle.

\section{Radial Hamiltonian and boundary-twist gauge}
\label{app:radial_ring}

\subsection{The zero mode and the holonomy angle}

Gauss's law leaves the uniform longitudinal field
undetermined (Appendix~\ref{app:inversion_ring}).
To relate this field to the holonomy angle, consider
the simultaneous left rotation of all links generated
by $\sum_i L_i^3$. In the uniform-twist (UT) gauge,
each link is given by $U(\phi)=e^{2i\phi T^3/N}$, so
\begin{equation}
    e^{i\epsilon T^3}U(\phi)
    =U\left(\phi+\frac{N\epsilon}{2}\right).
\end{equation}
For $0<\phi<\pi$ and sufficiently small $\epsilon$,
the rotated links remain in the UT gauge.
The rotation therefore shifts the holonomy angle
without requiring a change of fermionic frame.
Using the convention of
Eq.~\eqref{eq:electric_conventions}, the normalized zero mode acts on the reduced
wavefunction $\Phi(f,\phi)$ as
\begin{align}
    \bar{\mathcal E}^3\Phi
    &=\frac{1}{\sqrt N}\sum_i\mathcal E_i^3\Phi
    \nonumber\\
    &=-\frac{i}{\sqrt N}
    \left.\frac{\partial}{\partial\epsilon}
    \Phi\left(f,\phi+\frac{N\epsilon}{2}\right)
    \right|_{\epsilon=0}
    \nonumber\\
    &=-i\frac{\sqrt N}{2}\partial_\phi\Phi.
    \label{eq:zero_mode_radial}
\end{align}
The uniform contribution to each individual link
is thus $\bar{\mathcal E}^3\Phi/\sqrt N
=-i\partial_\phi\Phi/2$.

\subsection{Physical inner product and radial kinetic energy}

To obtain the kinetic energy from
Eq.~\eqref{eq:zero_mode_radial}, we first determine
the measure for $\phi$. Before gauge fixing, the
inner product of two physical states is
\begin{equation}
    \langle\Psi_1|\Psi_2\rangle
    =\int\prod_{i=1}^N\dd U_i\,
    \langle\Psi_1(\{U_i\})|\Psi_2(\{U_i\})\rangle_f,
\end{equation}
where $\dd U_i$ is the normalized SU(2) Haar measure
and the subscript $f$ denotes the fermionic inner
product. We change variables to $W_i=U_1\cdots U_i$,
with $W_0=I$ and $W_N=P_N$. Since
$U_i=W_{i-1}^\dagger W_i$, left invariance of the
Haar measure gives
\begin{equation}
    \prod_{i=1}^N\dd U_i
    =\left(\prod_{i=1}^{N-1}\dd W_i\right)\dd P_N.
\end{equation}
The gauge transformation $g_i=W_{i-1}$ for
$i=1,\ldots,N$, with $g_{N+1}=g_1=I$, sends the
links to $(I,\ldots,I,P_N)$. Since the accompanying
fermionic rotation is unitary, the integrand depends
only on $P_N$ and the first $N-1$ integrations
each give unity.

To perform the remaining integral, we parametrize
the holonomy by
\begin{equation}
    P_N=\cos\phi\,I+i\sin\phi\,\hat{\bm n}\cdot\bm\sigma,
\end{equation}
where $\hat{\bm n}$ is a unit vector and $\bm\sigma$
denotes the vector of Pauli matrices. In these
coordinates, the metric on SU(2), identified with
the unit three-sphere, is
$\dd s^2=\dd\phi^2+\sin^2\phi\,\dd\hat{\bm n}^{\,2}$.
Dividing the volume element by the total volume
$2\pi^2$ gives the normalized Haar measure
\begin{equation}
    \dd P_N=\frac{\sin^2\phi}{2\pi^2}\,
    \dd\phi\,\dd\Omega_2,
\end{equation}
where $\dd\Omega_2$ is the solid-angle element of
$\hat{\bm n}$. Global color rotations change this
orientation by conjugation of $P_N$ while preserving
the fermionic inner product. Integrating over
$\hat{\bm n}$ and evaluating the wavefunctions
$\Phi_1$ and $\Phi_2$ in the UT gauge thus gives
\begin{equation}
    \langle\Psi_1|\Psi_2\rangle
    =\int_0^\pi\dd\mu(\phi)\,
    \langle\Phi_1(\phi)|\Phi_2(\phi)\rangle_f,
\end{equation}
with the normalized radial measure
\begin{equation}
    \dd\mu(\phi)=\mu(\phi)\dd\phi,
    \qquad \mu(\phi)=\frac{2}{\pi}\sin^2\phi.
    \label{eq:radial_measure_ring}
\end{equation}

Substituting Eq.~\eqref{eq:zero_mode_radial} into
the electric quadratic form~\eqref{eq:electric_form_ut}
gives the contribution of the uniform mode,
\begin{equation}
    q_{\rm rot}[\Phi]
    =\frac N4\int_0^\pi\dd\mu(\phi)\,
    \|\partial_\phi\Phi\|_f^2.
\end{equation}

For smooth wavefunctions that vanish in a
neighborhood of both endpoints, integration
by parts gives the radial kinetic operator
\begin{align}
    H_{\rm rot}^{\rm UT}
    &=-\frac{N}{4\mu(\phi)}
    \partial_\phi\bigl(\mu(\phi)\partial_\phi\bigr)
    \nonumber\\
    &=-\frac N4\left(\partial_\phi^2
    +2\cot\phi\,\partial_\phi\right).
\end{align}

\subsection{Flat measure and endpoint conditions}

To remove the first derivative, we absorb the square
root of the Haar weight into the wavefunction,
\begin{equation}
    \psi=u_1\Phi,\qquad
    u_1(\phi)=\sqrt{\mu(\phi)}
    =\sqrt{\frac{2}{\pi}}\sin\phi,
    \label{eq:app_flat_wavefunction_ring}
\end{equation}
so that the inner product now uses the flat measure
$\dd\phi$. With primes denoting derivatives with
respect to $\phi$, we have
\begin{align}
    \mu\,\partial_\phi(\psi/u_1)
    &=u_1\psi'-u_1'\psi,
    \nonumber\\
    \partial_\phi\bigl[\mu\,\partial_\phi(\psi/u_1)\bigr]
    &=u_1\psi''-u_1''\psi.
\end{align}
Using $u_1''=-u_1$, we obtain
\begin{equation}
    u_1 H_{\rm rot}^{\rm UT}u_1^{-1}
    =-\frac N4(\partial_\phi^2+1).
    \label{eq:rotor_flat_ring}
\end{equation}
The constant term ensures that the flux-free
pure-gauge state $\Phi=1$, represented by $\psi=u_1$,
has zero electric energy.

Although $u_1$ vanishes at both endpoints, a
normalizable $\Phi$ can be singular there.
For example, $\Phi\propto1/\sin\phi$ gives a
constant $\psi$ but has infinite radial energy
because $\mu|\partial_\phi\Phi|^2\propto\cot^2\phi$.

Consider a normalizable wavefunction $\Phi$
with finite radial energy $q_{\rm rot}[\Phi]$.
On any closed interval inside $(0,\pi)$, the
Haar weight $\mu$ is strictly positive and
bounded away from zero. Both $\Phi$ and its
derivative are therefore square integrable
on this interval, allowing us to use the
fundamental theorem of calculus.
Integrating from $\pi/2$ to $\phi$ and applying
the weighted Cauchy--Schwarz inequality gives
\begin{align}
    \|\Phi(\phi)-\Phi(\pi/2)\|_f^2
    &\leq\frac{4q_{\rm rot}[\Phi]}{N}
    \left|\int_{\pi/2}^{\phi}\frac{\dd v}{\mu(v)}\right|
    \nonumber\\
    &=\frac{2\pi q_{\rm rot}[\Phi]}{N}|\cot\phi|.
\end{align}
Taking the square root, multiplying by $u_1(\phi)$
and applying the triangle inequality gives
\begin{align}
    \|\psi(\phi)\|_f
    &\leq u_1(\phi)\|\Phi(\pi/2)\|_f
    \nonumber\\
    &\quad+\sqrt{\frac{4q_{\rm rot}[\Phi]}{N}
    \sin\phi\,|\cos\phi|}.
\end{align}
Both terms vanish as $\phi$ approaches either
endpoint. Finite radial energy thus implies the
Dirichlet conditions
\begin{equation}
    \psi(f,0)=\psi(f,\pi)=0
    \qquad\text{for all }f.
    \label{eq:dirichlet_ring}
\end{equation}
In sectors of nonzero total matter spin, the
singular potential in the reference Casimir further
determines how its regular eigenfunctions vanish
at the endpoints, as shown in
Appendix~\ref{app:radial_spectrum}.

\subsection{Boundary-twist transformation}
\label{app:bt_ring}

To identify the electric contribution of each link,
we concentrate the holonomy on the closing link.
The transformation to the boundary-twist (BT) gauge
is implemented by the unitary of Eq.~\eqref{eq:BT_ring},
\begin{equation}
    \Theta_{\rm BT}(\phi)=e^{i\phi\mathcal D},
    \qquad \mathcal D=\frac{2}{N}\sum_{n=1}^N nQ_n^3.
\end{equation}
Since $[Q_i^3,f_n]=-\delta_{in}T^3f_n$, the
fermion doublet at cell $n$ transforms as
\begin{equation}
    \Theta_{\rm BT}f_n\Theta_{\rm BT}^\dagger
    =e^{-in\theta T^3}f_n,\qquad \theta=2\phi/N.
\end{equation}
For $n<N$, the rotations at cells $n$ and $n+1$
cancel the link matrix $U(\phi)$ in the hopping
term. On the closing link, $f_{N+1}=f_1$ leaves
the full twist $e^{iN\theta T^3}=P(\phi)$, giving
\begin{equation}
    \Theta_{\rm BT}(f_N^\dagger U(\phi)f_1)
    \Theta_{\rm BT}^\dagger
    =f_N^\dagger P(\phi)f_1.
\end{equation}
The mass term is unchanged because all occupation
operators commute with $\mathcal D$.

The dependence of $\Theta_{\rm BT}$ on $\phi$ also
couples the radial derivative to the matter charges.
Since $\mathcal D$ is independent of $\phi$, the
product rule gives $\Theta_{\rm BT}\partial_\phi
\Theta_{\rm BT}^\dagger=\partial_\phi-i\mathcal D$.
Equation~\eqref{eq:rotor_flat_ring} therefore becomes
\begin{equation}
    H_{\rm rot}^{\rm BT}
    =-\frac N4\left[(\partial_\phi-i\mathcal D)^2+1\right].
\end{equation}

The longitudinal interaction is invariant because
$[\mathcal D,Q_a^3]=0$. Its constant kernel term
vanishes by Cartan neutrality, giving
Eq.~\eqref{eq:cartan}. For the transverse charges,
$[\mathcal D,Q_a^\pm]=\pm(2a/N)Q_a^\pm$ implies
\begin{equation}
    \Theta_{\rm BT}Q_a^+Q_b^-\Theta_{\rm BT}^\dagger
    =e^{i(a-b)\theta}Q_a^+Q_b^-.
\end{equation}
Combining this phase with the UT kernel in
Eq.~\eqref{eq:Kroot_ring} and writing
$r=(b-a)\bmod N$, we obtain
\begin{equation}
    K_{ab}^{\perp,{\rm BT}}
    =\frac{e^{i(a-b+r)\theta}}{4\sin^2\phi}
    \left(N-r+re^{-2i\phi}\right).
\end{equation}
For $b\geq a$, $r=b-a$ and the phase in the
prefactor is unity. For $b<a$, $r=N+b-a$ and
the phase is $e^{2i\phi}$. The two cases give
\begin{equation}
    K_{ab}^{\perp,{\rm BT}}
    =\frac{N-|a-b|+
    |a-b|e^{-2i\phi\operatorname{sgn}(b-a)}}
    {4\sin^2\phi}.
\end{equation}
Together with the transformed radial kinetic term
and the longitudinal interaction, this yields
Eq.~\eqref{eq:bt}. Since $\Theta_{\rm BT}(\phi)$ is
unitary at each $\phi$, it preserves both the inner
product and the Dirichlet conditions of
Eq.~\eqref{eq:dirichlet_ring}.

\section{Factorization and commutation of radial Casimirs}
\label{app:kernels}

In the boundary-twist (BT) gauge, both interaction
kernels depend on the number of links separating two
charges in the ordering $1,\ldots,N$. This allows us
to express the interactions in terms of the cumulative
charge $\bm S_i=\sum_{a=1}^i\bm Q_a$. We write
$\bm Q_{\rm tot}=\bm S_N$ and work throughout in the
Cartan-neutral sector, $Q_{\rm tot}^3=0$.

\subsection{Longitudinal contribution}

For $a<b$, the distance $b-a$ counts the links $i$
with $a\leq i<b$. We can therefore evaluate the
linear term in Eq.~\eqref{eq:cartan} by summing the
charges on either side of each link,
\begin{align}
    -\frac12\sum_{a,b}|a-b|Q_a^3Q_b^3
    &=-\sum_i S_i^3\sum_{b>i}Q_b^3
    \nonumber\\
    &=\sum_i(S_i^3)^2,
\end{align}
where $\sum_{b>i}Q_b^3=-S_i^3$ by neutrality.
For the quadratic term, the contributions proportional
to $a^2$ and $b^2$ vanish for the same reason.
With $\mathcal D=(2/N)\sum_a aQ_a^3$ as in
Appendix~\ref{app:bt_ring}, the remaining term is
\begin{align}
    \frac{1}{2N}\sum_{a,b}(a-b)^2Q_a^3Q_b^3
    &=-\frac1N\left(\sum_a aQ_a^3\right)^2
    \nonumber\\
    &=-\frac N4\mathcal D^2.
\end{align}
Each charge $Q_a^3$ enters $N-a+1$ cumulative
charges, so that
\begin{equation}
    \sum_i S_i^3=\sum_a(N-a+1)Q_a^3=-\frac N2\mathcal D.
\end{equation}
Thus, the longitudinal interaction measures the
deviations of $S_i^3$ from its spatial average,
\begin{equation}
    H_C^\parallel
    =\sum_i(S_i^3)^2-\frac N4\mathcal D^2
    =\sum_i(S_i^3+\mathcal D/2)^2.
\end{equation}
When we add the radial kinetic energy
$H_{\rm rot}^{\rm BT}$ of Appendix~\ref{app:bt_ring},
the terms in $\mathcal D^2$ cancel. Substituting
$\mathcal D=-(2/N)\sum_i S_i^3$ in the remaining
first-order term gives
\begin{align}
    H_{\rm rot}^{\rm BT}+H_C^\parallel
    &=-\frac N4(\partial_\phi^2+1)
    +\frac{iN}{2}\mathcal D\partial_\phi
    +\sum_i(S_i^3)^2
    \nonumber\\
    &=-\frac14\sum_i
    \left[(\partial_\phi+2iS_i^3)^2+1\right].
\end{align}

\subsection{Transverse contribution}

For $a<b$, the phase $e^{-2i\phi}$ in the transverse
kernel $F_{ab}(\phi)$ of Eq.~\eqref{eq:root} appears $b-a$ times. To identify the corresponding links, consider the rotation
$G_i(\phi)=e^{-2i\phi S_i^3}$ of cells $1,\ldots,i$.
Its action on $Q_a^\pm=Q_a^1\pm iQ_a^2$ is
\begin{equation}
    G_iQ_a^\pm G_i^\dagger
    =\begin{cases}
        e^{\mp2i\phi}Q_a^\pm,&a\leq i,\\
        Q_a^\pm,&a>i.
    \end{cases}
\end{equation}
For $a<b$, the product $Q_a^+Q_b^-$ acquires a
phase precisely when $a\leq i<b$, since only the
first charge is then rotated. For $b<a$ the phase
is conjugated, and for $a=b$ the phases cancel.
Hence
\begin{equation}
    \sum_i G_iQ_a^+Q_b^-G_i^\dagger
    =F_{ab}(\phi)Q_a^+Q_b^-.
\end{equation}
Summing over $a,b$ gives
\begin{align}
    4\sin^2\phi\,H_C^\perp
    &=\sum_iG_iQ_{\rm tot}^+Q_{\rm tot}^-G_i^\dagger
    \nonumber\\
    &=\sum_iG_i\bm Q_{\rm tot}^2G_i^\dagger.
\end{align}
The last equality follows from
$Q_{\rm tot}^+Q_{\rm tot}^-=\bm Q_{\rm tot}^2
-(Q_{\rm tot}^3)^2+Q_{\rm tot}^3$ since each
$G_i$ preserves Cartan neutrality.

The same rotation shifts the radial derivative
according to $G_i\partial_\phi G_i^\dagger
=\partial_\phi+2iS_i^3$. Since $G_N=I$ on the
neutral sector, combining the two contributions
gives the factorization of Eq.~\eqref{eq:sumC},
\begin{align}
    \He^{\rm BT}&=\sum_i\mathcal C_i,
    \qquad \mathcal C_i=G_i\mathcal C_NG_i^\dagger,
    \nonumber\\
    4\mathcal C_N&=-\partial_\phi^2-1
    +\frac{\bm Q_{\rm tot}^2}{\sin^2\phi}.
\end{align}
The rotation $G_i^\dagger$ moves the holonomy insertion
from the closing link to link $i$. Related radial
operators arise in the periodic reduction of
Ref.~\cite{Reshetikhin2023}.

\subsection{Identification and commutation of the link Casimirs}
\label{app:comm}
It remains to show that each $\mathcal C_i$
represents the original link Casimir $\bm L_i^2$
in the gauge-fixed theory.

Let $\Phi$ denote the BT wavefunction before absorbing
the Haar weight. As in Eq.~\eqref{eq:restricted_electric_field},
$\mathcal E_i^a\Phi$ is obtained by applying $L_i^a$
before evaluating the wavefunction in this gauge.
Since only $U_N=P(\phi)$ differs from the identity,
summing Gauss's law from cell $1$ to cell $i$ gives
\begin{align}
    \mathcal E_i^3\Phi
    &=(\mathcal E_N^3+S_i^3)\Phi,
    \nonumber\\
    \mathcal E_i^\pm\Phi
    &=(e^{\pm2i\phi}\mathcal E_N^\pm+S_i^\pm)\Phi,
\end{align}
where $S_i^\pm=S_i^1\pm iS_i^2$. Setting $i=N$
fixes the transverse fields for $0<\phi<\pi$.
For the longitudinal field, an infinitesimal left
rotation of the closing link shifts the holonomy
according to $e^{i\epsilon T^3}P(\phi)=P(\phi+\epsilon/2)$.
We thus obtain
\begin{equation}
    \mathcal E_N^\pm\Phi
    =\frac{Q_{\rm tot}^\pm\Phi}{1-e^{\pm2i\phi}},
    \qquad
    \mathcal E_N^3\Phi=-\frac i2\partial_\phi\Phi.
\end{equation}
To express the field on link $i$ in terms of the
same rotation as in the factorization, we use
\begin{equation}
    G_iQ_{\rm tot}^\pm G_i^\dagger
    =Q_{\rm tot}^\pm+(e^{\mp2i\phi}-1)S_i^\pm.
\end{equation}
Substituting the closing-link fields into Gauss's
law then gives
\begin{align}
    \mathcal E_i^3\Phi
    &=-\frac i2 G_i\partial_\phi(G_i^\dagger\Phi),
    \nonumber\\
    \mathcal E_i^\pm\Phi
    &=\frac{e^{\pm2i\phi}}{1-e^{\pm2i\phi}}\,
    G_iQ_{\rm tot}^\pm G_i^\dagger\Phi.
\end{align}

Let $\Phi_i=G_i^\dagger\Phi$. Since $G_i$ is
unitary, the rotations leave the field norms unchanged. As in Appendix~\ref{app:inversion_ring},
the transverse contribution is the average of
$\|\mathcal E_i^+\Phi\|_f^2$ and $\|\mathcal E_i^-\Phi\|_f^2$.
Using $Q_{\rm tot}^3\Phi_i=0$ and
$|1-e^{\pm2i\phi}|^2=4\sin^2\phi$, we obtain
the quadratic form of $\bm L_i^2$,
\begin{align}
    q_i[\Phi]
    &=\int_0^\pi\dd\mu(\phi)
    \sum_{a=1}^3\|\mathcal E_i^a\Phi\|_f^2
    \nonumber\\
    &=\frac14\int_0^\pi\dd\mu(\phi)
    \left[
    \|\partial_\phi\Phi_i\|_f^2
    +\frac{\langle\Phi_i|\bm Q_{\rm tot}^2|\Phi_i\rangle_f}
    {\sin^2\phi}
    \right]
    \nonumber\\
    &=q_N[G_i^\dagger\Phi].
\end{align}
The last equality follows because $G_N$ acts as
the identity on the neutral state $\Phi_i$.

In the flat measure, $\psi=u_1\Phi$ and
$u_1\Phi_i=G_i^\dagger\psi$. Applying the radial
transformation of Appendix~\ref{app:radial_ring}
to the closing-link form gives, for smooth physical
states,
\begin{equation}
    q_i[\Phi]
    =\langle\psi|G_i\mathcal C_NG_i^\dagger|\psi\rangle
    =\langle\psi|\mathcal C_i|\psi\rangle.
\end{equation}
Since $\mathcal C_i$ and the reduction of
$\bm L_i^2$ have the same expectation value
in every physical state of finite electric
energy, they represent the same operator.
The original Casimirs on distinct links commute
and preserve the physical Hilbert space.
The original Casimirs on distinct links commute
and preserve the physical Hilbert space. Since
the same unitary transformation relates them
to the radial operators $\mathcal C_i$, we obtain
\begin{equation}
    [\mathcal C_i,\mathcal C_k]=0.
\end{equation}

\section{Electric spectrum and local selection rules}
\label{app:radial_spectrum}

\subsection{Reference radial spectrum}

In the Cartan-neutral matter basis $\ket{L,0,\beta}$,
where $L$ is the total matter spin and $\beta$
distinguishes states with the same total spin and magnetic projection, the eigenvalue equation
for $\mathcal C_N$ reduces to
\begin{equation}
    \left[-\partial_\phi^2+
    \frac{L(L+1)}{\sin^2\phi}\right]u
    =(4\lambda+1)u,
    \label{eq:radial_scalar}
\end{equation}
where $\lambda$ is the electric eigenvalue.
Near $\phi=0$, seeking a solution of the form
$u\sim\phi^\alpha$ gives
$\alpha(\alpha-1)=L(L+1)$, and hence
$\alpha=L+1$ or $\alpha=-L$.
The latter solution is not square integrable for
$L\geq1$ and violates the Dirichlet boundary
condition for $L=0$. The same analysis at
$\phi=\pi$ gives the regular behavior
$u\sim(\pi-\phi)^{L+1}$.

To account for the behavior at both endpoints,
we introduce $z=\cos\phi$ and write
\begin{equation}
    u(\phi)=\sin^a\phi\,y(z),
    \qquad a=L+1.
    \label{eq:gegen_substitution}
\end{equation}
Substituting into Eq.~\eqref{eq:radial_scalar}
and using $a(a-1)=L(L+1)$, the singular terms
cancel, leaving
\begin{equation}
    (1-z^2)y''-(2a+1)zy'
    +(4\lambda+1-a^2)y=0,
    \label{eq:gegen_differential}
\end{equation}
where primes denote derivatives with respect
to $z$. This is the Gegenbauer differential
equation, whose solutions regular at both
endpoints are the polynomials $C_k^{(a)}(z)$
for nonnegative integers $k$ satisfying
$4\lambda+1-a^2=k(k+2a)$
~\cite{AbramowitzStegun1964}.
Consequently,
\begin{equation}
    4\lambda+1=(k+L+1)^2.
\end{equation}
Introducing the electric representation $j$
through $2j=k+L$, we recover the SU(2) Casimir
spectrum $\lambda=j(j+1)$. Since $k\geq0$,
the allowed matter spins satisfy $0\leq L\leq2j$.

Under the change of variables in
Eq.~\eqref{eq:gegen_substitution}, the radial
norm becomes
\begin{equation}
    \int_0^\pi\dd\phi\,|u(\phi)|^2
    =\int_{-1}^1\dd z\,
    (1-z^2)^{a-1/2}|y(z)|^2.
\end{equation}
The weight on the right-hand side is precisely
the orthogonality weight of the Gegenbauer
polynomials, whose squared norms are
~\cite{AbramowitzStegun1964}
\begin{equation}
    h_k^{(a)}
    =\frac{\pi 2^{1-2a}\Gamma(k+2a)}
    {k!(k+a)\Gamma(a)^2}.
\end{equation}
The normalization constant in Eq.~\eqref{eq:gegen}
is therefore
$\mathcal N_{j,L}=[h_{2j-L}^{(L+1)}]^{-1/2}$.
Since the transformation preserves the norm,
the completeness of the Gegenbauer polynomials
implies that of the radial eigenfunctions in
each matter spin sector.

For $L=0$, using
$C_k^{(1)}(\cos\phi)=\sin[(k+1)\phi]/\sin\phi$
and $h_k^{(1)}=\pi/2$, we recover the normalized
sine functions
\begin{equation}
    u_{j,0}(\phi)=\sqrt{\frac{2}{\pi}}
    \sin[(2j+1)\phi].
\end{equation}

\subsection{Matrix reduction and differential identity}
\label{app:local_rules_identity}

\subsubsection{Matrix representation of the total color Casimir}

For a singly occupied cell $i$, we separate its
local charge $\bm Q_i$ from the charge of the
remaining cells,
$\bm Q_{\bar i}=\sum_{k\neq i}\bm Q_k$.
Since their components commute, the total
matter color Casimir can be expanded as
\begin{align}
    \bm Q_{\rm tot}^2
    &=\bm Q_i^2+\bm Q_{\bar i}^2
    +2Q_i^3Q_{\bar i}^3
    \nonumber\\
    &\quad+Q_i^+Q_{\bar i}^-+Q_i^-Q_{\bar i}^+.
    \label{eq:local_casimir_expansion}
\end{align}
For a given copy of the spin-$\tau$ representation of the remaining cells, we work in the
Cartan-neutral basis of
Eq.~\eqref{eq:local_color_basis},
\begin{align}
    \ket{+}_\tau&=\ket{r}_i\otimes\ket{\tau,-1/2},
    \nonumber\\
    \ket{-}_\tau&=\ket{g}_i\otimes\ket{\tau,+1/2}.
\end{align}

Since the local charge carries spin $1/2$
and the two Cartan charges are opposite,
the first three terms in
Eq.~\eqref{eq:local_casimir_expansion}
give the same diagonal element in both states,
\begin{equation}
    \frac34+\tau(\tau+1)-\frac12=a_\tau^2,
    \qquad a_\tau=\tau+\frac12.
\end{equation}
The remaining terms exchange the two basis
states. Indeed, the local spin-$1/2$ ladder
operators have unit transition amplitude,
while the transition between the projections
$m=\pm1/2$ of the remaining cells has amplitude
$\sqrt{\tau(\tau+1)+1/4}=a_\tau$.
Thus,
\begin{align}
    Q_i^-Q_{\bar i}^+\ket{+}_\tau
    &=a_\tau\ket{-}_\tau,
    \nonumber\\
    Q_i^+Q_{\bar i}^-\ket{-}_\tau
    &=a_\tau\ket{+}_\tau.
\end{align}
Combining the diagonal and off-diagonal
contributions, we recover
\begin{equation}
    \bm Q_{\rm tot}^2=a_\tau^2I+a_\tau\sigma_x,
\end{equation}
as stated in Eq.~\eqref{eq:local_color_casimir}.
Here $I$ and the Pauli matrices act on the
two-dimensional subspace defined above.

\subsubsection{Derivation of the differential identity}

In this basis, the two neighboring Casimirs
take the form
\begin{align}
    4C_L
    &=-\partial_\phi^2 I
    +\frac{a_\tau^2I+a_\tau\sigma_x}{\sin^2\phi}
    -I,
    \nonumber\\
    C_R&=UC_LU^\dagger,
    \qquad U=e^{-i\phi\sigma_z}.
\end{align}
Since the rotation $U$ depends explicitly on
$\phi$, it transforms both the radial derivative
and the transverse matrix according to
\begin{align}
    U\partial_\phi U^\dagger
    &=\partial_\phi+i\sigma_z,
    \nonumber\\
    U\sigma_xU^\dagger
    &=\cos(2\phi)\sigma_x+\sin(2\phi)\sigma_y.
\end{align}
Subtracting the two Casimirs and using
$\cos(2\phi)-1=-2\sin^2\phi$ and
$\sin(2\phi)=2\sin\phi\cos\phi$, we obtain
\begin{align}
    C_R&=C_L+\frac14I+\frac12\mathcal B,
    \nonumber\\
    \mathcal B&=-i\sigma_z\partial_\phi+V(\phi),
    \nonumber\\
    V(\phi)&=-a_\tau\sigma_x
    +a_\tau\cot\phi\,\sigma_y.
\end{align}

When squaring $\mathcal B$, the derivative
acts on both $V$ and the wavefunction.
The terms involving the first derivative of
the wavefunction cancel because
$\{\sigma_z,V\}=0$, leaving
\begin{equation}
    \mathcal B^2
    =-\partial_\phi^2 I+V^2
    -i\sigma_z(\partial_\phi V).
\end{equation}
Using $\{\sigma_x,\sigma_y\}=0$ and
$\sigma_z\sigma_y=-i\sigma_x$, we find
\begin{align}
    V^2&=\frac{a_\tau^2}{\sin^2\phi}I,
    \nonumber\\
    -i\sigma_z(\partial_\phi V)
    &=\frac{a_\tau}{\sin^2\phi}\sigma_x.
\end{align}
Combining these contributions and comparing
with the expression for $C_L$
gives
\begin{equation}
    \mathcal B^2
    =-\partial_\phi^2 I
    +\frac{a_\tau^2I+a_\tau\sigma_x}{\sin^2\phi}
    =4C_L+I,
\end{equation}
which establishes Eq.~\eqref{eq:B2}.

\section{Construction and completeness of the electric basis}
\label{app:joint_eigenstates}

We first verify that the trace functions of
Eq.~\eqref{eq:exactMPS} satisfy the radial
eigenvalue equations for every link and then
establish their orthonormality and completeness.

\subsection{Moving the holonomy to an arbitrary link}

Since $\mathcal C_i=G_i\mathcal C_NG_i^\dagger$,
it suffices to evaluate the action of
$\mathcal C_N$ on the transformed state.
The rotation $G_i^\dagger$ acts diagonally in
the fermionic basis,
\begin{align}
    &\langle f,\phi|G_i^\dagger|\bm n;\bm j\rangle
    \nonumber\\
    &\qquad=e^{2i\phi\sum_{k=1}^i q_{f_k}}
    \Psi_{\bm n,\bm j}(f,\phi).
    \label{eq:transformed_amplitude}
\end{align}
For every nonzero matrix element of $A_k^{f_k}$,
the magnetic selection rule
$m_k=m_{k-1}+q_{f_k}$ relates the phases supplied
by the diagonal holonomy on neighboring links.
Consequently,
\begin{equation}
    e^{2i\phi q_{f_k}}D^{(j_{k-1})}(P)A_k^{f_k}
    =A_k^{f_k}D^{(j_k)}(P).
    \label{eq:local_holonomy_identity}
\end{equation}
Successive application of this identity moves
the holonomy through the first $i$ matrices
(Fig.~\ref{fig:holonomy_move}). By cyclicity
of the trace, we obtain
\begin{equation}
    \langle f,\phi|G_i^\dagger|\bm n;\bm j\rangle
    =u_1(\phi)\Tr[D_iM_i^f],
    \label{eq:cuttrace}
\end{equation}
where $D_i=D^{(j_i)}(P)$ and
\begin{equation}
    M_i^f=A_{i+1}^{f_{i+1}}\cdots A_N^{f_N}
    A_1^{f_1}\cdots A_i^{f_i}.
\end{equation}
The matrix $M_i^f$ has dimension $2j_i+1$
and is independent of $\phi$. The cyclic
reordering affects only the magnetic contraction,
leaving the ordering of the fermionic creation
operators unchanged.

\subsection{Radial derivatives and matter color}

Let $J^a$ denote the generators in representation
$j_i$, so that $\sum_a(J^a)^2=j_i(j_i+1)I$
and $D_i=e^{2i\phi J^3}$.
Using $u_1'=u_1\cot\phi$, $u_1''=-u_1$
and $D_i'=2iJ^3D_i$, the radial contribution
to $4\mathcal C_N$ becomes
\begin{align}
    &(-\partial_\phi^2-1)u_1\Tr[D_iM_i^f]
    \nonumber\\
    &\quad=4u_1\Tr\left[
    \big((J^3)^2-i\cot\phi J^3\big)D_iM_i^f
    \right].
    \label{eq:radial_contribution_final}
\end{align}

The remaining contribution involves the total
matter color Casimir $\bm Q_{\rm tot}^2$, which
acts on the fermionic indices. To express its
action in terms of the magnetic indices, recall
that $M_i^f$ describes successive angular-momentum
couplings with initial and final spin $j_i$.
The corresponding coupled states
\begin{equation}
    \ket{\Xi_{m'}}
    =\sum_{m,f}[M_i^f]_{mm'}
    \ket{j_i,m}\otimes\ket f
    \label{eq:global_coupled_state}
\end{equation}
therefore transform in representation $j_i$.
Projecting the action of the combined generator
$J^a\otimes I+I\otimes Q_{\rm tot}^a$ onto
$\ket{j_i,m}\otimes\ket f$ gives
\begin{equation}
    \sum_{f'}\langle f|Q_{\rm tot}^a|f'\rangle
    M_i^{f'}=[M_i^f,J^a].
    \label{eq:total_charge_contraction}
\end{equation}
The contributions from the internal magnetic
indices thus cancel, leaving a commutator in
the representation $j_i$.

Applying Eq.~\eqref{eq:total_charge_contraction}
twice and transferring both commutators to the
holonomy by cyclicity of the trace yields
\begin{align}
    &\langle f,\phi|\bm Q_{\rm tot}^2
    G_i^\dagger|\bm n;\bm j\rangle
    \nonumber\\
    &\quad=u_1\Tr\left[
    \sum_a[J^a,[J^a,D_i]]M_i^f
    \right].
    \label{eq:color_double_commutator}
\end{align}
The intermediate sums include all color
configurations compatible with the occupations,
since individual color generators need not
preserve Cartan neutrality.

\subsection{Evaluation of the holonomy commutator}
\label{app:holonomy_identity}

Introducing the ladder operators
$J^\pm=J^1\pm iJ^2$ and writing
$J_\perp^2=j_i(j_i+1)I-(J^3)^2$, we have
\begin{align}
    \sum_a[J^a,[J^a,D_i]]
    &=2J_\perp^2D_i
    \nonumber\\
    &\quad-J^+D_iJ^--J^-D_iJ^+,
\end{align}
where we used $[J^3,D_i]=0$.
Since $J^\pm$ changes the magnetic projection
by one unit, commuting it through the holonomy
gives $J^\pm D_i=e^{\mp2i\phi}D_iJ^\pm$.
Together with $J^\pm J^\mp=J_\perp^2\pm J^3$,
this yields
\begin{equation}
    J^\pm D_iJ^\mp
    =e^{\mp2i\phi}(J_\perp^2\pm J^3)D_i.
\end{equation}
Combining the two contributions, we obtain
\begin{align}
    &\sum_a[J^a,[J^a,D_i]]
    \nonumber\\
    &\quad=4\sin^2\phi
    \left[J_\perp^2+i\cot\phi J^3\right]D_i.
    \label{eq:holonomy_double_commutator}
\end{align}

Substituting this expression into
Eq.~\eqref{eq:color_double_commutator} and
dividing by $\sin^2\phi$, the terms involving
$J^3$ and $(J^3)^2$ cancel those in
Eq.~\eqref{eq:radial_contribution_final}.
The remaining contribution gives
\begin{equation}
    \mathcal C_NG_i^\dagger\ket{\bm n;\bm j}
    =j_i(j_i+1)G_i^\dagger\ket{\bm n;\bm j}.
\end{equation}
The trace function satisfies the Dirichlet
boundary conditions through the factor
$u_1(\phi)$. At both endpoints, $P(\phi)=\pm I$, so the
holonomy commutes with all SU(2) generators
and its double commutator vanishes.
Multiplying by $G_i$, we finally obtain
\begin{equation}
    \mathcal C_i\ket{\bm n;\bm j}
    =j_i(j_i+1)\ket{\bm n;\bm j}
\end{equation}
for every link, establishing the joint
eigenvalue equations directly in the
gauge-fixed representation.

\subsection{Normalization and completeness}
\label{app:cg}

The local matrices $A_i^{f_i}$ defined in
Eq.~\eqref{eq:CG} couple the incoming electric
spin $j_{i-1}$ to the matter spin $s_i$.
For $s_i=0$, they reduce to the identity.
For $s_i=1/2$, the nonvanishing Clebsch--Gordan
coefficients in our phase convention are
\begin{align}
    C_{jm,\half,\pm\half}^{j+\half,m\pm\half}
    &=\sqrt{\frac{j\pm m+1}{2j+1}},
    \\
    C_{jm,\half,\pm\half}^{j-\half,m\pm\half}
    &=\mp\sqrt{\frac{j\mp m}{2j+1}}.
\end{align}
Forbidden magnetic projections give zero.
The orthonormality of the coupled states
implies the local condition
\begin{equation}
    \sum_{f_i}(A_i^{f_i})^\dagger A_i^{f_i}
    =I_{2j_i+1},
    \label{eq:local_cg_normalization}
\end{equation}
where the contraction over the incoming
magnetic index and the local fermionic state
leaves the identity in the outgoing
representation.

\subsubsection{Normalization of the electric eigenfunctions}
For a fixed occupation configuration and closed
electric path, let $M^f=A_1^{f_1}\cdots A_N^{f_N}$.
In the product $(M^f)^\dagger M^f$, summing
over $f_1$ replaces
$(A_1^{f_1})^\dagger A_1^{f_1}$ by $I_{2j_1+1}$.
Repeating this contraction for the remaining
cells gives
\begin{equation}
    \sum_f(M^f)^\dagger M^f=I_{2j_0+1}.
    \label{eq:global_cg_normalization}
\end{equation}

To determine the norm after closing the magnetic
contraction with the holonomy, we must also
evaluate the radial integral. Defining
$F_f(P)=\Tr[D^{(j_0)}(P)M^f]$, we have
\begin{align}
    &\langle\bm n;\bm j|\bm n;\bm j\rangle
    \nonumber\\
    &\qquad=\int_0^\pi\dd\mu(\phi)
    \sum_f|F_f(P(\phi))|^2.
    \label{eq:radial_electric_norm}
\end{align}

To exploit the orthogonality of the SU(2)
representation matrices, we temporarily allow
$P$ to be an arbitrary SU(2) matrix. Denoting
by $R(g)$ the simultaneous matter rotation
associated with $g\in\SU$, the finite form
of Eq.~\eqref{eq:total_charge_contraction}
and cyclicity of the trace give
\begin{equation}
    F_f(gPg^\dagger)
    =\sum_{f'}[R(g)]_{ff'}F_{f'}(P).
\end{equation}
Since $R(g)$ is unitary, $\sum_f|F_f(P)|^2$
is invariant under $P\to gPg^\dagger$ and
therefore depends only on the eigenvalues
of $P$. The radial integral in
Eq.~\eqref{eq:radial_electric_norm} therefore
equals the normalized SU(2) Haar integral.

Expanding the trace in magnetic indices and
using the orthogonality relation
\begin{align}
    &\int\dd P\,[D^{(j)}(P)]_{mn}^*
    [D^{(j')}(P)]_{m'n'}
    \nonumber\\
    &\qquad=\frac{\delta_{jj'}\delta_{mm'}
    \delta_{nn'}}{2j+1},
    \label{eq:haar_matrix_orthogonality}
\end{align}
we obtain
\begin{equation}
    \int\dd P\,|F_f(P)|^2
    =\frac{\Tr[(M^f)^\dagger M^f]}{2j_0+1}.
\end{equation}
Summing over $f$ and using
Eq.~\eqref{eq:global_cg_normalization},
the dimension factor from the Haar integral
cancels against the trace of $I_{2j_0+1}$.
The electric eigenfunctions of
Eq.~\eqref{eq:exactMPS} thus have unit norm
without any additional normalization factor.

\subsubsection{Orthogonality and completeness}

States with different occupation configurations
are orthogonal since they differ in the eigenvalue
of at least one local occupation operator.
At fixed occupations, distinct electric paths
differ in the eigenvalue of at least one
Hermitian Casimir $\mathcal C_i$ and are
therefore also orthogonal. Together with the
norm calculation, this establishes
Eq.~\eqref{eq:electric_orthonormality}.

\begin{figure}[tbp]
\centering
\begin{tikzpicture}[x=1cm,y=1cm,font=\small,>=stealth]
\definecolor{ccBlue}{HTML}{285C91}
\definecolor{ccOrange}{HTML}{B45D20}
\tikzset{
  ccElectric/.style={circle,draw=ccBlue,fill=ccBlue!9,text=ccBlue,
    line width=.7pt,minimum size=7.4mm,inner sep=1pt},
  ccMatter/.style={circle,draw=ccOrange,fill=ccOrange!9,text=ccOrange,
    line width=.7pt,minimum size=7.0mm,inner sep=1pt},
  ccEflow/.style={draw=ccBlue,line width=.85pt,->},
  ccMflow/.style={draw=ccOrange,line width=.85pt,->},
  ccvertex/.style={circle,fill=black!75,inner sep=0pt,minimum size=2.1pt},
  ccPanel/.style={font=\small\sffamily,anchor=west,inner sep=0pt},
  ccRule/.style={draw=black!25,line width=.4pt}
}
\node[ccPanel] at (0,0) {\textbf{(a)} Successive electric coupling};
\node[ccElectric] (a0) at (.42,-1.62) {$j_0$};
\node[ccElectric] (a1) at (2.12,-1.62) {$j_1$};
\node[ccElectric] (a2) at (3.82,-1.62) {$j_2$};
\node[inner sep=1pt] (adots) at (4.85,-1.62) {$\cdots$};
\node[ccElectric] (ap) at (5.88,-1.62) {$j_{N-1}$};
\node[ccElectric] (aN) at (7.72,-1.62) {$j_N$};

\node[ccMatter] (sone) at (1.27,-.63) {$s_1$};
\node[ccMatter] (stwo) at (2.97,-.63) {$s_2$};
\node[ccvertex] (vone) at (1.27,-1.62) {};
\node[ccvertex] (vtwo) at (2.97,-1.62) {};

\path (ap.east) -- (aN.west) coordinate[midway] (lastmid);
\node[ccvertex] (vlast) at (lastmid) {};
\coordinate (matterheight) at (0,-.63);
\node[ccMatter] (slast) at (lastmid |- matterheight) {$s_N$};

\draw[ccEflow] (a0.east)--(vone.west);
\draw[ccMflow] (sone.south)--(vone.north);
\draw[ccEflow] (vone.east)--(a1.west);
\draw[ccEflow] (a1.east)--(vtwo.west);
\draw[ccMflow] (stwo.south)--(vtwo.north);
\draw[ccEflow] (vtwo.east)--(a2.west);

\draw[ccBlue,line width=.65pt,densely dotted]
  (a2.east)--(adots.west);
\draw[ccBlue,line width=.65pt,densely dotted]
  (adots.east)--(ap.west);

\draw[ccEflow] (ap.east)--(vlast.west);
\draw[ccMflow] (slast.south)--(vlast.north);
\draw[ccEflow] (vlast.east)--(aN.west);
\node[font=\small] at (4.07,-2.26)
  {$j_{i-1}\otimes s_i\ \longrightarrow\ j_i$};
\draw[ccBlue,densely dashed,line width=.7pt,rounded corners=3pt]
  (a0.south)--(.42,-2.83)--(7.72,-2.83)--(aN.south);
\node[fill=white,inner sep=3pt,text=ccBlue] at (4.07,-2.83)
  {$j_N=j_0$};
\node at (4.07,-3.34) {Closed paths: $d_{\rm path}(\bm n,j_0)$};
\draw[ccRule] (0,-3.74)--(8.14,-3.74);
\node[ccPanel] at (0,-4.08) {\textbf{(b)} Total matter color first};
\node[ccMatter] (b1) at (1.80,-4.86) {$s_1$};
\node[ccMatter] (b2) at (3.60,-4.86) {$s_2$};
\node[inner sep=2pt,text=ccOrange] (bdots) at (5.50,-4.86) {$\cdots$};
\node[ccMatter] (bN) at (7.10,-4.86) {$s_N$};

\node[ccvertex] (w1) at (2.70,-5.67) {};
\node[ccvertex] (w2) at (2.70,-6.20) {};
\coordinate (omittedend) at (2.70,-6.69);
\node[ccvertex] (w3) at (2.70,-7.11) {};

\draw[ccMflow] (b1)--(w1);
\draw[ccMflow] (b2)--(w1);
\draw[ccMflow] (w1)--node[midway,left,font=\scriptsize,
  text=ccOrange] {$\ell_2$} (w2);
\path (w2.center)--(omittedend)
  coordinate[midway] (omittedmid);

\draw[ccOrange,densely dotted,line width=.85pt]
  (w2.south)--(omittedend);

\draw[ccOrange,densely dotted,line width=.85pt]
  (bdots.south)--(5.50,-5.86)--(omittedmid);

\draw[ccMflow] (omittedend)--node[midway,left,font=\scriptsize,
  text=ccOrange] {$\ell_{N-1}$} (w3.north);
\draw[ccMflow] (bN.south)--(7.10,-6.65)--(w3);

\node[anchor=west,font=\scriptsize,text=ccOrange,inner sep=1pt]
  at ([xshift=2mm]w1.center) {$s_1\otimes s_2$};
\node[anchor=west,font=\scriptsize,text=ccOrange,inner sep=1pt]
  at ([xshift=2mm,yshift=-1.5mm]w3.center)
  {$\ell_{N-1}\otimes s_N$};

\node[ccMatter] (L) at (2.70,-7.83) {$L$};
\draw[ccMflow] (w3)--(L);

\node[ccElectric] (b0) at (.60,-7.83) {$j_0$};
\node[ccvertex] (v) at (1.65,-8.67) {};
\draw[ccEflow] (b0)--(v);
\draw[ccMflow] (L)--(v);
\node[ccElectric] (bout) at (1.65,-9.51) {$j_N$};
\draw[ccEflow] (v)--(bout);

\node[anchor=west] at (2,-8.67) {$j_0\otimes L\to j_N$};
\node[anchor=west,text=ccBlue] at (2.32,-9.51) {$j_N=j_0$};
\node[anchor=west,text=ccOrange] at (4.60,-9.51) {$L\leq 2j_0$};
\node at (4.07,-10.18) {Allowed matter states: $\sum_{L=0}^{2j_0}d_{\bm n}(L)$};
\draw[ccRule] (0,-10.64)--(8.14,-10.64);
\node at (4.07,-11.08) {$\displaystyle d_{\rm path}(\bm n,j_0)=d_{\rm rad}(\bm n,j_0)$};
\end{tikzpicture}
\caption{Two orders of coupling the same angular momenta.
(a) Each intermediate electric spin $j_i$ is obtained by coupling
$j_{i-1}$ to the local matter spin $s_i$. The admissible paths close
with $j_N=j_0$.
(b) The matter spins are first coupled to total color $L$, with $\ell_k$ denoting the spin obtained after coupling the first
$k$ matter spins. The sequence $\beta=(\ell_2,\ldots,\ell_{N-1})$
labels the independent ways to obtain $L$. The dotted branch and vertical segment summarize the omitted
successive matter couplings between $\ell_2$ and $\ell_{N-1}$.
Coupling $L$ to
$j_0$ can reproduce $j_N=j_0$ once for each copy of an integer $L$
with $0\leq L\leq 2j_0$. Both orders therefore give the same
multiplicity, equal to the degeneracy of the reference radial Casimir.}
\label{fig:completeness_coupling}
\end{figure}
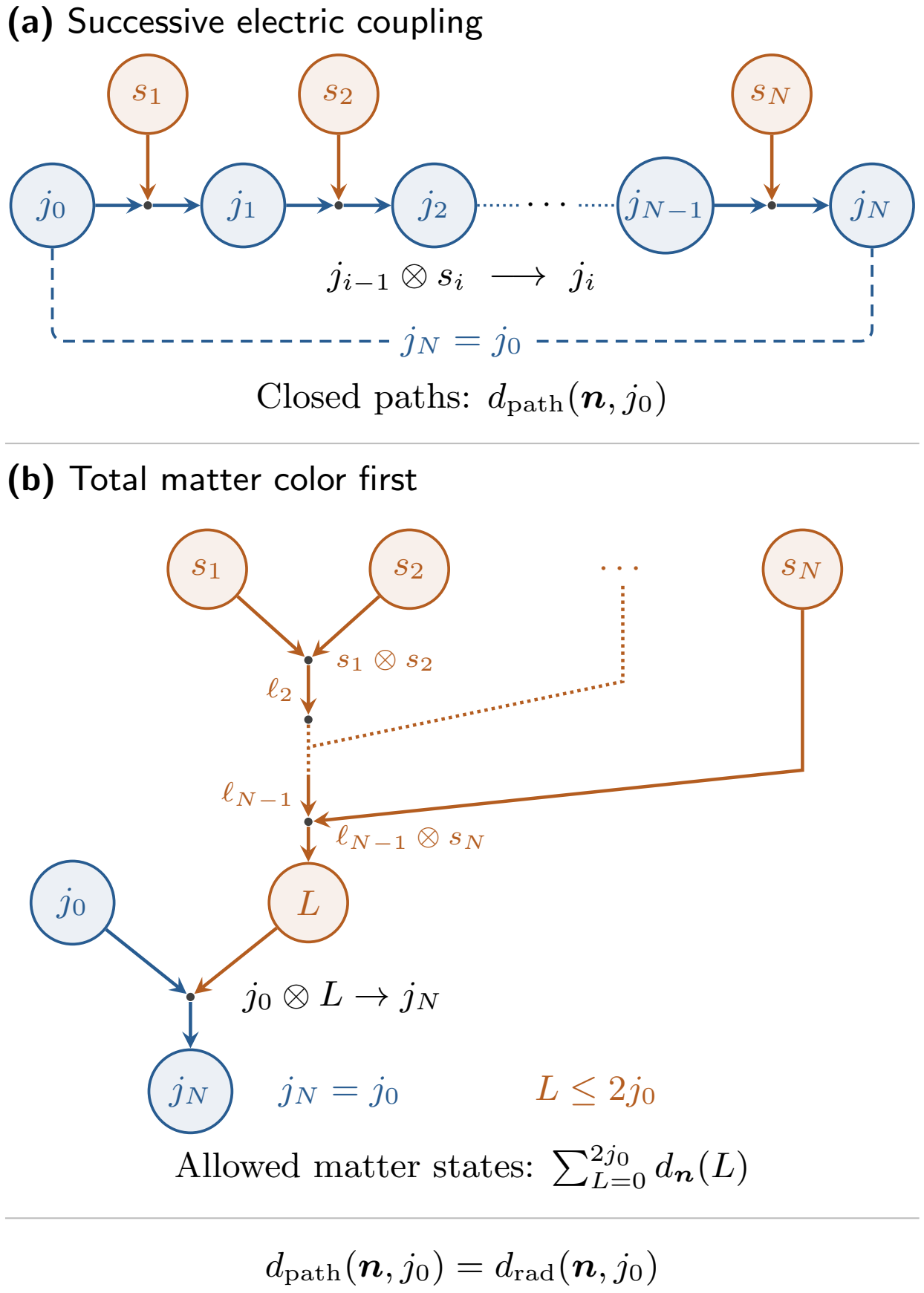

To establish completeness, fix the occupations
$\bm n$ and the boundary representation $j_0$.
According to Appendix~\ref{app:radial_spectrum},
the reference eigenspace contains one radial
function for each copy of an integer matter
spin $L\leq2j_0$, since Cartan neutrality selects
the magnetic projection zero. Denoting the
multiplicity of spin $L$ by $d_{\bm n}(L)$,
its dimension is therefore
\begin{equation}
    d_{\rm rad}(\bm n,j_0)
    =\sum_{L=0}^{2j_0}d_{\bm n}(L).
\end{equation}

The number of closed electric paths equals
the multiplicity of the final spin $j_0$ in
the successive coupling of the initial spin
$j_0$ to all local matter spins. Since each allowed outgoing spin appears
only once in the coupling of the incoming
electric spin to the local matter spin,
each path contributes once. We can alternatively
couple the matter spins first and then couple
their total spin $L$ to $j_0$, as illustrated
in Fig.~\ref{fig:completeness_coupling}.
The decomposition of $j_0\otimes L$ contains
$j_0$ exactly once whenever $L$ is integer
and $L\leq2j_0$. Consequently, the number
of closed paths satisfies
\begin{align}
    d_{\rm path}(\bm n,j_0)
    &=\sum_{L=0}^{2j_0}d_{\bm n}(L)
    \nonumber\\
    &=d_{\rm rad}(\bm n,j_0).
    \label{eq:closed_path_multiplicity}
\end{align}
The orthonormal path states thus span each
reference eigenspace. Completeness of the
radial eigenfunctions then establishes
completeness of the electric basis.

The electric eigenfunctions are obtained from
smooth functions of the original link matrices
and satisfy the physical boundary conditions.
Since they form a complete simultaneous
eigenbasis, the projectors onto the eigenspaces
of different link Casimirs also commute.
This complements the direct calculation of
Appendix~\ref{app:comm}.

\section{Hilbert-space dimensions}\label{app:count}
\subsection{Exact counting}
Expanding the transfer-matrix trace in Eq.~\eqref{eq:count} gives
\begin{align}
 \Tr[T(z)^N]&=\sum_{k_0,\ldots,k_{N-1}}\prod_{i=1}^N T_{k_{i-1}k_i}(z)\nonumber\\
 &=\sum_{\bm n,\bm k}^{\rm adm}z^{\sum_i n_i},\label{eq:count_path_sum}
\end{align}
where $k_N=k_0$. This counts closed paths with \(0\leq k_i\leq2J\), where horizontal steps correspond to empty or doubly occupied cells ~\cite{PolychronakosMotzkin,GanMotzkin}. The adjacency matrix has eigenvalue equation $v_{k-1}+v_{k+1}=\lambda v_k$ with $v_{-1}=v_{2J+1}=0$. Substituting $v_k\propto\sin[(k+1)\theta]$ gives $\lambda=2\cos\theta$ and $\theta=q\pi/(2J+2)$, reproducing Eq.~\eqref{eq:count_eigenvalues}. The transfer matrix is a linear combination of this adjacency matrix and the identity, so
\begin{equation}
 \Tr[T(z)^N]=\sum_q(1+\lambda_q z+z^2)^N.\label{eq:count_spectral}
\end{equation}
If $a,b,c$ count empty, singly and doubly occupied cells, the multinomial term is $N!\lambda_q^b z^{b+2c}/(a!b!c!)$. At fixed $F=b+2c$, eliminating $a=N-F+c$ and $b=F-2c$ yields
\begin{equation}
 d_{N,J}^{(F)}=\sum_{c=\max(0,F-N)}^{\lfloor F/2\rfloor}\frac{N!\sum_q\lambda_q^{F-2c}}{(N-F+c)!(F-2c)!c!}.\label{eq:count_general}
\end{equation}
At even half filling $b=2r$, $a=c=N/2-r$, giving Eq.~\eqref{eq:count_exact}. The number of states with odd \(F\) vanishes because the eigenvalues of the adjacency matrix occur in opposite pairs, while $T(z)=z^2T(1/z)$ gives the equality of the dimensions of the particle and hole sectors related by \(F\to2N-F\). Setting $z=1$ gives
\begin{equation}
 \sum_F d_{N,J}^{(F)}=\sum_q(2+\lambda_q)^N.\label{eq:count_all_sectors}
\end{equation}
This reproduces the periodic KS and LSH dimensions tabulated in Ref.~\cite{Davoudi}.
\subsection{Large-$N$ behavior}
For fixed $J>0$, define $\rho_J=2+\lambda_1$, where $\lambda_1=2\cos[\pi/(2J+2)]>0$. The polynomial $(1+\lambda_1 z+z^2)/\rho_J$ is the probability generating function of a random variable $X\in\{0,1,2\}$ with probabilities $(1,\lambda_1,1)/\rho_J$, mean one and variance $2/\rho_J$. The half-filling coefficient of $(1+\lambda_1z+z^2)^N$ therefore equals $\rho_J^N$ times the probability that $N$ independent random variables with the same distribution as $X$ sum to $N$. The local central limit theorem for integer-valued random variables gives
\begin{equation}
 [z^N](1+\lambda_1z+z^2)^N\sim\rho_J^N\sqrt{\rho_J/(4\pi N)}.
\end{equation}
The eigenvalue $-\lambda_1$ contributes identically for even $N$ by $z\mapsto-z$, while all remaining eigenvalues have smaller magnitude and give exponentially suppressed contributions. Adding the two dominant terms yields Eq.~\eqref{eq:count_asymptotic}. At $J=0$ only empty and doubly occupied cells remain, so $d_{N,0}=\binom{N}{N/2}\sim\sqrt{2/(\pi N)}\,2^N$.

\section{Hopping matrix elements}
\label{app:hops}

\subsection{Contraction of the Clebsch--Gordan matrices}

In the BT gauge, the dimensionless hopping
operator on a bulk link $i<N$ is
\begin{equation}
    \hat k_i=f_i^\dagger f_{i+1}+\mathrm{h.c.}
\end{equation}
Its matrix elements in the electric basis
are given by
\begin{align}
    &\bra{\bm n';\bm j'}\hat k_i\ket{\bm n;\bm j}
    \nonumber\\
    &\quad=\sum_{f',f}\bra{f'}\hat k_i\ket f
    \int_0^\pi\dd\phi\,
    \Psi_{\bm n',\bm j'}^*(f',\phi)
    \Psi_{\bm n,\bm j}(f,\phi).
    \label{eq:hopping_radial_integral}
\end{align}
Only the occupations of cells $i$ and $i+1$
can change. Furthermore, since hopping commutes
with the electric Casimirs on all other links,
the electric paths can differ only on link $i$.

To evaluate Eq.~\eqref{eq:hopping_radial_integral},
we move the holonomy insertion to link $i+1$
using the transformation $G_{i+1}^\dagger$
of Appendix~\ref{app:joint_eigenstates}.
This transformation leaves $\hat k_i$ unchanged
since it rotates both cells by the same color
matrix. According to Eq.~\eqref{eq:cuttrace},
the product of Clebsch--Gordan matrices becomes
\begin{equation}
    M_{i+1}^f=
    A_{i+2}^{f_{i+2}}\cdots A_{i-1}^{f_{i-1}}
    A_i^{f_i}A_{i+1}^{f_{i+1}},
\end{equation}
with cell indices understood periodically.

As in Appendix~\ref{app:cg}, invariance under
simultaneous color rotations allows us to
replace the radial integral, after summing
over fermionic configurations, by the SU(2)
Haar integral. Since $j'_{i+1}=j_{i+1}$,
the orthogonality relation
\eqref{eq:haar_matrix_orthogonality} reduces
the product of traces to
\begin{equation}
    \frac{1}{2j_{i+1}+1}
    \Tr\left[(M_{i+1}^{\prime\,f'})^\dagger
    M_{i+1}^f\right],
\end{equation}
where primes denote the final electric path.

The Clebsch--Gordan matrices outside the hopping
pair are identical for both paths. Starting
from cell $i+2$, we can therefore contract them
successively using the local normalization identity
of Eq.~\eqref{eq:local_cg_normalization}.
Only the matrices of cells $i$ and $i+1$
remain, giving the dimensionless hopping amplitude
\begin{align}
    K&=\frac{1}{2j_{i+1}+1}
    \sum_{a',b',a,b}
    \bra{a',b'}\hat k_i\ket{a,b}
    \nonumber\\
    &\quad\times\Tr\left[
    (A_i^{\prime\,a'}A_{i+1}^{\prime\,b'})^\dagger
    A_i^a A_{i+1}^b
    \right],
    \label{eq:hopCG}
\end{align}
where $(a,b)$ and $(a',b')$ denote the initial
and final fermionic configurations of the
hopping pair.

\subsection{Evaluation of the hopping amplitudes}

Consider the transition $\ket{A_j,B_j}\to
\ket{E_j,F_j}$ illustrated in
Fig.~\ref{fig:local_hopping_rule}.
The exterior representations are both $j$,
while the intermediate representation changes
from $j$ to $h=j+1/2$.

The initial cells are empty and doubly occupied,
so their coupling matrices reduce to identities.
With our fermionic ordering, anticommutation
of the creation and annihilation operators gives
\begin{equation}
    \hat k_i\ket{0,2}=\hat k_i\ket{2,0}
    =\ket{r,g}-\ket{g,r}.
\end{equation}
Denoting by $A_p^c$ the coupling matrix
associated with local electric label $p$ and
fermionic state $c$, Eq.~\eqref{eq:hopCG}
becomes
\begin{equation}
    K=\frac{1}{2j+1}\Tr\left[
    (A_{E_j}^r A_{F_j}^g
    -A_{E_j}^g A_{F_j}^r)^\dagger
    \right].
\end{equation}

Both products are diagonal since the fermions
have opposite magnetic projections. The
intermediate projections are $m+1/2$ and
$m-1/2$, respectively. Using the Clebsch--Gordan
coefficients of Appendix~\ref{app:cg}, we obtain
\begin{align}
    [A_{E_j}^r A_{F_j}^g]_{mm}
    &=\frac{j+m+1}{\sqrt{(2j+1)(2j+2)}},
    \nonumber\\
    [A_{E_j}^g A_{F_j}^r]_{mm}
    &=-\frac{j-m+1}{\sqrt{(2j+1)(2j+2)}}.
\end{align}
Their difference is independent of $m$, so
the sum over magnetic projections cancels
the prefactor in the trace, yielding
\begin{equation}
    K=\sqrt{\frac{2j+2}{2j+1}}=\gamma_j.
\end{equation}

For the transition $\ket{A_h,B_h}\to
\ket{F_j,E_j}$, the order of the spin
couplings is reversed. The difference between the diagonal matrix elements is
\begin{align}
    &[A_{F_j}^r A_{E_j}^g
    -A_{F_j}^g A_{E_j}^r]_{mm}
    \nonumber\\
    &\quad=-\frac{(h-m)+(h+m)}
    {\sqrt{(2h+1)(2j+1)}}
    =-\gamma_j^{-1}.
\end{align}
Both amplitudes are unchanged upon interchanging
the initial empty and doubly occupied cells.

The remaining processes exchange a singly
occupied cell with an empty or doubly occupied
cell. For either color $c=r,g$, we have
\begin{equation}
    \hat k_i\ket{0,c}=\ket{c,0},
    \qquad
    \hat k_i\ket{2,c}=-\ket{c,2}.
\end{equation}
Since the nontrivial coupling matrix is
transferred between the two cells without
changing its entries, the magnetic contraction
reduces to the normalization identity
\eqref{eq:local_cg_normalization}.
The corresponding amplitudes are therefore
$+1$ and $-1$, respectively.
Table~\ref{tab:hops} summarizes the eight
independent transitions.

\begin{table}[tbp]
    \centering
    \caption{Independent hopping transitions between
    adjacent electric representations $j$ and
    $h=j+1/2$. The reverse transitions have
    the same real amplitudes. The allowed local states are defined in
Eq.~\eqref{eq:allowed_labels}.}
    \label{tab:hops}
    \begin{ruledtabular}
    \begin{tabular}{lll}
        Initial & Final & Amplitude\\
        \hline
        $A_j B_j$ & $E_j F_j$ & $\gamma_j$\\
        $B_j A_j$ & $E_j F_j$ & $\gamma_j$\\
        $A_h B_h$ & $F_j E_j$ & $-\gamma_j^{-1}$\\
        $B_h A_h$ & $F_j E_j$ & $-\gamma_j^{-1}$\\
        $A_j E_j$ & $E_j A_h$ & $1$\\
        $B_j E_j$ & $E_j B_h$ & $-1$\\
        $A_h F_j$ & $F_j A_j$ & $1$\\
        $B_h F_j$ & $F_j B_j$ & $-1$\\
    \end{tabular}
    \end{ruledtabular}
\end{table}

\subsection{Closing hopping term}

The closing hopping operator in the BT gauge
contains the spatial holonomy explicitly,
\begin{equation}
    \hat k_N^{\rm BT}
    =f_N^\dagger P f_1+\mathrm{h.c.}
\end{equation}
As for the bulk terms, we move the holonomy
to the link immediately following the hopping
pair, now link $1$. Since $G_1^\dagger$ maps
$f_1$ to $P^\dagger f_1$ and leaves $f_N$
unchanged, we obtain
\begin{equation}
    G_1^\dagger\hat k_N^{\rm BT}G_1
    =f_N^\dagger f_1+\mathrm{h.c.}
\end{equation}
The magnetic product in Eq.~\eqref{eq:cuttrace}
now ends with $A_N^{f_N}A_1^{f_1}$, while the
holonomy acts in the unchanged representation
$j_1$. The holonomy integration and magnetic
contractions therefore proceed as for a bulk
link.

The fermionic ordering, however, requires
additional care. To reuse the two-cell matrix
elements derived above, we temporarily adopt
the cyclic ordering $(N,1,2,\ldots,N-1)$.
Moving the $n_N$ creation operators of cell
$N$ past the remaining $N_f-n_N$ creation
operators introduces the phase
\begin{equation}
    s(n_N)=(-1)^{n_N(N_f-n_N)}
    =(-1)^{n_N(N_f-1)},
\end{equation}
where $N_f=\sum_i n_i$ and we used
$n_N^2\equiv n_N\pmod{2}$.
Since hopping conserves $N_f$ and changes
$n_N$ by one, $n_N'+n_N$ is odd.
The combined phase of the initial and final
configurations is therefore
\begin{equation}
    s(n_N')s(n_N)=(-1)^{N_f-1}.
\end{equation}
At half filling, $N_f=N$ with even $N$,
giving the overall minus sign of the closing
term in Eq.~\eqref{eq:localH}.

\section{Matrix product operator construction}
\label{app:mpo}

We give here the explicit MPO representation of the
Hamiltonian derived in Sec.~\ref{sec:mpo}.
Using the operator pairs introduced in
Eq.~\eqref{eq:mpo_hopping_pairs}, the Hamiltonian
can be written as
\begin{align}
    H_J&=\sum_{i=1}^N H_i
    +\frac12\sum_{i=1}^{N-1}\sum_{\ell=1}^{q}
    X_\ell^{(i)}\otimes Y_\ell^{(i+1)}
    \nonumber\\
    &\quad-\frac12\sum_{\ell=1}^{q}
    Y_\ell^{(1)}\otimes X_\ell^{(N)},
    \label{eq:mpo_hamiltonian}
\end{align}
where identities acting on the remaining cells
are implicit and the on-site operators $H_i$
are defined in Eq.~\eqref{eq:diagonal_energy_elecbasis}.

\subsection{Bulk terms}

Consider first the Hamiltonian without the
closing hopping term. Introducing the row vectors
of local operators
\begin{align}
    \bm X_i&=(X_1^{(i)},\ldots,X_q^{(i)}),\\
    \bm Y_i&=(Y_1^{(i)},\ldots,Y_q^{(i)}),
\end{align}
we define the operator-valued matrix
\begin{equation}
    M_{\rm bulk}^{(i)}
    =
    \begin{pmatrix}
        I & \frac12\bm X_i & H_i\\
        0 & 0 & \bm Y_i^{\mathsf T}\\
        0 & 0 & I
    \end{pmatrix}.
    \label{eq:bulk_mpo_matrix}
\end{equation}
The middle block contains $q$ auxiliary indices,
so that the total auxiliary dimension is $q+2$.
The left and right boundary vectors select the
first and last indices, respectively.

To understand how the contraction generates the
Hamiltonian, consider a sequence of auxiliary
indices through the product of matrices.
A transition directly from the first to the last
index at cell $i$ selects the operator $H_i$.
All preceding and subsequent cells contribute
identity operators, yielding the on-site term
\begin{equation}
    I\otimes\cdots\otimes H_i
    \otimes\cdots\otimes I.
\end{equation}

Alternatively, the transition from the first
index to an intermediate index $\ell$ at cell
$i$ selects $X_\ell^{(i)}/2$.
Since the middle block in
Eq.~\eqref{eq:bulk_mpo_matrix} vanishes, the
only allowed transition at the next cell selects
$Y_\ell^{(i+1)}$ and reaches the last auxiliary
index. This generates the product
\begin{equation}
    \frac12 I\otimes\cdots\otimes
    X_\ell^{(i)}\otimes Y_\ell^{(i+1)}
    \otimes\cdots\otimes I.
\end{equation}
Summing over the auxiliary indices and the
positions of these transitions reproduces all
on-site and bulk hopping contributions.

\subsection{Periodic boundary}

The closing hopping term couples cells $N$ and
$1$, which lie at opposite ends of the linear
MPO ordering. For each operator pair
$(X_\ell,Y_\ell)$, we introduce an additional
auxiliary index that inserts $-Y_\ell/2$ at
cell $1$, propagates identities through cells
$2,\ldots,N-1$, and inserts $X_\ell$ at
cell $N$.

Including these additional indices in
Eq.~\eqref{eq:bulk_mpo_matrix}, the full MPO
matrix becomes
\begin{equation}
    M_{\rm ring}^{(i)}
    =
    \begin{pmatrix}
        I & \frac12\bm X_i &
        -\frac12\delta_{i1}\bm Y_i & H_i\\
        0 & 0 & 0 & \bm Y_i^{\mathsf T}\\
        0 & 0 & I_q\otimes I &
        \delta_{iN}\bm X_i^{\mathsf T}\\
        0 & 0 & 0 & I
    \end{pmatrix}.
    \label{eq:ring_mpo_matrix}
\end{equation}
Here $I_q$ is the identity in the additional
$q$-dimensional auxiliary space, while $I$ acts
on the local physical space.
The Kronecker deltas ensure that the additional
indices can only be entered at cell $1$ and
exited at cell $N$.
Their contraction produces precisely
\begin{equation}
    -\frac12\sum_{\ell=1}^{q}
    Y_\ell^{(1)}\otimes
    I^{\otimes(N-2)}\otimes X_\ell^{(N)}.
\end{equation}
The remaining contractions are identical to
those of the bulk MPO.
The total auxiliary dimension is therefore
$2q+2$.

As discussed in Sec.~\ref{sec:algorithm}, one
may choose either $q=8J$, retaining each electric
representation separately, or $q=4$, grouping
the operators according to Eq.~\eqref{eq:groupedhop}.
The latter construction reproduces the Hamiltonian
exactly within the physical Hilbert space.

\subsection{Reduction of the auxiliary dimension}

The preceding construction assigns distinct
auxiliary indices to the operator products
associated with each pair of electric
representations $j$ and $h=j+1/2$.
However, the matching constraint of
Eq.~\eqref{eq:flux_matching} allows us to combine
several of these indices.

Consider two neighboring cells in a physical
configuration,
\begin{equation}
    \ket{p_i,p_{i+1}}
    =
    \ket{j_{i-1},n_i,j_i}
    \otimes
    \ket{j_i,n_{i+1},j_{i+1}}.
\end{equation}
From the definitions of the local transition
operators, $X_{j\mu}$ acts nontrivially only on
states whose right representation is $j$,
whereas $Y_{k\mu}$ acts nontrivially only on
states whose left representation is $k$.
Their product therefore satisfies
\begin{align}
    &(X_{j\mu}\otimes Y_{k\mu})
    \ket{p_i,p_{i+1}}
    \nonumber\\
    &\quad=
    \delta_{j,j_i}\delta_{k,j_i}
    (X_{j\mu}\otimes Y_{k\mu})
    \ket{p_i,p_{i+1}}.
\end{align}
A nonzero contribution thus requires
$j=k=j_i$.

For example, consider the product
$X_{0,1}\otimes Y_{1/2,1}$ acting on
$\ket{A_0,B_0}$. Although the action of
$X_{0,1}$ on $\ket{A_0}$ is nonzero,
$Y_{1/2,1}$ annihilates $\ket{B_0}$,
since its incoming electric representation
is zero rather than $1/2$.

Using the grouped operators introduced in
Eq.~\eqref{eq:grouped_operators},
\begin{equation}
    \overline X_\mu=\sum_j X_{j\mu},
    \qquad
    \overline Y_\mu=\sum_j Y_{j\mu},
\end{equation}
we obtain
\begin{align}
    &(\overline X_\mu\otimes\overline Y_\mu)
    \ket{p_i,p_{i+1}}
    \nonumber\\
    &\quad=
    \sum_{j,k}
    (X_{j\mu}\otimes Y_{k\mu})
    \ket{p_i,p_{i+1}}
    \nonumber\\
    &\quad=
    \sum_j
    (X_{j\mu}\otimes Y_{j\mu})
    \ket{p_i,p_{i+1}}.
\end{align}
The same argument applies to the Hermitian
conjugates, for which the required input
representations are $j+1/2$ and $k+1/2$.

The matching constraint therefore eliminates
all cross terms with $j\neq k$, allowing us
to retain only four operator products,
\begin{align}
    &\overline X_1\otimes\overline Y_1,
    &&\overline X_2\otimes\overline Y_2,
    \nonumber\\
    &\overline X_1^\dagger\otimes
    \overline Y_1^\dagger,
    &&\overline X_2^\dagger\otimes
    \overline Y_2^\dagger.
\end{align}
Since the electric representations also match
across the periodic boundary, the same reduction
applies to the closing hopping term.
Setting $q=4$ in Eqs.~\eqref{eq:bulk_mpo_matrix}
and~\eqref{eq:ring_mpo_matrix} consequently gives
the auxiliary dimensions in
Eq.~\eqref{eq:groupedmpo}.

\section{Wilson-loop matrix elements}
\label{app:loop}

In Appendix~\ref{app:hops}, we moved the holonomy
to a link whose electric representation was unchanged
by hopping. For the fundamental Wilson loop, the
two paths can differ on every link. We therefore keep the
holonomy on the closing link and integrate over
$\phi$ explicitly. To treat both the variational
enrichment of Sec.~\ref{sec:algorithm} and the
reconstruction of the holonomy distribution in
Sec.~\ref{sec:observables}, we consider the SU(2)
characters
\begin{equation}
    \chi_s(P)=\frac{\sin[(2s+1)\phi]}{\sin\phi},
    \qquad s=0,\tfrac12,1,\ldots,
\end{equation}
with $\WW=\chi_{1/2}(P)=2\cos\phi$.

\subsection{Integration over the holonomy}

Since $\chi_s(P)$ acts only on the holonomy, the
same fermionic configuration $f$ enters both
eigenfunctions. The matrix element therefore
vanishes unless $\bm n'=\bm n$. For equal
occupations, we have
\begin{align}
    &\bra{\bm n;\bm j'}\chi_s(P)\ket{\bm n;\bm j}
    \nonumber\\
    &\quad=\sum_f\int_0^\pi\dd\phi\,
    \Psi_{\bm n,\bm j'}^*(f,\phi)\chi_s(P)
    \Psi_{\bm n,\bm j}(f,\phi).
    \label{eq:loop_radial_integral}
\end{align}
Writing $M_0^f=A_1^{f_1}\cdots A_N^{f_N}$ for the
product of Clebsch--Gordan matrices and
$u_1(\phi)=\sqrt{2/\pi}\sin\phi$, we expand the
trace in Eq.~\eqref{eq:exactMPS} over the magnetic
projection $m$ on the closing link,
\begin{equation}
    \Psi_{\bm n,\bm j}(f,\phi)
    =u_1(\phi)\sum_{m=-j_0}^{j_0}
    e^{2im\phi}(M_0^f)_{mm}.
    \label{eq:loop_overlap}
\end{equation}
The phase in Eq.~\eqref{eq:loop_radial_integral}
depends only on the difference $\Delta=m'-m$,
where primes refer to the final path. Collecting
the allowed pairs with the same difference gives
\begin{equation}
    S_\Delta=\sum_{f,m}
    [(M_0^{\prime f})_{m+\Delta,m+\Delta}]^*
    (M_0^f)_{mm},
    \label{eq:magnetic_sum}
\end{equation}
with $S_\Delta=0$ if no such pair exists. Thus,
\begin{align}
    &\bra{\bm n;\bm j'}\chi_s(P)\ket{\bm n;\bm j}
    \nonumber\\
    &\quad=\sum_\Delta S_\Delta\int_0^\pi\dd\phi\,
    u_1^2(\phi)\chi_s(P)e^{-2i\Delta\phi}.
    \label{eq:loop_integral_delta}
\end{align}

A rotation by $\pi$ about the second color axis
maps $P(\phi)$ to $P(-\phi)$ and acts unitarily
on both fermionic states. Their overlap summed
over $f$ is therefore even in $\phi$, so
$S_{-\Delta}=S_\Delta$. Combining opposite
phases into cosines, we use the identity
\begin{equation}
    u_1^2(\phi)\chi_s(P)
    =\frac{\cos(2s\phi)-\cos[(2s+2)\phi]}{\pi}
\end{equation}
and cosine orthogonality on $[0,\pi]$ to obtain
\begin{equation}
    \bra{\bm n;\bm j'}\chi_s(P)\ket{\bm n;\bm j}
    =S_s-S_{s+1}.
    \label{eq:loop_fourier}
\end{equation}

\subsection{Factorization of the magnetic sums}

The same local state $f_i$ appears in both
matrix products in Eq.~\eqref{eq:magnetic_sum}.
By Eq.~\eqref{eq:magnetic_selection}, the magnetic
projection therefore changes by the same amount
on both paths, so that $m'_i-m_i=\Delta$ on
every link. We can thus sum over $f_i$ locally.
For incoming and outgoing projections $m$ and $k$
on the initial path, define
\begin{equation}
    [\mathcal F_i^{(\Delta)}]_{mk}
    =\sum_{f_i}[A_i^{f_i}]_{mk}
    [A_i^{\prime f_i}]^*_{m+\Delta,k+\Delta}.
    \label{eq:loop_transfer}
\end{equation}
For an empty or doubly occupied cell this is the
identity, while for a singly occupied cell the sum
runs over $f_i=r,g$. Periodicity, $m_N=m_0$,
closes the contraction into a trace,
\begin{equation}
    S_\Delta=\Tr\mathcal F^{(\Delta)},\qquad
    \mathcal F^{(\Delta)}
    =\mathcal F_1^{(\Delta)}\cdots\mathcal F_N^{(\Delta)}.
    \label{eq:loop_transfer_trace}
\end{equation}

To compare the two traces in Eq.~\eqref{eq:loop_fourier},
let $d_i^{(\Delta)}$ count the pairs $(m,m+\Delta)$
of allowed projections in representations $j_i$
and $j'_i$. The matrix $\mathcal F_i^{(\Delta)}$
then has dimensions
$d_{i-1}^{(\Delta)}\times d_i^{(\Delta)}$.
Increasing $\Delta$ from $s$ to $s+1$ shifts the
range of $m$ allowed by the final representation
one unit to the left. Counting its overlap with
the initial range gives $d_i^{(s)}=d_i^{(s+1)}+1$
precisely when
\begin{equation}
    s=|j_i-j'_i|,|j_i-j'_i|+1,\ldots,j_i+j'_i.
    \label{eq:loop_range}
\end{equation}
Otherwise the two dimensions are equal.

To identify the contributions common to both
traces, we seek a matrix $\mathsf Z_i$ that
maps row vectors of magnetic amplitudes from
$\Delta=s$ to $\Delta=s+1$. The shift must give
the same result before or after contracting
cell $i$,
\begin{equation}
    \mathcal F_i^{(s)}\mathsf Z_i
    =\mathsf Z_{i-1}\mathcal F_i^{(s+1)}.
    \label{eq:loop_shift}
\end{equation}
Since the paths close, $\mathsf Z_N=\mathsf Z_0$.
Applying this relation around the ring gives
\begin{equation}
    \mathcal F^{(s)}\mathsf Z_0
    =\mathsf Z_0\mathcal F^{(s+1)}.
    \label{eq:loop_global_shift}
\end{equation}
If the columns of $\mathsf Z_0$ are linearly
independent, we can use them as part of a basis
for $\mathcal F^{(s)}$. In this basis,
$\mathcal F^{(s+1)}$ appears as a diagonal
block of $\mathcal F^{(s)}$, whose contribution
cancels in the difference $S_s-S_{s+1}$.

\subsection{Construction of the shift matrix}

Starting from $(m,m+s)$, we can increase the
difference by one by raising the second projection
or lowering the first. Let $J_j^\pm$ denote the
spin-$j$ ladder operators, with
$[J_j^+]_{m+1,m}=[J_j^-]_{m,m+1}
=\sqrt{(j-m)(j+m+1)}$.
Taking the difference of the two operations gives
\begin{align}
    [\mathsf Z_i]_{mk}
    &=[J_{j'_i}^+]_{m+s+1,m+s}\delta_{k,m}
    \nonumber\\
    &\quad-[J_{j_i}^-]_{m-1,m}\delta_{k,m-1},
    \label{eq:loop_difference}
\end{align}
where rows and columns correspond to $(m,m+s)$
and $(k,k+s+1)$, respectively. Matrix elements
outside the allowed magnetic ranges vanish.

For empty and doubly occupied cells,
Eq.~\eqref{eq:loop_shift} follows immediately
since $\mathsf Z_i=\mathsf Z_{i-1}$ and both
transfer matrices are identities. For a singly
occupied cell, the Clebsch--Gordan coefficients
of Appendix~\ref{app:cg} give, for $c=r,g$,
\begin{align}
    J_{j_{i-1}}^-A_i^c-A_i^cJ_{j_i}^-
    &=-\delta_{cg}A_i^r,
    \nonumber\\
    J_{j_{i-1}}^+A_i^c-A_i^cJ_{j_i}^+
    &=-\delta_{cr}A_i^g.
    \label{eq:loop_magnetic_identities}
\end{align}
The same relations hold for the primed matrices.

To see how the two operations cancel, consider
the $(m,k)$ element of
$\mathcal F_i^{(s)}\mathsf Z_i
-\mathsf Z_{i-1}\mathcal F_i^{(s+1)}$.
Since the coupling matrices are real and
$(J_j^+)^{\mathsf T}=J_j^-$, raising the
second projection contributes
\begin{align*}
    &\sum_{c=r,g}[A_i^c]_{mk}
    [A_i^{\prime c}J_{j'_i}^-
    -J_{j'_{i-1}}^-A_i^{\prime c}]_{m+s,k+s+1}
    \\
    &\qquad=[A_i^g]_{mk}[A_i^{\prime r}]_{m+s,k+s+1}.
\end{align*}
By the second line of
Eq.~\eqref{eq:loop_magnetic_identities}, lowering
the first projection contributes the opposite
term. This establishes Eq.~\eqref{eq:loop_shift}
and explains the relative minus sign in
Eq.~\eqref{eq:loop_difference}.

\subsection{Cancellation of the common contribution}

Suppose first that Eq.~\eqref{eq:loop_range} holds
on every link. The matrix $\mathsf Z_i$ then has
one more row than column. Ordering the magnetic projections from smallest to largest, column $k$ has nonzero entries in rows
$k$ and $k+1$. Deleting the last row thus leaves
a triangular matrix with nonzero diagonal.
The columns are independent, and the equation
\begin{equation}
    x_i\mathsf Z_i=0
    \label{eq:loop_null_vector}
\end{equation}
determines a nonzero real row vector $x_i$ up to
normalization. For example, if $j_i=1/2$, $j'_i=1$
and $s=1/2$, the pairs $(-1/2,0)$ and $(1/2,1)$
both map to $(-1/2,1)$. This gives
$\mathsf Z_i=(\sqrt2,-1)^{\mathsf T}$ and
$x_i=(1/\sqrt2,1)$.

Multiplying Eq.~\eqref{eq:loop_shift} from the left
by $x_{i-1}$ gives
$(x_{i-1}\mathcal F_i^{(s)})\mathsf Z_i=0$.
Since $x_i$ is the unique nonzero solution
of Eq.~\eqref{eq:loop_null_vector} up to an
overall factor, $x_{i-1}\mathcal F_i^{(s)}$
must be proportional to $x_i$. We denote the
proportionality coefficient by $R_i^{(s)}$,
\begin{equation}
    x_{i-1}\mathcal F_i^{(s)}=R_i^{(s)}x_i.
    \label{eq:loop_local_factor}
\end{equation}
Choosing $x_N=x_0$ and iterating around the ring
shows that $x_0$ is a left eigenvector of
$\mathcal F^{(s)}$ with eigenvalue $\prod_i R_i^{(s)}$.

To identify this eigenvalue in the trace, choose
$x_0^{\mathsf T}$ followed by the columns of
$\mathsf Z_0$ as a basis on the closing link.
The first vector is orthogonal to the others
by Eq.~\eqref{eq:loop_null_vector}. The eigenvalue equation for \(x_0\) determines the first row, while
Eq.~\eqref{eq:loop_global_shift} fixes the action
on the remaining basis vectors. Thus,
\begin{equation}
    \mathcal F^{(s)}\sim
    \begin{pmatrix}
        \displaystyle\prod_i R_i^{(s)}&0\\
        *&\mathcal F^{(s+1)}
    \end{pmatrix}.
    \label{eq:loop_block}
\end{equation}
Taking the trace gives $S_s-S_{s+1}=\prod_i R_i^{(s)}$.

If Eq.~\eqref{eq:loop_range} fails on a link $i$,
we cyclically reorder both products in
Eq.~\eqref{eq:loop_transfer_trace} to start and
end on that link. The two magnetic sectors there
have equal dimensions. If they are empty, both
traces vanish. Otherwise $\mathsf Z_i$ is square
and triangular with nonzero diagonal by
Eq.~\eqref{eq:loop_difference}. Since $\mathsf Z_i$ is invertible, the shift
relation around the ring implies that the two
matrices are related by a change of basis and
therefore have the same trace.

Taking the product to vanish whenever a link
violates Eq.~\eqref{eq:loop_range}, we obtain
\begin{equation}
    \bra{\bm n';\bm j'}\chi_s(P)\ket{\bm n;\bm j}
    =\delta_{\bm n',\bm n}\prod_{i=1}^N R_i^{(s)}.
    \label{eq:general_loopfactor}
\end{equation}
For $s=1/2$, this requires $j'_i=j_i\pm1/2$
on every link, recovering
Eq.~\eqref{eq:wilson_selection}.

In terms of angular-momentum addition, the range
in Eq.~\eqref{eq:loop_range} is precisely the
condition that $j'_i$ occur in $j_i\otimes s$. In this
description, the local factors are related to the
recoupling coefficients for the incoming electric
spin, the matter spin and the spin carried by the loop,
up to the normalization of the vectors $x_i$.

\subsection{Explicit evaluation of the local coefficients}

When Eq.~\eqref{eq:loop_range} holds, the pair with the largest allowed magnetic projection on link $i$ is $(j'_i-s,j'_i)$.
Writing $x_i(m)$ for the component associated
with $(m,m+s)$, we choose $x_i(j'_i-s)=1$.
This choice is always possible since deleting
the last row of $\mathsf Z_i$ leaves an invertible
matrix. Rescaling $x_i$ changes the two adjacent
coefficients by inverse factors, leaving their
product unchanged.

The last component of Eq.~\eqref{eq:loop_local_factor}
now gives
\begin{equation}
    R_i^{(s)}=\sum_m x_{i-1}(m)
    [\mathcal F_i^{(s)}]_{m,j'_i-s}.
    \label{eq:loop_last_component}
\end{equation}
For an empty or doubly occupied cell,
$\mathcal F_i^{(s)}$ is the identity and
$x_i=x_{i-1}$, so $R_i^{(s)}=1$.

For a singly occupied cell, write $j=j_{i-1}$
and $j'=j'_{i-1}$ for the incoming spins and
$m_*=j'-s$ for the largest allowed incoming
projection on the initial path. The outgoing
projection on the final path is fixed at $j'_i$.
If $j'_i=j'+1/2$, only red can contribute, since
green would require an incoming projection
greater than $j'$. The final Clebsch--Gordan
coefficient and $x_{i-1}(m_*)$ are both unity,
so
\begin{align}
    R_i^{(s)}
    &=[A_i^r]_{m_*,m_*+1/2}
    \nonumber\\
    &=\begin{cases}
    \displaystyle\sqrt{\frac{j+m_*+1}{2j+1}},
        &j_i=j+\tfrac12,\\[5pt]
    \displaystyle-\sqrt{\frac{j-m_*}{2j+1}},
        &j_i=j-\tfrac12.
    \end{cases}
    \label{eq:loop_up}
\end{align}

If $j'_i=j'-1/2$, both colors can contribute.
The incoming projections on the initial path
are $m_*-1$ for red and $m_*$ for green.
When both pairs are allowed, the last column
of $\mathsf Z_{i-1}$ in Eq.~\eqref{eq:loop_null_vector}
fixes the additional component,
\begin{equation}
    \sqrt{2j'}\,x_{i-1}(m_*-1)
    =\sqrt{(j-m_*+1)(j+m_*)}.
    \label{eq:loop_penultimate}
\end{equation}
If only one pair is allowed, $m_*=-j$ and
the red term is absent. Using the final
Clebsch--Gordan coefficients in
Eq.~\eqref{eq:loop_last_component} gives
\begin{align*}
    &\sqrt{2j'+1}\,R_i^{(s)}
    =\sqrt{2j'}\,[A_i^g]_{m_*,m_*-1/2}\\
    &\qquad-x_{i-1}(m_*-1)
    [A_i^r]_{m_*-1,m_*-1/2}.
\end{align*}
Substituting Eq.~\eqref{eq:loop_penultimate}
and the initial coefficients yields
\begin{align}
    &\sqrt{2j'(2j'+1)(2j+1)}\,R_i^{(s)}
    \nonumber\\
    &\quad=\begin{cases}
    (2j'-j-m_*)\sqrt{j-m_*+1},
        &j_i=j+\tfrac12,\\[3pt]
    (2j'+j-m_*+1)\sqrt{j+m_*},
        &j_i=j-\tfrac12.
    \end{cases}
    \label{eq:loop_down}
\end{align}
Since each factor depends only on the local
occupation and the adjacent electric representations,
Eq.~\eqref{eq:general_loopfactor} requires
$\mathcal O(N)$ operations for a given pair of paths.

\subsection{Example of a Wilson-loop matrix element}

Consider two singly occupied cells with closed paths
\begin{align*}
    \bm j&:\quad \tfrac12\longrightarrow 1
    \longrightarrow\tfrac12,\\
    \bm j'&:\quad 1\longrightarrow\tfrac32
    \longrightarrow 1.
\end{align*}
For $s=1/2$, both spins increase at the first
cell, where $m_*=1/2$, and decrease at the
second, where $m_*=1$. The first line of
Eq.~\eqref{eq:loop_up} gives $R_1^{(1/2)}=1$,
while the second line of Eq.~\eqref{eq:loop_down}
gives $R_2^{(1/2)}=2\sqrt2/3$. Thus,
\begin{equation}
    \bra{\bm n;\bm j'}\WW\ket{\bm n;\bm j}
    =R_1^{(1/2)}R_2^{(1/2)}
    =\frac{2\sqrt2}{3}.
    \label{eq:loop_example}
\end{equation}
Direct contraction in Eq.~\eqref{eq:loop_transfer_trace}
gives $S_{1/2}=13/(6\sqrt2)$ and $S_{3/2}=5/(6\sqrt2)$,
whose difference reproduces Eq.~\eqref{eq:loop_example}.

\subsection{Powers of the Wilson loop}

The same local coefficients determine the moments
of the Wilson loop. For a nonnegative integer $p$,
the coefficient of $e^{2is\phi}$ in
$\WW^p=(e^{i\phi}+e^{-i\phi})^p$ is $\binom{p}{r}$
for $s=p/2-r\geq0$ and integer $r\geq0$.
Since $\chi_s(P)=\sum_{m=-s}^s e^{2im\phi}$,
this coefficient counts $\chi_s$ and all higher
characters $\chi_{s+1},\chi_{s+2},\ldots$ in the
expansion. Subtracting the coefficient of
$e^{2i(s+1)\phi}$ gives the number of occurrences
$m_{p,r}$ of $\chi_s$,
\begin{align}
    \WW^p&=\sum_{r=0}^{\lfloor p/2\rfloor}
    m_{p,r}\chi_{p/2-r}(P),
    \nonumber\\
    m_{p,r}&=\binom{p}{r}-\binom{p}{r-1},
    \label{eq:loop_powers}
\end{align}
with $\binom{p}{-1}=0$. Substituting
Eq.~\eqref{eq:general_loopfactor}, we obtain
\begin{align}
    &\bra{\bm n';\bm j'}\WW^p\ket{\bm n;\bm j}
    \nonumber\\
    &\quad=\delta_{\bm n',\bm n}
    \sum_{r=0}^{\lfloor p/2\rfloor}
    m_{p,r}\prod_{i=1}^N R_i^{(p/2-r)}.
    \label{eq:loop_power_matrix}
\end{align}

For initial and final paths retained by the
electric cutoff projector $P_J$, only characters
with $s\leq 2J$ contribute by Eq.~\eqref{eq:loop_range},
irrespective of $p$. Equation~\eqref{eq:loop_power_matrix}
then evaluates $P_J\WW^pP_J$, with the projection
applied only to the initial and final states.
For example, $\WW^2=\chi_0(P)+\chi_1(P)$ and
\begin{align}
    P_J\WW^2P_J
    &=(P_J\WW P_J)^2
    \nonumber\\
    &\quad+P_J\WW(I-P_J)\WW P_J.
\end{align}
The second term accounts for intermediate paths
that exceed the cutoff after the first application
of $\WW$ and return after the second. Projecting
after each application, as in Wilson-loop enrichment,
excludes these paths.

\section{Variational ground-state algorithm}
\label{app:algorithm}

We summarize the variational ground-state
algorithm and describe its modification for
the coupling scan of Sec.~\ref{sec:large_N}.

We denote by $\mathcal C_{D,\epsilon}$ the
compression and subsequent normalization of
an MPS,
\begin{equation}
    \mathcal C_{D,\epsilon}[\ket v]
    =
    \frac{\mathcal T_{D,\epsilon}(\ket v)}
    {\|\mathcal T_{D,\epsilon}(\ket v)\|},
\end{equation}
where $\mathcal T_{D,\epsilon}$ denotes the
compression operation introduced in
Eq.~\eqref{eq:wilson_vectors}, with maximum
bond dimension $D$ and target relative
error $\epsilon$.
For a set of states $\mathcal S$,
$\mathrm{Ritz}(\mathcal S)$ denotes the
normalized state minimizing the energy
among all their linear combinations.

\begin{quote}\small
\textbf{Algorithm 1. Variational ground-state search}
\medskip

\textbf{Input:} $N$, $J$, $x$, $\mass$, $D$,
$K_W$, $K_H$, $\epsilon_0$, $\epsilon$.
\medskip

1. Construct the equal-amplitude superposition
of staggered vacua $\ket v$ with $\eta=1$
and evaluate $E_v=\bra v H_J\ket v$.

2. Compute the compressed residual
$\ket r=\mathcal C_{D,\epsilon_0}
[(H_J-E_v I)\ket v]$
and prepare the initial state
$\ket{\psi_0}=\mathcal C_{D,\epsilon_0}
[\mathrm{Ritz}(\{\ket v,\ket r\})]$.

3. Perform ordinary and noise-assisted two-site
DMRG optimizations starting from $\ket{\psi_0}$.
Retain the lowest-energy state
$\ket{\psi_{\rm DMRG}}$.

4. Set $\ket{w_0}=\ket{\psi_{\rm DMRG}}$.
For $k=1,\ldots,K_W-1$, compute
$\ket{w_k}=\mathcal C_{D,\epsilon}
[\WW_J\ket{w_{k-1}}]$.

5. Solve the Ritz problem in the span of
$\{\ket{w_k}\}_{k=0}^{K_W-1}$.
Compress and normalize the optimal linear
combination to obtain $\ket{\psi_W}$.

6. Evaluate $E_W=\bra{\psi_W}H_J\ket{\psi_W}$
and set $\ket{h_0}=\ket{\psi_W}$.
For $k=1,\ldots,K_H-1$, compute
$\ket{h_k}=\mathcal C_{D,\epsilon}
[(H_J-E_W I)\ket{h_{k-1}}]$.

7. Solve the Ritz problem in the span of
$\{\ket{h_k}\}_{k=0}^{K_H-1}$.
Compress and normalize the optimal linear
combination to obtain $\ket{\psi}$.

8. Evaluate the energy, residual norm and
gauge observables on the final compressed state.
\medskip

\textbf{Output:} Approximate ground state
$\ket{\psi}$.
\end{quote}

Algorithm~1 summarizes the complete variational
procedure combining Wilson-loop and Hamiltonian
residual enrichment.
Depending on the calculation, individual
enrichment stages are omitted or investigated
separately.
The numerical parameters are specified in
Appendix~\ref{app:numerical_parameters}, while
the modified procedure employed for the
$N=24$ coupling scan is described in
Appendix~\ref{app:wilson_scan}.

\subsection{MPS compression}
\label{app:mps_compression}

For an uncompressed vector $\ket v$, we first
bring the MPS into right-canonical form and
subsequently compress it from left to right
using a singular value decomposition in each
sector. In exact arithmetic, the squared error
introduced by this procedure satisfies
\begin{equation}
    \|\ket v-\ket{\widetilde v}\|^2
    \leq\sum_{i=1}^{N-1}\epsilon_i,
    \label{eq:compress}
\end{equation}
where $\ket{\widetilde v}$ denotes the compressed
vector before normalization and $\epsilon_i$
is the sum of the squared singular values
discarded at bond $i$.

For a prescribed relative tolerance $\epsilon$,
we distribute the allowed squared error uniformly
over the $N-1$ bonds, allowing a maximum discarded weight at each bond of
\begin{equation}
    \epsilon_{\rm target}
    =\frac{\epsilon^2\langle v|v\rangle}{N-1}.
\end{equation}
At each bond, we retain the largest singular
values across all sectors required to satisfy
this condition, subject to the maximum bond
dimension $D$. When the required bond dimension
exceeds $D$, we retain the $D$ largest singular
values and record the resulting discarded weight.
The compressed vector is then normalized.

\subsection{Numerical parameters}
\label{app:numerical_parameters}

For the Wilson-loop enrichment, Hamiltonian
residual enrichment and holonomy distribution
benchmarks, we initialize the MPS with an
equal-amplitude superposition of the staggered
vacua over all allowed boundary electric
representations ($\eta=1$).

Following the initial residual enrichment,
we perform one ordinary two-site DMRG
optimization and three independent noise-assisted
optimizations with random seeds $0$, $1$ and $42$.
The noise amplitudes during the first three
sweeps are $10^{-2}$, $10^{-3}$ and $10^{-4}$,
respectively, followed by noise-free sweeps.
We perform up to ten sweeps, stopping when
the energies of two consecutive noise-free
sweeps differ by less than $10^{-11}$.
The lowest-energy state among the four
optimizations is retained for enrichment.

We use relative compression tolerances
$\epsilon_0=10^{-10}$ for the initial state
preparation and $\epsilon=10^{-7}$ for both
enrichment procedures.
The maximum bond dimension $D$ takes precedence
over the prescribed tolerance, and the accumulated
discarded weight is recorded.

The subspace dimensions $K_W$ and $K_H$
include the input state and are specified
for each numerical investigation.
For the combined Wilson-loop and Hamiltonian
enrichment with $K_W=K_H=5$, each stage
involves four successive operator applications.
The energy shift $E_W$ is held fixed throughout
the Hamiltonian enrichment.

The calculations on the $N=24$ lattice in Sec.~\ref{sec:large_N}
employ the modified procedure described
in the following subsection.
\subsection{Wilson-loop enrichment over a range of couplings}
\label{app:wilson_scan}

For the calculations of Sec.~\ref{sec:large_N},
we exploit the coupling independence of the
Wilson-loop operator to construct a common
variational subspace for an entire range of
couplings.

We use a single reference state obtained
by ordinary DMRG at a reference coupling $x_0$,
omitting the noise-assisted optimizations and
lowest-energy selection of step~3 of Algorithm~1.
We then construct the Wilson vectors as in
step~4.

At each coupling, we solve the Ritz problem
of step~5 and evaluate the Wilson-loop
expectation value directly in the optimized
linear combination, omitting the final
compression and subsequent Hamiltonian
residual enrichment.

\paragraph{Reference state and electric cutoff.}

Let $\ket{\psi_{\rm ref}}$ denote the normalized
reference MPS obtained with electric cutoff
$J_0$ and bond dimension cap $D_0$.
Since the truncated physical Hilbert spaces
satisfy
\begin{equation}
    \mathcal H_{J_0}\subseteq\mathcal H_J,
    \qquad J\geq J_0,
\end{equation}
the same reference state can be represented exactly at the larger electric cutoff by identifying
the local physical labels
$p_i=(j_{i-1},n_i,j_i)$ common to both bases
and assigning zero amplitude to the additional
configurations.

This operation leaves both the state and its bond dimensions unchanged.
The additional electric representations become
accessible through subsequent applications of
the Wilson-loop operator constructed at the
enlarged cutoff $J$.

\paragraph{Construction of the Wilson vectors.}

Starting from $\ket{w_0}=\ket{\psi_{\rm ref}}$,
we construct the Wilson vectors according to
Eq.~\eqref{eq:wilson_vectors}, with $D_W=D$
and $\eta_W=\epsilon$.

Let $A_i^{p_i}$ denote the MPS tensors of
$\ket{w_k}$ and $W_i^{p_i',p_i}$ the local MPO
tensors of $\WW_J$.
The uncompressed MPS representing
$\WW_J\ket{w_k}$ has local tensors
\begin{equation}
    B_i^{p_i'}=
    \sum_{p_i}
    W_i^{p_i',p_i}\otimes A_i^{p_i}.
    \label{eq:app_mpo_mps_product}
\end{equation}
The auxiliary indices of the MPO and MPS are
therefore combined, so that an MPS bond of
dimension $\chi_i$ and an MPO bond of dimension
$d_i^W$ give rise to a product bond of dimension
up to $d_i^W\chi_i$ before compression.

Repeated applications of the Wilson loop can
thus increase the bond dimensions of the
resulting vectors without additional DMRG sweeps.
The bond dimension cap $D$ used during their
compression can consequently be chosen
independently of $D_0$.

\paragraph{Projected Hamiltonian.}

For a fixed choice of $J$, $D$ and $K_W$,
we evaluate the matrix elements
\begin{align}
    S_{kl}&=\langle w_k|w_l\rangle,\\
    H_{kl}^{(0)}&=
    \bra{w_k}H_J(x_0)\ket{w_l},\\
    E_{kl}&=\bra{w_k}\He\ket{w_l},\\
    W_{kl}&=\bra{w_k}\WW_J\ket{w_l}.
\end{align}
Since the coupling dependence of the Hamiltonian
enters exclusively through the electric term,
the projected Hamiltonian at any coupling $x$
is obtained from Eq.~\eqref{eq:projected_coupling_scan}.
The tensor-network contractions required to
construct these matrices are therefore performed
only once for a given variational subspace.

\paragraph{Variational optimization and observables.}

At each coupling, we independently solve the
generalized eigenvalue problem of
Eq.~\eqref{eq:wilson_ritz} and retain the
eigenvector $\bm c(x)$ associated with the
the lowest eigenvalue of the generalized eigenvalue problem.
The Wilson-loop expectation value is evaluated
directly from the projected matrices,
\begin{equation}
    \langle\WW_J\rangle_x
    =
    \frac{\bm c^\dagger(x)\bm W\bm c(x)}
    {\bm c^\dagger(x)\bm S\bm c(x)}.
    \label{eq:app_projected_wilson}
\end{equation}
This avoids the additional truncation associated
with compressing the optimized linear combination.
Although each Wilson vector has bond dimension
bounded by $D$, their linear combination can
have a larger bond dimension.

\paragraph{Numerical parameters and truncations.}

For the $N=24$ lattice, we use a common
reference state obtained at
$x_0=3.45\times10^{10}$, $J_0=3$ and $D_0=768$.
We consider electric cutoffs $J=3$ and $7/2$,
bond dimension caps $D=1024$, $1536$ and $2048$,
and Wilson subspace sizes up to $K_W=9$.
The target relative compression tolerance is
$\epsilon=10^{-7}$ throughout the construction
of the Wilson vectors, subject to the maximum
bond dimension $D$.

For a fixed reference state, the three
truncation parameters control distinct aspects
of the calculation.
The electric cutoff $J$ restricts the accessible
electric representations, the bond dimension
cap $D$ controls the compression of the
individual Wilson vectors, and $K_W$ determines
the number of vectors included in the
variational subspace.

Their respective effects are investigated by
varying each parameter while keeping the
others fixed.
In particular, the dependence on $D$
characterizes the sensitivity to the compression
of the Wilson vectors.
Convergence with respect to the reference
DMRG state is a separate question and is not investigated here.

\bibliography{references}
\end{document}